\documentclass[aps,pra,twocolumn,superscriptaddress,nofootinbib,longbibliography,floatfix]{revtex4-2}

\usepackage{amsmath,amssymb,bm,mathtools}
\usepackage{graphicx}
\usepackage{xcolor}
\IfFileExists{xurl.sty}{\usepackage{xurl}}{\usepackage{url}}
\usepackage[colorlinks=true,linkcolor=blue!60!black,citecolor=blue!60!black,urlcolor=blue!60!black]{hyperref}
\hypersetup{pdftitle={ultrafastQ: an open-source library for strong-field and attosecond quantum optics}, pdfauthor={Payman Kazemikhah, Ruolun Zhang, Byunghoon Kim, Xiangyu Luo, Zachary Ducorsky, Yu-Peng Zhu, Md. Shafayat Hossain, M. Zahid Hasan}}

\newcommand{\pkg}[1]{\texttt{#1}}
\newcommand{\uq}{ultrafastQ}
\newcommand{\Isat}{I_{\rm sat}}
\newcommand{\Ic}{I_{\rm c}}
\newcommand{\IBSI}{I_{\rm BSI}}
\newcommand{\gtwo}{g^{(2)}}
\newcommand{\Vis}{\mathcal{V}}
\newcommand{\bOK}{\checkmark}
\newcommand{\bCaution}{\textbf{!}}
\newcommand{\bOut}{$\bm\times$}
\newcommand{\bDrawn}{$^\circ$}
\graphicspath{{figs/}}

\newcommand{\libVersion}{3.3.2}
\newcommand{\nTutorials}{148}

\newcommand{\nSrcLines}{195\,092}

\newcommand{\nNamespaces}{81}
\newcommand{\nRecords}{265}

\newcommand{\nTests}{4947}

\newcommand{\nChecks}{1378}

\newcommand{\nEvCF}{696}
\newcommand{\nEvMI}{477}
\newcommand{\nEvMP}{120}
\newcommand{\nEvIC}{40}
\newcommand{\nEvRD}{20}
\newcommand{\nEvXR}{20}
\newcommand{\nEvAR}{5}

\newcommand{\nEvRDSummary}{6}
\newcommand{\nEvRDFitted}{9}
\newcommand{\nEvRDFree}{5}

\newcommand{\nLimits}{68}

\newcommand{\claimCOneGtwo}{5.8}

\newcommand{\claimCThreeCe}{4.79}
\newcommand{\claimCFourShare}{0.740}
\newcommand{\claimCFiveMinimum}{1.291}
\newcommand{\claimCSixGtwo}{4.01}
\newcommand{\claimCSevenJitter}{138}

\newcommand{\nEvidenceNodes}{1782}

\newcommand{\fEvIcPass}{40}

\newcommand{\fScnChecks}{21}

\newcommand{\fScnFlagged}{two}
\newcommand{\fScnInvNbar}{\ensuremath{5\times10^{-13}}}

\newcommand{\fScnJitterAbove}{40}
\newcommand{\fScnJitterSfa}{65}
\newcommand{\fScnMarginal}{two}

\newcommand{\fScnPlateauCert}{99.7}
\newcommand{\fScnPlateauIsat}{0.31}

\newcommand{\fBsvChiHarm}{3.8}
\newcommand{\fBsvChiLaw}{0.47}
\newcommand{\fBsvChiSource}{0.85}
\newcommand{\fBsvEnhThree}{13.6}
\newcommand{\fBsvEnhTwo}{2.86}
\newcommand{\fBsvGain}{10}
\newcommand{\fBsvGainHigh}{15}
\newcommand{\fBsvGainLow}{5}
\newcommand{\fBsvGfour}{108}
\newcommand{\fBsvGfourErr}{9}
\newcommand{\fBsvGthree}{14.8}
\newcommand{\fBsvGthreeErr}{0.6}
\newcommand{\fBsvGtwo}{2.97}
\newcommand{\fBsvGtwoErr}{0.06}
\newcommand{\fBsvKhigh}{1.02}
\newcommand{\fBsvKlow}{3.65}

\newcommand{\fBsvLawThree}{14.7}
\newcommand{\fBsvLawTwo}{2.97}

\newcommand{\fHhgAtomMinus}{0.95}
\newcommand{\fHhgAtomPlus}{0.76}
\newcommand{\fHhgCertLast}{5.794}

\newcommand{\fHhgCertPrev}{5.683}

\newcommand{\fHhgClick}{1.76}
\newcommand{\fHhgClickHigh}{1.62}
\newcommand{\fHhgClickLow}{2.25}
\newcommand{\fHhgCrossHigh}{4}
\newcommand{\fHhgCrossLow}{2}
\newcommand{\fHhgExactAtom}{5.96}
\newcommand{\fHhgExactAtomFine}{5.963}
\newcommand{\fHhgJetFocus}{3.50}
\newcommand{\fHhgJetZr}{0.28}
\newcommand{\fHhgOverOne}{14}
\newcommand{\fHhgOverShort}{6}

\newcommand{\fHhgShortZr}{0.07}
\newcommand{\fHhgThinFocus}{3.98}
\newcommand{\fHhgZr}{3.5}
\newcommand{\fClampBandHigh}{1.50}
\newcommand{\fClampBandLow}{1.28}
\newcommand{\fClampCOtherHigh}{1.47}
\newcommand{\fClampCOtherLow}{1.26}
\newcommand{\fClampCeDiff}{34}
\newcommand{\fClampCeTol}{6}
\newcommand{\fClampCepAdkHigh}{0.76}
\newcommand{\fClampCepAdkLow}{0.18}
\newcommand{\fClampCepAdkMean}{0.36}
\newcommand{\fClampCepPptHalf}{0.12}
\newcommand{\fClampCepPptMean}{0.71}
\newcommand{\fClampElecRise}{2.8}
\newcommand{\fClampIsatAdkOff}{31}
\newcommand{\fClampIsatPptOff}{4}

\newcommand{\fClampRAdk}{0.001}

\newcommand{\fClampRImp}{0.24}
\newcommand{\fClampROneD}{0.32}
\newcommand{\fClampRPpt}{0.95}

\newcommand{\fClampRThreeHigh}{1.14}
\newcommand{\fClampRThreeLow}{0.66}

\newcommand{\fClampThreeFrom}{0.31}
\newcommand{\fClampThreeTo}{0.52}
\newcommand{\fAttoAbove}{40}
\newcommand{\fAttoEmpty}{39}

\newcommand{\fAttoRegModel}{74}

\newcommand{\fAttoSfa}{65}
\newcommand{\fAttoSpread}{137}
\newcommand{\fAttoVisCoh}{0.667}
\newcommand{\fAttoVisSq}{0.943}
\newcommand{\fSolDephasing}{34}
\newcommand{\fSolFieldNc}{0.31}
\newcommand{\fSolFieldTen}{0.48}
\newcommand{\fSolFieldThree}{0.38}
\newcommand{\fSolNc}{\ensuremath{2.3\times10^{19}}}
\newcommand{\fSolShareFour}{0.06}
\newcommand{\fSolShareNc}{0.74}
\newcommand{\fSolShareTen}{0.13}
\newcommand{\fSolShareTenRef}{0.15}
\newcommand{\fSolShareThree}{0.44}
\newcommand{\fSolShareThreeRef}{0.47}
\newcommand{\fSolShotsBeyond}{2.5}
\newcommand{\fMolBandTop}{39.5}
\newcommand{\fMolDashedFrom}{21}
\newcommand{\fMolGateOrders}{1.8}

\newcommand{\fMolOrder}{22}
\newcommand{\fMolReadOne}{21.1}
\newcommand{\fMolReadTwo}{40.0}
\newcommand{\fMolScanAngles}{five}
\newcommand{\fMolScanMaxAngle}{40}
\newcommand{\fMolScanWithin}{four}

\newcommand{\fMolTiltOrders}{3.1}
\newcommand{\fElxCoinc}{200}
\newcommand{\fElxCondEleven}{\ensuremath{1\times10^{6}}}
\newcommand{\fElxCondFive}{19}
\newcommand{\fElxCondNine}{\ensuremath{1.7\times10^{4}}}
\newcommand{\fElxCondStrongMax}{27}
\newcommand{\fElxMinutes}{2.9}
\newcommand{\fElxMinutesOld}{38}
\newcommand{\fElxPinemDiff}{0.033}
\newcommand{\fElxPinemMean}{-0.25}
\newcommand{\fElxPinemRel}{29}

\newcommand{\fElxRankWhole}{21}
\newcommand{\fElxRate}{4145}
\newcommand{\fElxShearMax}{4.0}
\newcommand{\fSymClCoarseSix}{3.3}
\newcommand{\fSymClSix}{0.16}

\newcommand{\fSymConvSix}{11}
\newcommand{\fSymConvThree}{6}
\newcommand{\fSymMfSix}{0.22}
\newcommand{\fSymMfThree}{0.012}

\newcommand{\fSymNk}{32}
\newcommand{\fSymNkCoarse}{24}
\newcommand{\fSymPcSix}{1.5}
\newcommand{\fSymPcThree}{0.11}
\newcommand{\fSymPull}{4.4}

\newcommand{\fSymRatio}{4.6}
\newcommand{\fSymReg}{\ensuremath{2.5\times10^{-3}}}
\newcommand{\fSymRegHigh}{\ensuremath{8\times10^{-4}}}
\newcommand{\fSymRegLow}{\ensuremath{1\times10^{-4}}}
\newcommand{\fSymSeSix}{9.8}
\newcommand{\fSymSeThree}{18}
\newcommand{\fSymShots}{48}
\newcommand{\fSymTdse}{\ensuremath{1.14\times10^{-2}}}
\newcommand{\fSymTdseErr}{18}
\newcommand{\fCertFree}{\ensuremath{5\times10^{23}}}
\newcommand{\fCertHomFive}{4.6}
\newcommand{\fCertHomNine}{1.27}
\newcommand{\fCertLive}{26}
\newcommand{\fCertOpen}{11}
\newcommand{\fCertProCons}{2}
\newcommand{\fCertProIncons}{1}
\newcommand{\fCertProspective}{3}
\newcommand{\fCertPullA}{2.6}
\newcommand{\fCertPullB}{8.4}
\newcommand{\fCertRetro}{12}
\newcommand{\fCertRetroCons}{10}
\newcommand{\fCertRetroIncons}{2}
\newcommand{\fCertRhoConf}{0.32}
\newcommand{\fCertRhoFree}{\ensuremath{1.6\times10^{-12}}}
\newcommand{\fCertSide}{1.7}
\newcommand{\fCertStreak}{21}

\newcommand{\nReproLZeroMin}{28}
\newcommand{\nReproLOneMin}{4}

\newcommand{\nReproCPUs}{2}
\newcommand{\nReproLZeroTests}{4896}
\newcommand{\reproLZeroProcesses}{two processes}

\begin{document}

\title{\uq: an open-source library for strong-field and attosecond quantum optics}

\author{Payman Kazemikhah}
\email{payman@princeton.edu}
\affiliation{Department of Chemistry, Princeton University, Princeton, New Jersey 08544, USA}
\affiliation{Laboratory for Topological Quantum Matter and Advanced Spectroscopy, Department of Physics, Princeton University, Princeton, New Jersey 08544, USA}
\author{Ruolun Zhang}
\affiliation{Laboratory for Topological Quantum Matter and Advanced Spectroscopy, Department of Physics, Princeton University, Princeton, New Jersey 08544, USA}
\author{Byunghoon Kim}
\affiliation{Department of Chemistry, Princeton University, Princeton, New Jersey 08544, USA}
\affiliation{Laboratory for Topological Quantum Matter and Advanced Spectroscopy, Department of Physics, Princeton University, Princeton, New Jersey 08544, USA}
\author{Xiangyu Luo}
\affiliation{Laboratory for Topological Quantum Matter and Advanced Spectroscopy, Department of Physics, Princeton University, Princeton, New Jersey 08544, USA}
\author{Zachary Ducorsky}
\affiliation{Laboratory for Topological Quantum Matter and Advanced Spectroscopy, Department of Physics, Princeton University, Princeton, New Jersey 08544, USA}
\author{Yu-Peng Zhu}
\affiliation{Laboratory for Topological Quantum Matter and Advanced Spectroscopy, Department of Physics, Princeton University, Princeton, New Jersey 08544, USA}
\author{Md. Shafayat Hossain}
\affiliation{Quantum Materials Intelligence \& Nano Devices (QMIND) Lab, Department of Materials Science and Engineering, University of California, Los Angeles, California 90095, USA}
\author{M. Zahid Hasan}
\email{mzhasan@princeton.edu}
\affiliation{Laboratory for Topological Quantum Matter and Advanced Spectroscopy, Department of Physics, Princeton University, Princeton, New Jersey 08544, USA}

\begin{abstract}
Strong-field and attosecond physics are entering a regime in which the quantum statistics of light can influence the nonlinear response of matter as profoundly as its mean intensity. Here we introduce \uq{}, an open-source Python library that bridges quantum optics, strong-field matter dynamics, emission, and detection within a unified computational framework, with explicit assessments of numerical convergence and model validity. Using bright squeezed vacuum, we show how the interplay between photon fluctuations and nonlinear matter dynamics yields enhanced harmonic bunching, conditional photon statistics, and model-dependent suppression of the harmonic plateau. Remarkably, in two-band calculations for ZnO at one-fifth of the critical-density intensity, the \fSolShotsBeyond\% of shots exceeding the critical-density field account for a fraction \fSolShareNc{} of the above-gap interband yield, revealing how rare fluctuations can dominate observables beyond conventional models' validity. With \nChecks{} validation checks, including \fEvIcPass{} independent-code comparisons and \nEvRD{} checks based on experimental data, \uq{} establishes a reproducible platform for exploring quantum-driven nonlinear phenomena and guiding a new generation of strong-field and attosecond experiments.
\end{abstract}

\maketitle

\section{Introduction}
\label{sec:intro}

Strong-field and attosecond physics have transformed our ability to control and observe electronic motion on its natural timescale. At the heart of these developments lies the recollision process, in which an intense laser field liberates an electron, accelerates it, and drives it back toward its parent ion, generating high harmonics, attosecond pulses, and energetic photoelectrons~\cite{corkum1993,lewenstein1994}. Although the electronic dynamics are inherently quantum mechanical, the driving radiation has traditionally been described as a classical electromagnetic field. Recent advances in the generation of intense quantum light are opening a qualitatively different regime in which the photon statistics of the driving field become an additional degree of freedom for controlling electronic dynamics. Bright squeezed vacuum (BSV), characterized by large photon-number fluctuations, has now been used to drive high-harmonic generation (HHG) in solids~\cite{rasputnyi2024}, photoemission from metallic tips~\cite{heimerl2024,heimerl2025}, and strong-field ionization of atoms~\cite{fang2026}. Quantum light has also enabled control over the photon statistics of solid-state harmonics~\cite{lemieux2025}, demonstrating that the statistical properties of the driving radiation can influence the nonlinear response of matter~\cite{gorlach2023,eventzur2023}.

The interaction between quantum light and matter is, however, reciprocal: while the quantum statistics of the incident field influence electronic motion, the interaction itself can reshape the quantum state of the light. Strong-field processes have been predicted to generate squeezing, entanglement, and conditional non-Gaussian states, including optical cat states, in the driving and harmonic fields~\cite{lewenstein2021,stammer2023,stammer2024prl,eventzur2024,yi2025}. Experiments have revealed signatures of HHG in the photon statistics of the driving radiation~\cite{tsatrafyllis2017} and nonclassical features of the generated harmonics~\cite{theidel2024,theidel2025}. This emerging interface between quantum optics and ultrafast science extends beyond conventional optical measurements, encompassing photon heralding by free electrons~\cite{feist2022,arend2025}, quantum-state reconstruction of photoelectrons and free electrons~\cite{laurell2025,fang2026cvtomography}, and the generation and imaging of correlated X-ray photon pairs~\cite{sofer2019,goodrich2023}. Together, these developments establish the foundations of an emerging field of quantum strong-field and attosecond science~\cite{bhattacharya2023,cruzrodriguez2024}, centered on a fundamental question: how is quantum information transferred, generated, and ultimately detected during nonlinear light--matter interactions?

Answering this question poses a substantial theoretical and computational challenge. The relevant observables depend not only on the electronic response of matter, but also on the quantum state of the driving radiation, the correlations generated during the interaction, the propagation of the emitted fields, and the measurement process itself. Existing quantum-optics toolkits~\cite{johansson2012,qutip5,killoran2019,gupt2019} and strong-field and attosecond simulation packages~\cite{bauer2006,scrinzi2022,brown2020,zhu2025} provide sophisticated tools for complementary aspects of this problem, yet connecting them within a consistent predictive framework remains difficult. Moreover, approximations developed for classical driving fields require careful reconsideration when applied to quantum light~\cite{stammer2024natphys,stammer2024prr,gothelf2026app}. For example, averaging classical matter responses over the intensity distribution of a bright quantum field can capture certain observables without resolving the full quantum dynamics of the interaction. In strongly nonlinear processes, rare fluctuations of the driving radiation may dominate the measured response, even when the mean intensity lies well within the nominal validity regime of the underlying matter model. A central challenge is therefore not only to predict the response to quantum light, but also to establish when such predictions remain physically reliable.

Here we introduce \uq{}, an open-source Python library designed to bridge quantum optics, strong-field physics, and attosecond science within a unified computational framework (Sec.~\ref{sec:arch}). The library connects the quantum state of the driving field, the dynamics of matter, the generation and propagation of radiation and electrons, and their subsequent detection through a common set of physical conventions. Three complementary representations of quantum states---Gaussian states, linear combinations of Gaussian operators, and Fock-space representations---enable calculations across different regimes of light--matter interaction. A distinctive feature of \uq{} is that certified results are accompanied by their computational pathways, numerical convergence histories, assessments of specified model-validity conditions, and uncertainty budgets where available. Its validation framework distinguishes analytical benchmarks, comparisons with published models, independent computational implementations, measured data, and internal consistency checks, while its prediction registry enables prospective tests against subsequently obtained results. A complementary visualization framework connects calculated observables to their corresponding physical setups, explicitly identifying which experimental components enter the model.

Using \uq{}, we investigate how quantum fluctuations influence nonlinear phenomena across atoms, molecules, solids, and free-electron systems, revealing both opportunities for controlling light--matter interactions and regimes in which established approximations lose their predictive power. The central objective is to establish a computational framework that connects fundamental quantum-optical concepts to experimentally accessible strong-field and attosecond observables and, in doing so, guides the discovery of phenomena that become accessible when the driving radiation itself is quantum mechanical.

Section~\ref{sec:results} gives a finding in each area, and several concern validity as much as physics. Inside its stated condition, the library's thin-target route for the photon statistics of a harmonic in a jet lies \fHhgOverShort\% above its focal integral of the jet. A burst jitter that its certificate calls valid rests for \fAttoAbove\% of its weight on shots its model does not describe. A registered prediction for the even harmonics of H$_2^+$ is scored inconsistent. Section~\ref{sec:evidence} states what the evidence behind the numbers is and is not, and Sec.~\ref{sec:conclusion} names the experiments that would test them.

\section{The library}
\label{sec:arch}

\begin{figure*}[t]
\includegraphics[width=\textwidth]{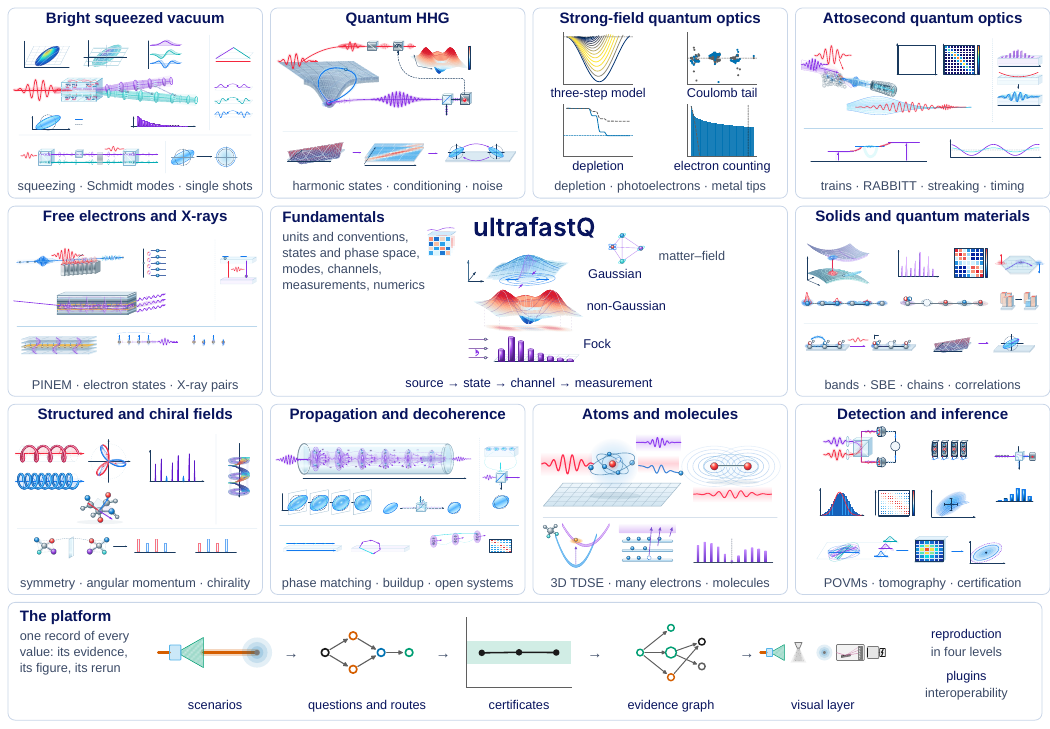}
\caption{The capability map of \uq{}, a drawing. Ten areas of physics surround the fundamentals, which are the conventions, the three state cores and the hybrid matter--field states with their modes, channels and measurements. The platform lies beneath them. The visual layer draws the plots in the area of strong-field quantum optics and in the platform, each named beneath it. The other artwork is illustrative.}
\label{fig:map}
\end{figure*}

Figure~\ref{fig:map} maps the library. Its \nNamespaces{} top-level modules (\nSrcLines{} lines of Python, with NumPy and SciPy as the only required dependencies, and \nTutorials{} tutorial notebooks) cover ten areas of physics around the fundamentals, with the platform that ties them together.

\subsection{Conventions and state cores}
\label{sec:conventions}

Internally the library works in atomic units and converts at its boundary. A mode's quadratures are $\hat x=(\hat a+\hat a^\dagger)/\sqrt2$ and $\hat p=(\hat a-\hat a^\dagger)/(i\sqrt2)$, so that the vacuum has variance $1/2$. A Gaussian state of several modes is a mean vector $\bm d$ and a covariance matrix
\begin{equation}
\sigma_{ij}=\tfrac12\langle\{\Delta\hat r_i,\Delta\hat r_j\}\rangle,\qquad \sigma+\tfrac{i}{2}J\ge0,
\label{eq:cov}
\end{equation}
with $\hat{\bm r}=(\hat x_1,\hat p_1,\dots)$ and $J$ the symplectic form. Symplectic maps, Gaussian channels and homodyne conditioning act on $(\bm d,\sigma)$. Squeezing spectra, Williamson and Bloch--Messiah decompositions, log-negativity and the Duan and Simon criteria are read from them~\cite{duan2000,simon2000,weedbrook2012}. A bright driver therefore costs no more to hold than a vacuum.

Conditioning on harmonic emission, photon subtraction and heralding produce non-Gaussian states. The second core represents them exactly as linear combinations of Gaussians,
\begin{equation}
\hat\rho=\sum_k c_k\,\hat\rho_{\rm G}(\bm d_k,\sigma_k),
\label{eq:lcog}
\end{equation}
with complex weights $c_k$ and complex means $\bm d_k$ (the terms are Gaussian operators, not all of them states). For photon subtraction and photon-number heralding, the Wigner functions of the terms carry polynomial prefactors. This form is closed under Gaussian channels and measurements~\cite{bourassa2021}. Optical cat states conditioned on HHG~\cite{lewenstein2021,stammer2023} and their decay under loss are computed in it, at amplitudes far beyond the reach of a Fock basis. The third core is the Fock space of a few modes, through QuTiP when it is installed~\cite{johansson2012,qutip5}. Hybrid states join a continuous-variable field to discrete matter levels.

A \emph{driver} exposes its photon-number and intensity laws, its Gaussian state and samplers of its phase space. The drivers are coherent light, squeezed and thermal light, single- and multimode BSV, and two-color fields. A \emph{medium} returns the response to one classical shot. The media are the strong-field approximation (SFA)~\cite{lewenstein1994} with ground-state depletion, quantum and Coulomb-corrected orbits, the one- and three-dimensional time-dependent Schr\"odinger equation (TDSE), the semiconductor Bloch equations (SBE)~\cite{wilhelm2021}, and a free electron in a near field. For a bright driver the emission is approximated by the ensemble of these responses,
\begin{equation}
S_q(\Omega)=\int dI\,P(I)\,S_{\rm cl}(\Omega;I),
\label{eq:ens}
\end{equation}
over the driver's intensity law $P(I)$. For BSV of $M$ modes this is a gamma law of shape $M/2$ (for one mode $\chi^2_1$, with $\gtwo=3$)~\cite{gorlach2023}. This bright limit of a phase-space average has a relative error $k^2g^{(k-1)}/(g^{(k)}\bar n)$ for an observable of photon order $k$ and a driver of $\bar n$ mean photons ($k^2/[(2k-1)\bar n]$ for single-mode BSV). The library reports this error with the answer. The average is evaluated with one intensity or one complex amplitude per shot, or with stochastic waveforms of $M$ temporal modes. \emph{Channels} carry states through loss, amplification, propagation and decoherence, and \emph{measurements} read them as positive operator-valued measures. These cover photon counting and click detectors, homodyne detection, spectrometers and cameras.

\subsection{The platform}
\label{sec:platform}

\emph{Scenarios and questions.} A scenario binds a driver, a target and the conditions of an experiment, and a preset names one. A question, such as the photon statistics of a harmonic, the driver after a click or the timing jitter of attosecond bursts, is answered on a scenario by \pkg{questions.ask}. The answer goes through one of the question's registered routes, chosen from the driver's statistics and the geometry of the medium. The route's stated conditions are evaluated on the answer and set the verdict. With \pkg{certify=True} the answer is recomputed on a fixed schedule of its convergence parameter (two or three steps) and returned as a certificate. The certificate holds the value, its route, the convergence history, an uncertainty budget where the route defines one, and a verdict. The verdict is valid (\bOK), marginal (\bCaution, not converged within the tolerance or a condition of the route not met) or outside the validity of the route's model (\bOut). A condition that the scenario cannot test leaves the verdict valid. The convergence test is not an error bound. For the $\gtwo$ of the 19th harmonic (H19) of argon in Fig.~\ref{fig:scenario}(c), the last step moves the value from \fHhgCertPrev{} to \fHhgCertLast, while the exact single-atom value is \fHhgExactAtomFine.

\emph{Evidence.} Each of the \nRecords{} records of the validation suite checks a computation of the library or a code's stored output. Each check is labeled by the class of its reference (Sec.~\ref{sec:evidence}). An evidence graph joins the checks, records, codes, certificates, registered predictions and claims (\nEvidenceNodes{} nodes). A prediction is registered with a hash of its text, value and uncertainty budget. Once a result exists, the prediction is scored by the rule fixed at registration. The rule uses its pull, the difference over the combined statistical uncertainty of the registration and the result, and the systematic ranges the registration allows.

\emph{The visual layer.} \pkg{viz} draws what the library holds and marks the origin of every value, whether assumed by a preset, a default, or computed by a named call. A setup is composed of drawn sources, optics, targets and detectors, and an element that is drawn but not modeled is marked \bDrawn. A view draws a mechanism or a result with a validity state, which is valid, caution, outside the validity of its model, or no statement. The captions of this paper state it in words.

\subsection{One scenario end to end}
\label{sec:scenario}

\begin{figure*}[t]
\includegraphics[width=\textwidth]{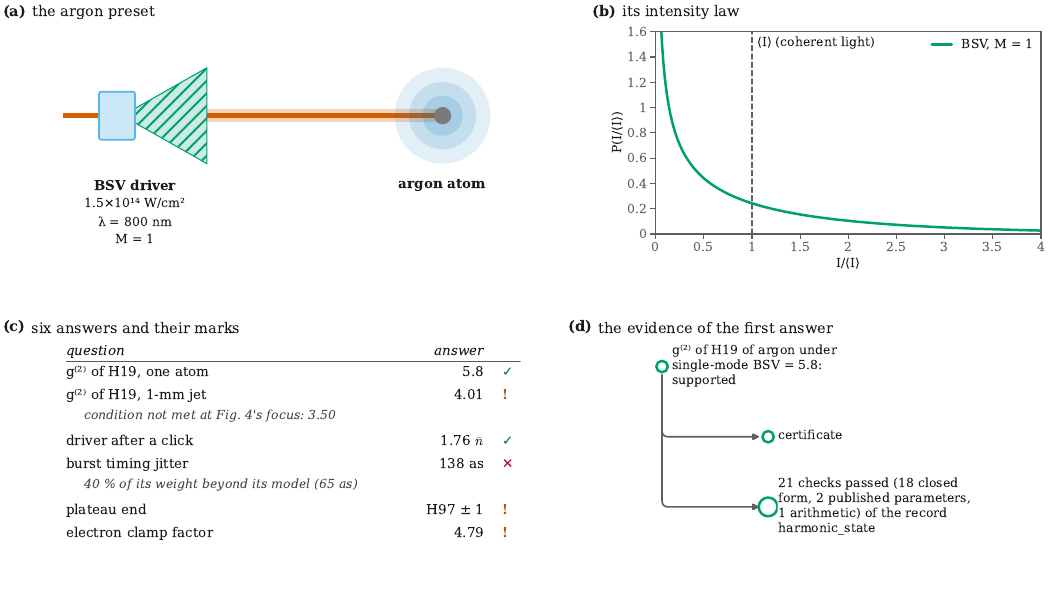}
\caption{One scenario end to end. (a)~The argon preset as the scenario draws itself, single-mode BSV ($\langle I\rangle=1.5\times10^{14}$~W/cm$^2$, 800~nm, 8 cycles) on an argon atom whose ground state depletes. (b)~The intensity law of the driver, $\chi^2_1$. The view carries a caution because this bright limit drops the vacuum term of the photon-number law, of relative size $1/\bar n=\fScnInvNbar$ here. (c)~Six answers the library certifies for the scenario, with their marks (\bOK{} valid, \bCaution{} marginal or a condition not met, \bOut{} outside the validity of the model). They are the $\gtwo$ of the 19th harmonic (H19) from one atom and from a 1-mm jet of 0.1~bar, and the driver after a click on H19 at 100 detected photons. Next is the timing jitter of the bursts, \fScnJitterAbove\% of whose weight lies beyond its model (\bOut, while depleted SFA amplitudes give \fScnJitterSfa~as). Last are the plateau end at $\fScnPlateauIsat$ of the saturation intensity $\Isat$ (the mean of four seeds and its standard error, as the certificate's \fScnPlateauCert{} has not converged) and the electron clamp factor at $0.35\,\Isat$. The jet's certificate is valid because the preset states no focus. At the focus of Fig.~\ref{fig:hhg} the route's condition fails (\bCaution). (d)~The evidence behind the first answer, the \fScnChecks{} checks of its record, all passed.}
\label{fig:scenario}
\end{figure*}

Figure~\ref{fig:scenario} follows one preset through the platform. Its panel (c) shows that a certified number and a valid one are different things. Of its six answers, \fScnMarginal{} are marginal by their own certificates, the plateau end, whose sampling has not converged, and the electron clamp factor of Sec.~\ref{sec:clamp}. Another \fScnFlagged{} that their certificates call valid are marked in the figure. The focus of Fig.~\ref{fig:hhg} violates the condition of the jet's route (Sec.~\ref{sec:hhg}), and the model of the burst jitter fails for the strongest shots (Sec.~\ref{sec:atto}). The checks behind the first answer [Fig.~\ref{fig:scenario}(d)] test the module that computes it. None of them compares the answer with an independent code or a measurement.

\section{Findings by area}
\label{sec:results}

Each subsection names the modules of an area of Fig.~\ref{fig:map}, with propagation joined to quantum HHG, and states its finding. The Supplemental Material~\cite{SM}\nocite{sperling2012} adds a further result of each area.

\subsection{Bright squeezed vacuum}
\label{sec:bsv}

\begin{figure*}[t]
\includegraphics[width=\textwidth]{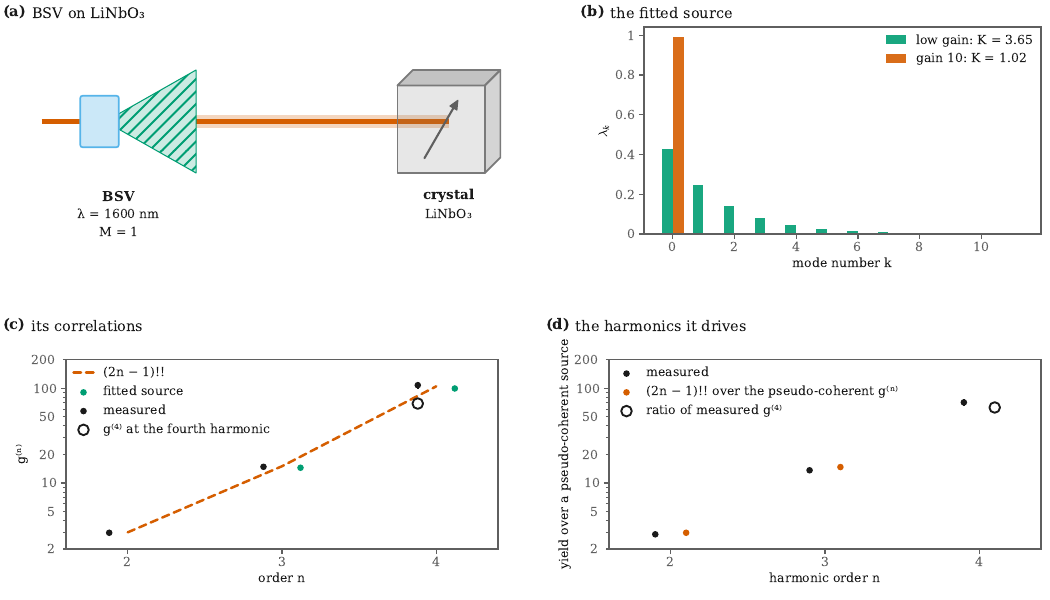}
\caption{Bright squeezed vacuum, an effective source of its statistics, and the harmonics it drives. (a)~Single-mode BSV at 1600~nm driving the second, third and fourth harmonics in LiNbO$_3$, the preset of the experiment of Spasibko et al.~\cite{spasibko2017}. (b)~The Schmidt weights of an unfiltered parametric down-converter (a double-Gaussian joint spectral amplitude) fitted to the measured $\gtwo$ at an assumed gain of \fBsvGain, and at low gain. (c)~The correlations $g^{(n)}=\langle I^n\rangle/\langle I\rangle^n$ of the driver, measured (the open point is the reduced $g^{(4)}$ at which the fourth harmonic was generated), from the single-mode law $(2n-1)!!$ (dashed), and as predicted by the fitted source with its participation number marginalized as a nuisance parameter. (d)~The enhancement of each harmonic over the experiment's pseudo-coherent source of the same mean, measured and from the single-mode law over the measured $g^{(n)}$ of that source. For the fourth harmonic the ratio of the two measured $g^{(4)}$ (open) carries no prediction.}
\label{fig:bsv}
\end{figure*}

The modules describe the source of BSV, its Schmidt modes and their change with gain~\cite{sharapova2020}. They also cover its uses, from single shots and their heavy tails to Kerr non-Gaussianity~\cite{rasputnyi2026}, SU(1,1) interferometry~\cite{manceau2017} and photonic time crystals~\cite{lyubarov2022}.

The finding is a reproduction of measured data. The BSV of Spasibko et al.~\cite{spasibko2017} was filtered to one spatial mode by a slit and to a band of 2.5--4.5~nm. Its photon statistics and the harmonics it drives are consistent with a single mode [Fig.~\ref{fig:bsv}]. The measured moments $g^{(2)},g^{(3)},g^{(4)}=\fBsvGtwo\pm\fBsvGtwoErr$, $\fBsvGthree\pm\fBsvGthreeErr$ and $\fBsvGfour\pm\fBsvGfourErr$ agree with the single-mode law $(2n-1)!!=3$, 15, 105 ($\chi^2=\fBsvChiLaw$ for three moments). An unfiltered down-converter can serve as an effective source of the filtered light. Fitted to the measured $\gtwo$ alone at an assumed gain of \fBsvGain, it has a participation number of \fBsvKhigh{} effective modes at that gain (its Schmidt number at low gain is \fBsvKlow). It predicts $g^{(3)}$ and $g^{(4)}$ with $\chi^2=\fBsvChiSource$ for two degrees of freedom. Any gain from \fBsvGainLow{} to \fBsvGainHigh{} fits as well, so the gain describes no element of the experiment. The single-mode law over the measured moments of the experiment's pseudo-coherent source gives enhancements of the second and third harmonics of \fBsvLawTwo{} and \fBsvLawThree, against the measured \fBsvEnhTwo{} and \fBsvEnhThree{} ($\chi^2=\fBsvChiHarm$ for two degrees of freedom). The comparison tests the driver's moments up to the fourth. It does not test the far tail of the intensity law, on which the results below depend.

\subsection{Quantum HHG, and propagation}
\label{sec:hhg}

\begin{figure*}[t]
\includegraphics[width=\textwidth]{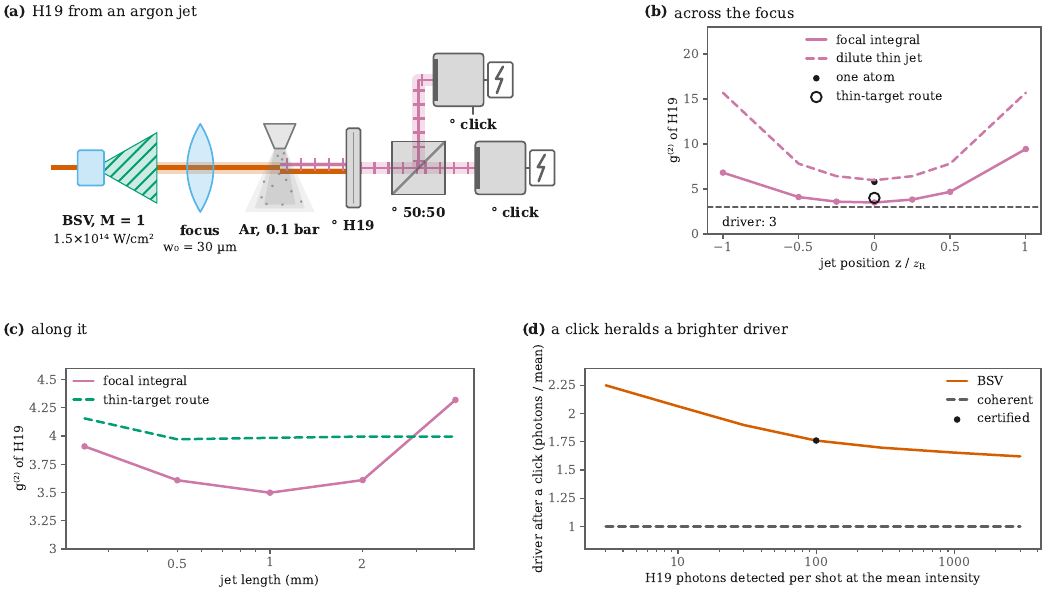}
\caption{A harmonic's photon statistics from one atom to a jet, and a click that heralds a brighter driver. (a)~Single-mode BSV ($\langle I\rangle=1.5\times10^{14}$~W/cm$^2$ at the focus, 800~nm, 8 cycles) focused to a waist of 30~$\mu$m (Rayleigh length $z_R=\fHhgZr$~mm) into an argon jet of 0.1~bar. H19 is selected by a filter and counted by two click detectors behind a beam splitter (filter, beam splitter and detectors drawn, not modeled, \bDrawn). (b)~$\gtwo$ of H19 against the position of a 1-mm jet, for the focal integral and for a dilute thin jet without propagation. At the focus are the certified values (black) of one atom (filled) and of the thin-target route for the preset, which states no focus (open), with the driver's $\gtwo=3$ (dashed). (c)~$\gtwo$ of H19 against the length of a jet at the focus, from the focal integral and from the thin-target route (dashed). (d)~The driver's photon number after a click on H19, over its mean, for BSV and a coherent driver. It is plotted against the H19 photons detected per shot at the mean intensity, which scale the single-atom yield law (detection efficiency 0.1, with $10^9$ atoms setting the back-action on the driver). The certified value (black) is at 100 detected photons.}
\label{fig:hhg}
\end{figure*}

The modules of quantum HHG compute harmonic spectra under classical and quantum drivers and the cutoff extension~\cite{gorlach2023,eventzur2023}, and the conditioning of the driver and its cat states~\cite{lewenstein2021,stammer2023}. They hold the exact electron--photon wavefunction, many quantized harmonic modes as a matrix-product state or a multimode Gaussian state~\cite{stammer2024prl,yi2025}, and click statistics. With propagation~\cite{constant1999,riveradean2025prop} they follow the light from one atom to a jet.

In the SFA with depletion by Ammosov--Delone--Krainov (ADK) rates~\cite{ammosov1986}, one argon atom under single-mode BSV emits H19 with $\gtwo=\claimCOneGtwo$ ($-\fHhgAtomMinus/{+}\fHhgAtomPlus$). This is the certified value with the uncertainty of its answer, and the exact single-atom value, \fHhgExactAtom, lies inside it [Fig.~\ref{fig:hhg}(b)]. The yield of the harmonic grows faster than linearly with the intensity of each shot, so the strong shots weigh more in the harmonic than in the driver. In a jet the dipole phase makes the phase of the harmonic depend on the driver's intensity, and phase matching weights the shots again. The library's thin-target route for a jet uses one-dimensional phase matching and is valid for a jet shorter than a tenth of the Rayleigh length $z_R$. It certifies $\gtwo=\claimCSixGtwo$ for the preset, which states no focus. The focused-jet route is taken for a longer jet or one off the focus. It integrates the jet line by line in the paraxial driver, with the plasma, the absorption and the Gouy and dipole phases of every slice. It gives \fHhgJetFocus{} for a 1-mm jet (\fHhgJetZr\,$z_R$) at the focus of a 30-$\mu$m waist, where the thin-target route gives \fHhgThinFocus. It assumes a driver that the medium does not reshape, although the strongest shots ionize the medium strongly~\cite{riveradean2025prop}, and it omits the diffraction of the harmonic.

Against the length of the jet at the focus [Fig.~\ref{fig:hhg}(c)], the thin-target route lies \fHhgOverShort\% above the focal integral at 0.25~mm, inside its condition ($\fHhgShortZr\,z_R$), and \fHhgOverOne\% above it at 1~mm. The two cross between \fHhgCrossLow{} and \fHhgCrossHigh~mm. The condition is therefore not sufficient, and only the fuller route exposes the difference.

A click on H19 conditions the driver [Fig.~\ref{fig:hhg}(d)]. With the preset's single-atom yield law and a thin target, the driver's photon number after a click at 100 detected photons per shot is \fHhgClick{} times its mean, a certified value. It falls from \fHhgClickLow{} at three detected photons to \fHhgClickHigh{} at 3000, as a click becomes less selective. For a coherent driver a click changes nothing. The click heralds the strong shots of BSV, which carry the harmonic's bunching.

\subsection{Strong-field quantum optics}
\label{sec:clamp}

\begin{figure*}[t]
\includegraphics[width=\textwidth]{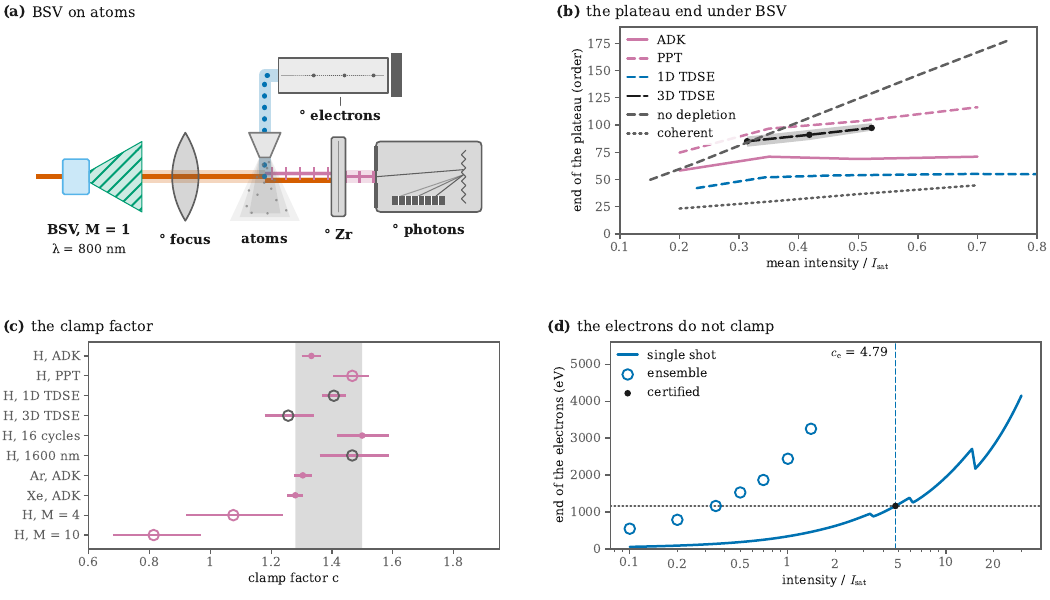}
\caption{Whether depletion clamps the harmonic plateau under BSV depends on the atomic model and the phase. The photoelectrons of argon do not clamp. (a)~Single-mode BSV at 800~nm (8 cycles) on atoms, its harmonics through a Zr filter to a spectrometer and its photoelectrons to an electron spectrometer (focus, filter and spectrometers drawn, not modeled, \bDrawn). Every result is a single-atom ensemble. (b)~The plateau end ($-25$~dB) of the ensemble against its mean intensity over each model's $\Isat$. The models, all of hydrogen, are the SFA with ADK and with PPT rates, the 1D TDSE and the 3D TDSE (Qprop, the mean over 24, 32 and 48 quadrature nodes, with their range as the band). They are compared with the SFA without depletion and a coherent driver (over the ADK model's $\Isat$). (c)~The clamp factor $c$ of Eq.~(\ref{eq:clamp}) at 0.35 and $0.5\,\Isat$ (the bars) for the four models and for other pulse lengths, wavelengths, atoms and numbers of modes. Each is classified by $\Gamma$ (the 1D TDSE interpolated to 0.35 and $0.7\,\Isat$, the 3D TDSE at 48 nodes from \fClampThreeFrom{} to $\fClampThreeTo\,\Isat$). Points are filled for $\Gamma<0.3$ (clamped), open for $\Gamma>0.7$, and gray between or not resolved (the 3D TDSE). The band spans the clamped single-mode points drawn. (d)~The ends of the electron spectra of argon (25~dB below the spectrum at half the energy) in the orbit model with depletion weights. Single shots are plotted against their intensity and drop where depletion removes the half-cycle that set the end, and the ensemble against its mean. The certified $c_e$ (black) is marginal.}
\label{fig:clamp}
\end{figure*}

The strong-field modules hold the three-step model, the SFA with ground-state depletion, quantum and Coulomb-corrected orbits and the 1D TDSE. They also cover ionization by quantum light~\cite{fang2023,riveradean2025ati}, metal tips~\cite{heimerl2024,heimerl2025}, relativistic plasma mirrors~\cite{teubner2009} and electron--light entanglement.

BSV extends the harmonic cutoff because its rare strong shots reach intensities far above the mean~\cite{gorlach2023,eventzur2023}. Ground-state depletion limits the extension, since a shot that empties the ground state before its peak emits no harmonics at the peak. If depletion bounds the extension, the plateau end of the ensemble stops rising with the mean intensity. It then equals the single-atom end at a fixed multiple of the saturation intensity,
\begin{equation}
N^{\rm ens}_{-25}\simeq N_{-25}(c\,\Isat),
\label{eq:clamp}
\end{equation}
where $N_{-25}(I)$ is the $-25$~dB end of the single-atom spectrum at peak intensity $I$ and $\Isat$ the intensity at which a shot depletes 90\% of the ground state.

One criterion classifies an ensemble, the rise $\Gamma$ of its end from 0.35 to $0.7\,\Isat$ over a coherent driver's. The ensemble is clamped for $\Gamma<0.3$ and not clamped for $\Gamma>0.7$. At a carrier-envelope phase of zero we compare four models of hydrogen [Fig.~\ref{fig:clamp}(b)]. The SFA with ADK rates clamps ($\Gamma=\fClampRAdk$ with 24 nodes of the intensity law, \fClampRImp{} with importance-stratified nodes), and the 1D TDSE clamps partly (\fClampROneD). The SFA with Perelomov--Popov--Terent'ev (PPT) rates~\cite{ppt1966}, their channel sum taken from the next integer photon threshold~\cite{SM}, does not clamp (\fClampRPpt). The 3D TDSE of Qprop~\cite{bauer2006} clamps partly or not at all ($\Gamma=\fClampRThreeLow$ to \fClampRThreeHigh{} from \fClampThreeFrom{} to $\fClampThreeTo\,\Isat$, rising from 24 to 48 nodes). ADK, the rate that clamps, has an $\Isat$ \fClampIsatAdkOff\% below that of the 3D TDSE, while that of PPT lies within \fClampIsatPptOff\%. On a coarser grid the $\Gamma$ of ADK ranges from \fClampCepAdkLow{} to \fClampCepAdkHigh{} over fixed phases, and PPT clamps at $\pi/2$ (\fClampCepPptHalf). Averaged over the phase, as for a free-running pump, ADK clamps partly (\fClampCepAdkMean) and PPT does not (\fClampCepPptMean). With ADK rates the clamp weakens for longer pulses, at 1600~nm and at two modes, and it is absent at four and ten modes of the intensity law. Argon and xenon at 800~nm clamp [Fig.~\ref{fig:clamp}(c)]~\cite{SM}. The clamp factors of the drawn single-mode points that clamp, \fClampBandLow{} to \fClampBandHigh, overlap those of the points that do not, \fClampCOtherLow{} to \fClampCOtherHigh. The value of $c$ alone therefore does not show a clamp. The clamp depends on the rate model and the phase, not on depletion alone. For hydrogen, a 3D TDSE ensemble converged in its intensity law would decide between a partial clamp and none.

In the orbit model the photoelectrons do not clamp [Fig.~\ref{fig:clamp}(d)]. With depletion weights, the end of the ensemble's electron spectrum of argon rises \fClampElecRise{} times from 0.35 to $1.4\,\Isat$. The rise is set by the rare strongest shots, whose electron spectra keep extending with their intensity although their ground state is depleted. The certified electron clamp factor $c_e=\claimCThreeCe$ is the multiple of $\Isat$ at which a single shot ends where the ensemble does, and it is marginal. Its route requires the orbit model to agree with depleted SFA shots within \fClampCeTol\%. The comparison the library holds, for single-mode argon with PPT-type rates, differs by \fClampCeDiff\%, while $c_e$ uses the preset's ADK rates.

\subsection{Attosecond quantum optics}
\label{sec:atto}

\begin{figure*}[t]
\includegraphics[width=\textwidth]{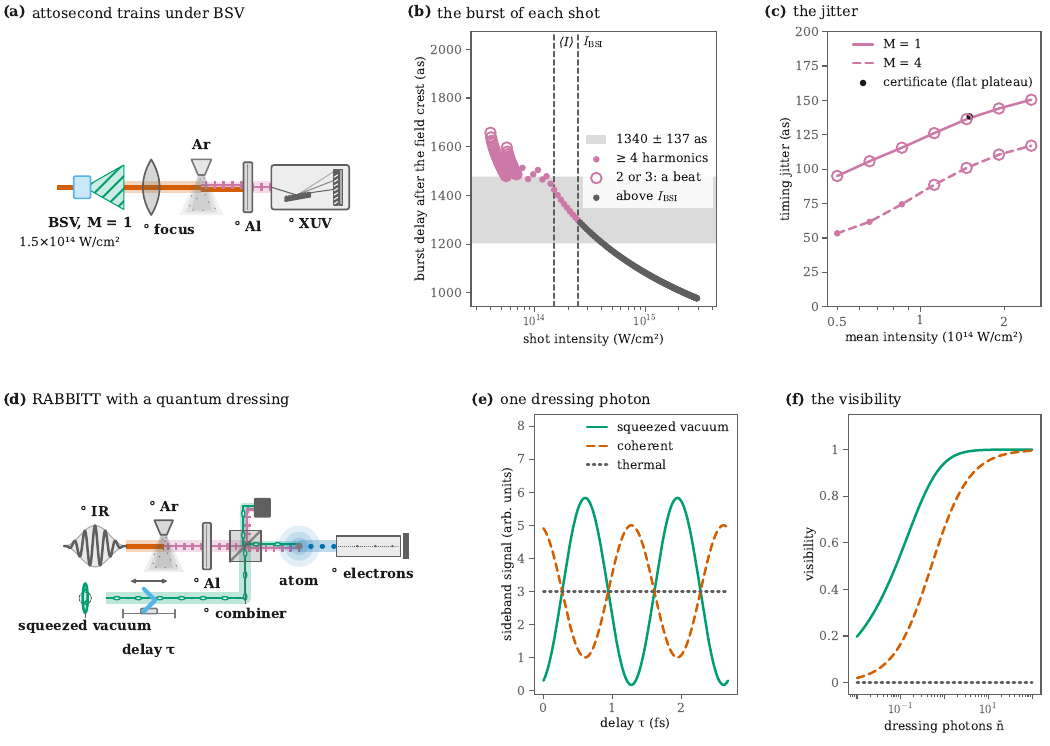}
\caption{Attosecond bursts under a quantum driver, and a quantum dressing field in RABBITT. (a)~Single-mode BSV ($\langle I\rangle=1.5\times10^{14}$~W/cm$^2$, 800~nm, 8 cycles) focused on argon, its harmonics H13--H25 through an Al filter as an attosecond train (focus, filter and extreme-ultraviolet detection drawn, not modeled, \bDrawn), in a single-atom ensemble. (b)~The delay of each shot's burst after the field crest against the shot's intensity, from classical return times of the short branch with a flat plateau. Points are filled for shots with four or more harmonics below their cutoff and open for two or three (a beat), and the band is the energy-weighted mean and spread. The view is outside the validity of its model, because shots above the barrier-suppression intensity $\IBSI$ (gray) carry \fAttoAbove\% of the weight. (c)~The jitter against the mean intensity for one and four modes, open where more than 10\% of the weight lies above $\IBSI$, with the certificate (black). (d)~RABBITT, with harmonics from a driver and a gas and a dressing mode delayed by $\tau$ combined on a target atom, the squeezing phase assumed locked to the harmonics (driver, gas, filter, combiner and electron spectrometer drawn, not modeled, \bDrawn). (e)~A sideband against the delay for a dressing of one mean photon. (f)~The sideband's visibility, Eq.~(\ref{eq:visibility}), against the mean photon number of the dressing.}
\label{fig:atto}
\end{figure*}

The attosecond modules compute trains under quantum drivers and RABBITT (reconstruction of attosecond beating by interference of two-photon transitions) with quantum light~\cite{dubois2026}. They also hold attosecond quantum interferometry~\cite{riveradean2025aqi}, electro-optic sampling~\cite{beneachelmus2019}, streaking with a quantum field~\cite{stammer2026streak}, KRAKEN tomography~\cite{laurell2025} and photoelectron--ion entanglement~\cite{vrakking2021,ruberti2024}.

Under single-mode BSV every shot is an attosecond train of its own intensity, and the timing of its bursts moves with that intensity [Fig.~\ref{fig:atto}(b)]. With classical return times on the short branch and a flat plateau, \fAttoEmpty\% of the shots make no burst. The bursts of the other shots spread by \fAttoSpread~as about their energy-weighted mean. The library certifies this jitter, \claimCSevenJitter~as at the preset's intensity. The registry holds it as an open prediction with a model range of $-\fAttoRegModel$~as. The number cannot be taken at face value. Of the burst energy, \fAttoAbove\% comes from shots above the barrier-suppression intensity, where the return times of a tunneled classical electron do not apply, and the model has no ground-state depletion. With the amplitudes of the SFA with depletion in place of its flat plateau, the jitter is \fAttoSfa~as. Its rise with the mean intensity [Fig.~\ref{fig:atto}(c)] rests mostly on points outside the model's validity.

A quantum dressing field changes RABBITT itself [Figs.~\ref{fig:atto}(d)--\ref{fig:atto}(f)]. A sideband is reached by absorbing a dressing photon after one harmonic or by emitting one after the next. The two paths interfere only through the field's anomalous moment. For paths of equal strength and a squeezing phase locked to the harmonics, the visibility is
\begin{equation}
\Vis=\frac{2|\langle\hat a^2\rangle|}{\langle\hat a^\dagger\hat a+\hat a\hat a^\dagger\rangle}=\frac{2|\langle\hat a^2\rangle|}{2\bar n+1},
\label{eq:visibility}
\end{equation}
which is $2\bar n/(2\bar n+1)$ for a coherent dressing, $2\sqrt{\bar n(\bar n+1)}/(2\bar n+1)$ for squeezed vacuum and zero for thermal light or an unlocked phase. At one mean photon a squeezed dressing gives \fAttoVisSq{} where a coherent one gives \fAttoVisCoh. Squeezed vacuum has no mean field, yet it phases the sideband better than coherent light of the same energy, because its photons come in pairs of definite phase. A sideband's visibility thus measures $|\langle\hat a^2\rangle|$ of a dressing field of a few photons. This requires the phase of the field to be locked to the harmonics (derived, for instance, from the driver's second harmonic). It also requires its mode to be confined enough to receive most of the photons the electron emits at $\omega$, since emission into the other modes adds to the denominator of Eq.~(\ref{eq:visibility}).

\subsection{Solids and quantum materials}
\label{sec:solids}

\begin{figure*}[t]
\includegraphics[width=\textwidth]{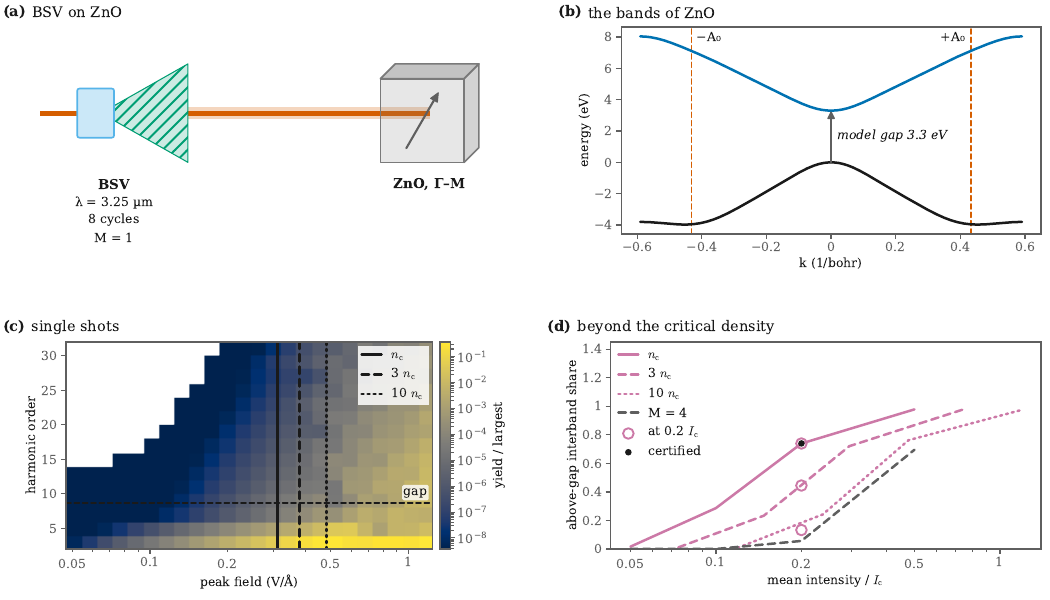}
\caption{Single-mode BSV drives the semiconductor Bloch equations of ZnO beyond their validity. (a)~Single-mode BSV at 3.25~$\mu$m (8 cycles) on ZnO, the field along $\Gamma$--M, its response computed by the SBE averaged over the zone. (b)~The bands of ZnO along $\Gamma$--M (a two-band model with the measured gap of 3.3~eV) and the excursion $\pm A_0=\pm E_0/\omega$ of an electron driven from the band edge at the critical-density field. The view makes no validity statement. (c)~The interband harmonics of single shots against their peak field, over the largest yield of the scan and blank below ten times the numerical floor. Lines mark the fields at which the conduction band holds the critical density $n_c=\fSolNc$~cm$^{-3}$, $3n_c$ and $10n_c$, and the order of the gap. (d)~The share of the above-gap interband yield carried by shots beyond each field, against the mean intensity over the intensity $\Ic$ of the $n_c$ field. It is shown for the three criteria and for four modes, with the points computed at $0.2\,\Ic$. Beyond these fields the two-band model is outside its validity. The black point is the certified share.}
\label{fig:solids}
\end{figure*}

The solid-state modules build tight-binding bands with their Berry phases and solve the SBE in three formulations~\cite{wilhelm2021}. They add excitons, quantum light in a solid~\cite{gothelf2025,riveradean2024bloch}, Chern insulators~\cite{haldane1988} and correlated electrons~\cite{silva2018,lange2024}.

A crystal driven by BSV meets a limit that an atom does not, the carriers its strong shots create. We take the response that the two-band SBE describe to end at the critical-density field. At that field a shot raises the carrier density in the conduction band to the critical density $n_c$, where the plasma frequency of the carriers reaches the driver's frequency. For ZnO driven along $\Gamma$--M at 3.25~$\mu$m, the above-gap interband harmonics of single shots rise steeply toward that field [Fig.~\ref{fig:solids}(c)]. At a mean intensity of a fifth of its intensity $\Ic$, the \fSolShotsBeyond\% of shots beyond it carry \fSolShareNc{} of the above-gap interband yield [Fig.~\ref{fig:solids}(d)]. A certified computation on the line $k_\perp=0$ of the zone, up to H20, gives \claimCFourShare. With the threshold at $3n_c$ the share is \fSolShareThree{} (\fSolShareThreeRef{} with refined fields), at $10n_c$ it is \fSolShareTen{} (\fSolShareTenRef), and with four modes of BSV, whose tail is lighter, it is \fSolShareFour. Two choices move the threshold. The critical density $n_c$ omits the background permittivity $\varepsilon_\infty$ of ZnO, which would raise the threshold $\varepsilon_\infty$-fold. The carrier density is the zone average without dephasing, because the phenomenological dephasing time of the harmonics (1~fs) turns virtual into real population and would raise the density \fSolDephasing-fold at 0.3~V/\AA. In the SBE alone, the above-gap interband harmonics of ZnO under single-mode BSV at this mean intensity thus come mostly from shots the model does not describe. The thresholds are limits of the model, not damage. Ghimire et al.\ observed above-gap harmonics of ZnO at about 0.6~V/\AA~\cite{ghimire2011}, above all three fields (\fSolFieldNc, \fSolFieldThree{} and \fSolFieldTen~V/\AA), and the library's comparison with their cutoff fails (Sec.~\ref{sec:evidence}).

\subsection{Atoms and molecules}
\label{sec:molecules}

\begin{figure*}[t]
\includegraphics[width=\textwidth]{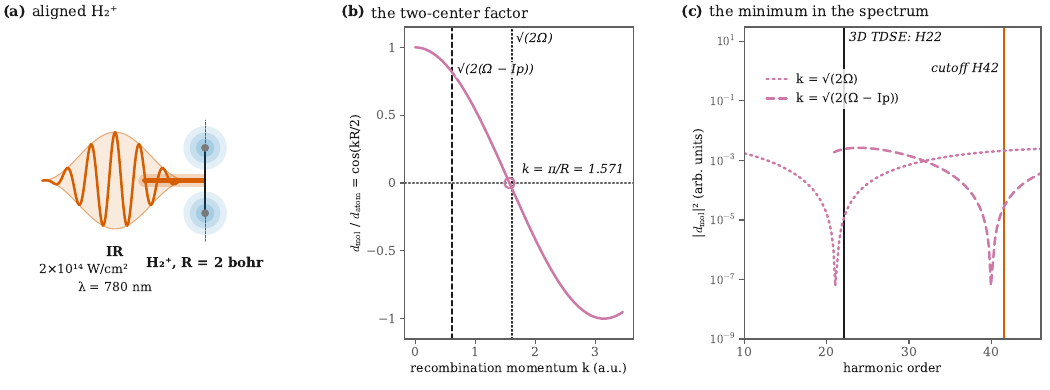}
\caption{The two-center minimum of aligned H$_2^+$ and the energy its electron returns with. (a)~H$_2^+$ aligned along the field ($R=2$~bohr) at 780~nm and $2\times10^{14}$~W/cm$^2$, computed by the 3D TDSE (partial waves to $l_{\max}=40$) for one short trajectory at constant amplitude, with the dipole gated to one half-cycle burst. The driver is drawn coherent because BSV plays no part in this route. (b)~The two-center factor $\cos(kR/2)$ of the $\sigma_g$ recombination dipole (plane waves, velocity form) against the momentum of the returning electron, with the certified minimum read as $k=\sqrt{2\Omega}$ (dotted) and as $k=\sqrt{2(\Omega-I_p)}$ (dashed). The view carries a caution because the upper end of the bracket of the minimum, the interval between the two readings, lies near the cutoff. (c)~The same dipole against the harmonic order, read both ways, with the certified minimum of the 3D TDSE (black) and the cutoff. The second reading is drawn above H\fMolDashedFrom, where $k^2>4\omega$.}
\label{fig:molecules}
\end{figure*}

The native 3D TDSE solves one-electron atoms and molecules in partial waves, with exterior complex scaling~\cite{scrinzi2010} and photoelectron spectra by surface flux~\cite{tao2012,mosert2016}. Many-electron modules add time-dependent configuration interaction singles (TDCIS)~\cite{greenman2010,pabst2013} and the time-dependent complete-active-space self-consistent field~\cite{sato2013}, and molecules come through PySCF~\cite{pyscf}.

The finding concerns the energy with which the recolliding electron enters the two-center interference of H$_2^+$~\cite{lein2002,vanderzwan2010}. For plane waves in the velocity form, the recombination dipole of a $\sigma_g$ orbital carries the factor $\cos(kR/2)$, which vanishes at $k=\pi/R$. The momentum $k$ of the returning electron may be read from the photon energy $\Omega$ as $k=\sqrt{2\Omega}$ or as $k=\sqrt{2(\Omega-I_p)}$. For $R=2$~bohr the two readings put the minimum at harmonic orders \fMolReadOne{} and \fMolReadTwo{} [Fig.~\ref{fig:molecules}(c)]. In full eight-cycle pulses of the 3D TDSE for aligned and tilted H$_2^+$ the readings use $R\cos\theta$. The minimum there is that of the ratio of the odd-harmonic intensities to those of an atom with the same $I_p$, searched between H15 and 0.95 of the cutoff order (H\fMolBandTop). It lies within two orders of the first reading at \fMolScanWithin{} of \fMolScanAngles{} angles up to \fMolScanMaxAngle$^\circ$. The odd orders lie two apart, so this estimator resolves two orders. Its band ends below the second reading at every angle, so the runs do not test that reading. The count therefore indicates, and does not establish, that the electron enters the interference with its momentum at the nuclei, $k=\sqrt{2\Omega}$, as Lein et al.\ found~\cite{lein2002}. The certified minimum of aligned H$_2^+$, from the dipole gated to one half-cycle burst, lies at $\Omega=\claimCFiveMinimum$~a.u.\ (H\fMolOrder), next to the first reading. The gate resolves \fMolGateOrders{} orders. The gated minimum does not follow the alignment, however, so the gate may set it~\cite{SM}. Nor does the minimum of the full pulse follow the bracket at the angle where it lies \fMolTiltOrders{} orders above the first reading. Both are reported as limits of validity.

\subsection{Free electrons and X-rays}
\label{sec:electrons}

\begin{figure*}[t]
\includegraphics[width=\textwidth]{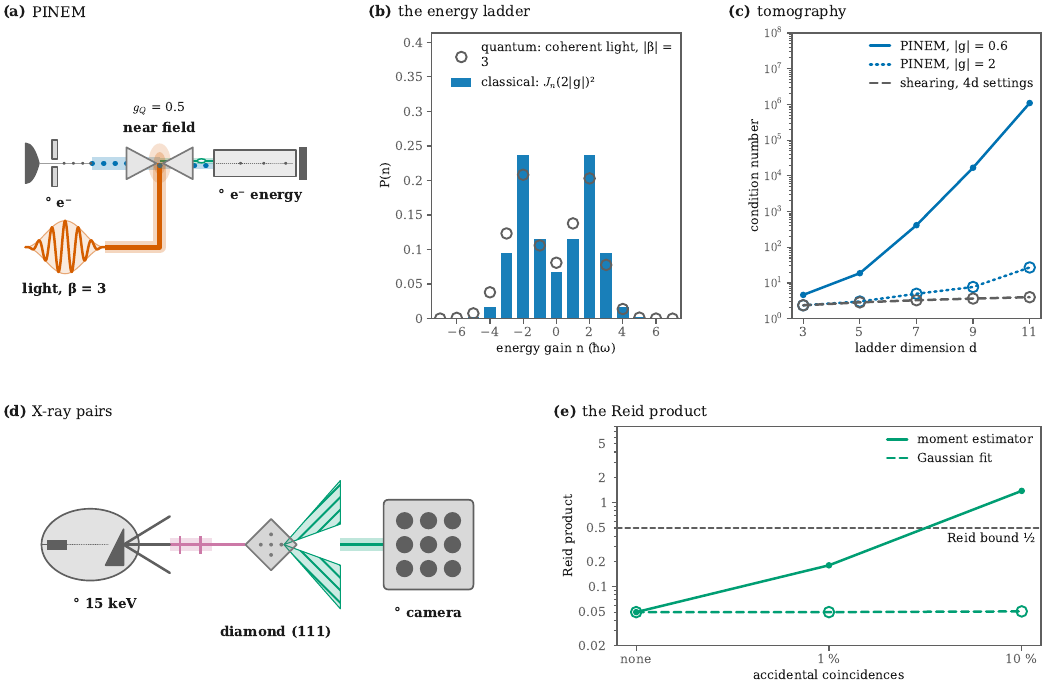}
\caption{Which free-electron and X-ray measurements are well posed. (a)~PINEM, a free electron and a coherent light mode $|\beta\rangle$ ($\beta=3$) in a near field of quantum coupling $g_Q=0.5$, with the electron's energy read by a spectrometer (source and spectrometer drawn, not modeled, \bDrawn). (b)~The PINEM energy ladder, classical [$J_n^2(2|g|)$, $g=g_Q\beta$] and with quantized coherent light (open). (c)~The condition number of the tomography of a $d$-level electron state against $d$, for PINEM spectrograms read over the whole output spectrum at $2d-1$ couplings of equally spaced phases and modulus 0.6 or 2, and for continuous-variable shearing tomography with $d$ shears of four phases each. (d)~X-ray pairs from a 15-keV synchrotron pump down-converted in diamond (111), with both photons of a pair on one Timepix3 camera (source and camera drawn, not modeled, \bDrawn)~\cite{goodrich2023}. (e)~The Reid product of an illustrative double-Gaussian pair (product 0.05, ten transverse modes) against the share of accidental coincidences, for the moment estimator (filled) and a Gaussian fit (open). Below the Reid bound of one half the pair steers.}
\label{fig:electrons}
\end{figure*}

The free-electron modules compute photon-induced near-field electron microscopy (PINEM)~\cite{barwick2009}, Ramsey interferometry~\cite{echternkamp2016}, electron tomography and quantum PINEM with heralded photons~\cite{kfir2019,dahan2023,feist2022}. The X-ray modules hold free-electron lasers, X-ray down-conversion and pair imaging~\cite{sofer2019,goodrich2023}, and nuclear cavity quantum electrodynamics~\cite{heeg2013,rohlsberger2010}.

The finding is which measurements determine what they claim to [Fig.~\ref{fig:electrons}]. With coherent light of $\beta=3$ and $g_Q=0.5$, the quantized PINEM ladder differs from the classical one by up to \fElxPinemDiff{} in probability, or up to \fElxPinemRel\% among its sidebands above 0.05, and is shifted to $\langle n\rangle=\fElxPinemMean$. A classical forward model holds only for $g_Q\ll1$. The inversion depends on the couplings [Fig.~\ref{fig:electrons}(c)]. Even read over the whole output spectrum, four spectrograms with couplings of phases 0 and $\pi/2$ fix \fElxRankWhole{} of the 25 parameters of a five-level state~\cite{SM}. Couplings of $2d-1$ equally spaced phases fix all $d^2$ parameters of a $d$-level state, with a condition number that depends on their modulus. At 0.6 it grows from \fElxCondFive{} at $d=5$ to \fElxCondNine{} at $d=9$ and \fElxCondEleven{} at $d=11$, and at 2 it reaches \fElxCondStrongMax{} at $d=11$. Continuous-variable shearing tomography with $d$ shears of four phases each reaches at most \fElxShearMax{}. At weak coupling a PINEM reconstruction of a large ladder therefore rests on its constraints, positivity among them, as much as on the data~\cite{oberender2026}. For X-ray pairs the question is whether the position--momentum correlation of a pair beats the Reid bound of Einstein--Podolsky--Rosen steering~\cite{reid1989}. Accidental coincidences push the moment estimator of the Reid product across the bound. A Gaussian fit does not cross it [Fig.~\ref{fig:electrons}(e)], because it discards the accidental background that a steering claim cannot assume away. In the experiment of Goodrich et al.~\cite{goodrich2023} the accidentals outnumber the pairs before the energy and momentum selections. The momentum selection constrains the correlation to be tested, and one camera plane records one of the two conjugate variables. At the reported \fElxRate{} pairs per hour, the \fElxCoinc{} coincidences that fix each width to 5\% take \fElxMinutes~min per configuration (\fElxMinutesOld~min at the 317 pairs per hour of Ref.~\cite{borodin2016}).

\subsection{Structured and chiral fields}
\label{sec:symmetry}

\begin{figure*}[t]
\includegraphics[width=\textwidth]{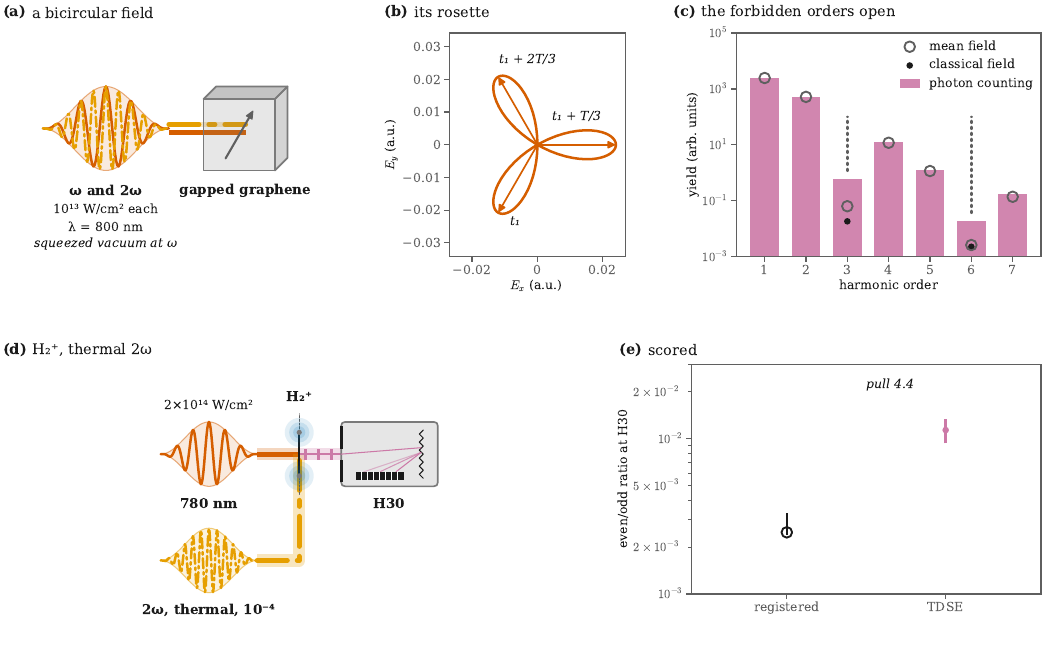}
\caption{Fluctuations of the driver open harmonics that its symmetry forbids. (a)~A bicircular driver, $\omega$ and $2\omega$ counter-rotating ($1.0\times10^{13}$~W/cm$^2$ in each color, 800~nm, a 12-cycle flat top between two-cycle ramps), on gapped graphene. A linearly polarized squeezed-vacuum mode at $\omega$ is added (Husimi rms fields 0.004 and 0.0005~a.u.\ against 0.012~a.u.\ per color). (b)~The rosette of the classical field, which allows the orders $3n\pm1$ and forbids the orders $3n$ (dotted in c). (c)~The yields per order from the SBE on a $k$ grid of $\fSymNk\times\fSymNk$ points that the crystal's rotations map onto itself. They are averaged over \fSymShots{} shots (photon counting, bars), taken from the shots' mean current (mean field, open), and computed for the classical field alone at the forbidden orders (filled). (d)~Aligned H$_2^+$ under a coherent 780~nm driver at $2\times10^{14}$~W/cm$^2$ and a thermal $2\omega$ mode of relative field $\epsilon=0.01$ ($10^{-4}$ in intensity), which breaks inversion symmetry. (e)~The even-to-odd ratio at H30, registered from the half-cycle response of the 3D TDSE and computed by the 3D TDSE of 40-cycle pulses (bars show the budget and the largest change of the window and of the numerics).}
\label{fig:symmetry}
\end{figure*}

The modules derive selection rules from dynamical symmetries~\cite{neufeld2019floquet}, drive atoms and solids with bicircular fields, and compute chiral media~\cite{ayuso2019,beaulieu2017}, vortex and vector beams and orbital-angular-momentum pairs.

A field invariant under a rotation by $2\pi/3$ combined with a time shift of a third of its period forbids the harmonics $3n$ of a three-fold crystal. Fluctuations of the driver break that symmetry shot by shot, and forbidden harmonics induced by the fluctuations of quantum light have been predicted~\cite{stammer2026bicirc,prabhu2026,stammer2026sym}. The library computes the effect in gapped graphene [Fig.~\ref{fig:symmetry}(c)]. The squeezed mode has an rms field of a third of each color's, a strength chosen for illustration, and the grid has $\fSymNk\times\fSymNk$ points. Over \fSymShots{} shots, H3 and H6 carry \fSymPcThree\% and \fSymPcSix\% of the yield of their stronger allowed neighbor in photon counting (changed by \fSymConvThree\% and \fSymConvSix\% from $\fSymNkCoarse\times\fSymNkCoarse$ points, with relative standard errors of \fSymSeThree\% and \fSymSeSix\%). In the mean current of the same shots they carry \fSymMfThree\% and \fSymMfSix\%, near the classical floor. For the classical field alone the forbidden orders fall as the grid is refined (H6 at \fSymClCoarseSix\% of its neighbor at $8\times8$ points and \fSymClSix\% at $\fSymNk\times\fSymNk$), a numerical floor. The ratio of a forbidden to an allowed order thus measures the driver's fluctuations, which a mean-field description of the same shots does not capture.

The same idea applied to inversion symmetry gave the library a registered prediction [Fig.~\ref{fig:symmetry}(e)]. A weak thermal $2\omega$ mode should give aligned H$_2^+$ even harmonics. The even-to-odd ratio at H30 was registered as \fSymReg{} (budget $-\fSymRegLow/{+}\fSymRegHigh$) from the half-cycle response of the 3D TDSE. The 3D TDSE of 40-cycle pulses gives \fSymTdse{} ($\pm\fSymTdseErr\%$), \fSymRatio{} times the registered value, with a pull of \fSymPull. The prediction is scored inconsistent. Its budget held the gate of the trajectory and the linear response, but did not cover the difference between a half-cycle response and a 40-cycle pulse.

\subsection{Detection and inference}
\label{sec:certification}

\begin{figure*}[t]
\includegraphics[width=\textwidth]{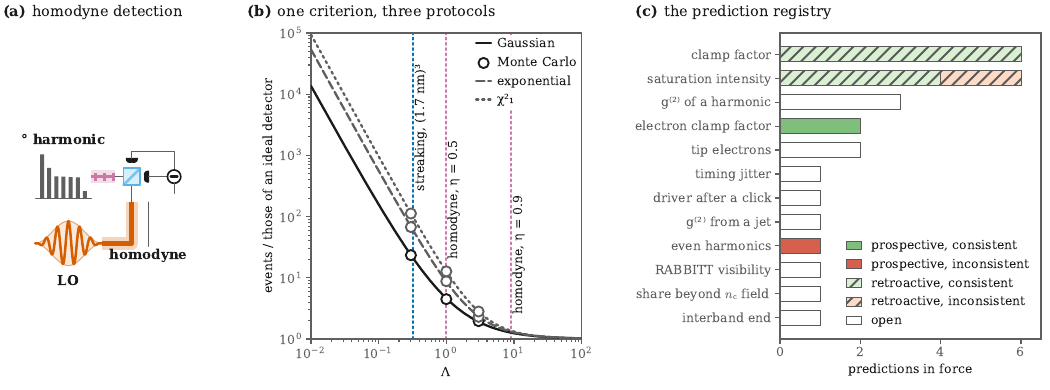}
\caption{Certifying quantum light, and scoring the library's predictions. (a)~Balanced homodyne detection of a harmonic mode against a local oscillator (the harmonic mode drawn, not modeled, \bDrawn). (b)~The events that a variance-based certification of squeezing needs ($V=0.35$ against the vacuum's 0.5, a $2\sigma$ test with 95\% power), over those of an ideal detector, against $\Lambda$. Lines show Eq.~(\ref{eq:criterion}) for Gaussian, exponential and $\chi^2_1$ intrinsic noise (excess kurtosis 0, 6 and 12), and open points its Monte Carlo (500 trials per point). Dotted lines show homodyne detection at efficiencies 0.9 and 0.5 [$\Lambda=\eta/(1-\eta)$] and streaking with a dressing mode confined to $(\fCertSide~{\rm nm})^3$. (c)~The registered predictions in force, by question. Each is open, scored after registration (prospective), or registered after the result it scores was stored (retroactive), and each scored one is consistent within systematic ranges or inconsistent.}
\label{fig:certification}
\end{figure*}

The last area turns computations into claims. It holds imperfect detectors, calibration~\cite{klyshko1980}, nonclassicality witnesses, homodyne tomography~\cite{lvovsky2009}, Bayesian inference, claims certified from laboratory data, experiment design and continuous-variable key distribution~\cite{laudenbach2018}.

Its first finding is a closed form for the cost of a claim of squeezing when every detected event carries noise of its own [Fig.~\ref{fig:certification}(b)]. A test that the variance of a quadrature lies below the vacuum's uses $N$ events of the signal and $N$ of the vacuum, with Gaussian statistics and the same detector noise. At a given significance and power it needs
\begin{equation}
N=N_\infty\,\frac{(V_0+\sigma_n^2)^2+(V+\sigma_n^2)^2+\kappa_n\sigma_n^4}{V_0^2+V^2}
\label{eq:criterion}
\end{equation}
events (the variance of a sample variance). Here $N_\infty$ is the number a noiseless detector needs, $V$ and $V_0$ are the variances of the squeezed quadrature and of the vacuum, and $\sigma_n^2$ and $\kappa_n$ are the variance and excess kurtosis of the intrinsic noise of one event. For a weak signal and Gaussian noise the cost is $(1+1/\Lambda)^2$, set by the ratio $\Lambda=V_0/\sigma_n^2$ of the quantum noise to the intrinsic noise of one event. Homodyne detection at an efficiency of 0.9 needs \fCertHomNine{} times the events of an ideal detector, and at 0.5 it needs \fCertHomFive{} times. Streaking reads a dressing field through the momenta of photoelectrons, each with the intrinsic width of its wave packet. With an intrinsic momentum variance of 0.01~a.u.\ and one field realization per electron, a dressing mode confined to $(\fCertSide~{\rm nm})^3$ gives $\Lambda=\fCertRhoConf$, and a claim needs \fCertStreak{} times the events. A free-space focus of 1000~$\mu$m$^3$ gives $\Lambda=\fCertRhoFree$ and \fCertFree{} times. The electrons of one shot sample one field, so $N_e$ of them per shot raise $\Lambda$ $N_e$-fold. Certifying the squeezing of a dressing field by streaking, as proposed in Ref.~\cite{stammer2026streak}, therefore requires a field confined to nanometers or of order $1/\Lambda$ electrons per shot.

The second finding is the state of the library's own predictions [Fig.~\ref{fig:certification}(c)]. Of the \fCertLive{} registered predictions in force (not superseded), \fCertOpen{} are open. Another \fCertProspective{} were scored after their registration (\fCertProCons{} consistent, \fCertProIncons{} inconsistent), and \fCertRetro{} were registered after the result that scores them was stored (\fCertRetroCons{} consistent, \fCertRetroIncons{} inconsistent). No score lies within the statistical uncertainty of the computation that scores it. The \fCertProCons{} prospective scores counted consistent, both of the electron clamp factor, lie \fCertPullA{} and \fCertPullB{} standard deviations of that computation from their registrations. Every consistent score is consistent only within systematic ranges~\cite{SM}, and every score compares a registration with a computation of the library, none with a measurement.

\section{Evidence and reproduction}
\label{sec:evidence}

The \nChecks{} checks of the validation suite are the evidence behind the numbers above, and all of them pass. A further \nLimits{} comparisons lie outside the documented domain of the model they test, or compare independent codes beyond their stated agreement. They are reported as limits of validity. By the class of their reference, \nEvCF{} checks compare with a closed form, \nEvMI{} with a model of illustrative parameters and \nEvMP{} with the parameters or values of a publication, measured values among them. Another \nEvIC{} compare with an independent code on the same problem, \nEvRD{} with reproduced measured data, \nEvXR{} with the stored output of a code read without a library computation, and \nEvAR{} with arithmetic. The independent codes are QuTiP and its PIQS module~\cite{johansson2012,qutip5,shammah2018}, The Walrus~\cite{gupt2019}, CUED~\cite{wilhelm2021}, PySCF~\cite{pyscf}, eTraj.jl~\cite{zhu2025} and Qprop~\cite{bauer2006}. The stored outputs include those of SCID~\cite{patchkovskii2016}, Octopus~\cite{tancogne2020} and Luna.jl~\cite{brahms2026}. Five comparisons between codes are limits of validity, and the Supplemental Material~\cite{SM} gives each with its value and its criterion. Among them are the harmonics of the native 3D TDSE against Qprop for argon at 1600~nm and those of the library's TDCIS against RMT~\cite{brown2020}. Of the \nEvRD{} reproductions of measured data, \nEvRDFree{} are measured values predicted without a free parameter (Sec.~\ref{sec:bsv}), \nEvRDFitted{} are values of a model fitted to the same data or slopes refitted from them, and \nEvRDSummary{} are $\chi^2$ summaries of these values.

Four limits of this evidence bear on the findings. First, the findings are predictions of models. Only Sec.~\ref{sec:bsv} reproduces measured data, and the comparison of Sec.~\ref{sec:solids} with a measured cutoff fails. Second, only the answers of Secs.~\ref{sec:hhg}--\ref{sec:molecules} are certified. A verdict is that of a route's stated conditions, which may go untested (Fig.~\ref{fig:scenario}) and are not sufficient (Sec.~\ref{sec:hhg}). Third, the support status the library gives a claim counts the passing checks of its records, whatever they test, and ignores their limits of validity unless the claim names them. The claim on ZnO is supported in this sense, although its record's comparison with the measured cutoff fails. The Supplemental Material~\cite{SM} states each claim with its evidence. Fourth, every score of the registry is internal to the library.

Release \libVersion{} of the library produces every computed number and every plot of this paper from its stored results, the validation suite or the repository. The reproduction has four levels~\cite{SM}. Level~0 checks an installation (\nReproLZeroTests{} of the suite's \nTests{} tests, \nReproLZeroMin~min in \reproLZeroProcesses{} on a machine of \nReproCPUs{} cores). Level~1 rebuilds every number and figure of the paper from the stored results (\nReproLOneMin~min). Level~2 recomputes the results that fit a workstation, and level~3 lists the long cluster runs with their returned data.

\section{Outlook}
\label{sec:conclusion}

The emergence of intense quantum light opens a new frontier in strong-field and attosecond science, in which the quantum state of the driving radiation becomes a degree of freedom for controlling nonlinear light--matter interactions. A central insight emerging from our studies is that the fluctuations responsible for the distinctive response of quantum-driven systems can also expose the limitations of established theoretical descriptions. In particular, the physical reliability of a prediction cannot be assessed solely at the mean driving intensity when rare fluctuations dominate the observable. By connecting quantum-state descriptions, matter dynamics, and experimentally accessible observables, \uq{} provides a framework for investigating this interplay and identifying the conditions under which new physics may emerge.

Several experimental directions follow naturally from our results. Measuring the photon correlations $\gtwo$ of high harmonics as a function of gas-jet pressure and position would elucidate how propagation modifies the quantum statistics of the emitted radiation (Sec.~\ref{sec:hhg}). Shot-resolved measurements of attosecond burst timing under BSV excitation could probe electronic dynamics during the strongest field fluctuations (Sec.~\ref{sec:atto}), while correlating above-gap harmonic emission with single-shot carrier densities in ZnO could reveal the role of highly excited carriers in quantum-driven solids (Sec.~\ref{sec:solids}). Tracking the spectral endpoints of harmonics and photoelectrons as a function of the mean BSV intensity would provide complementary tests of competing descriptions of ionization and ground-state depletion (Sec.~\ref{sec:clamp}). These experiments motivate theoretical developments that include self-consistent propagation of quantum-driven harmonics, convergence of three-dimensional TDSE ensembles, and many-electron dynamics under quantum driving fields, all of which can be incorporated into the extensible architecture of \uq{}.

Looking ahead, we envision \uq{} as a community platform for establishing a predictive understanding of quantum-driven nonlinear phenomena, facilitating the exchange of theoretical models, reproducible calculations, and experimental benchmarks across traditionally distinct research communities. Ultimately, the convergence of quantum optics, strong-field physics, attosecond science, and quantum materials research could enable the engineering of electronic dynamics through tailored quantum states of light, while exploiting nonlinear interactions with matter to generate, manipulate, and characterize quantum radiation across unprecedented frequency and timescale regimes.

\section*{Data and code availability}

The library is released under the MIT license at \href{https://github.com/paymanprime/ultrafastQ}{\texttt{github.com/paymanprime/ultrafastQ}} (release \libVersion, archived on Zenodo as \href{https://doi.org/10.5281/zenodo.25430085}{doi:10.5281/zenodo.25430085}) with its stored results, its validation suite and the \nTutorials{} notebooks. The sources of the paper and of its Supplemental Material, with the scripts that draw their figures from the stored results, are available from the authors upon reasonable request.

\bibliography{refs}

\end{document}


\title{Supplemental Material for ``\uq: an open-source library for strong-field and attosecond quantum optics''}

\author{Payman Kazemikhah}
\email{payman@princeton.edu}
\affiliation{Department of Chemistry, Princeton University, Princeton, New Jersey 08544, USA}
\affiliation{Laboratory for Topological Quantum Matter and Advanced Spectroscopy, Department of Physics, Princeton University, Princeton, New Jersey 08544, USA}
\author{Ruolun Zhang}
\affiliation{Laboratory for Topological Quantum Matter and Advanced Spectroscopy, Department of Physics, Princeton University, Princeton, New Jersey 08544, USA}
\author{Byunghoon Kim}
\affiliation{Department of Chemistry, Princeton University, Princeton, New Jersey 08544, USA}
\affiliation{Laboratory for Topological Quantum Matter and Advanced Spectroscopy, Department of Physics, Princeton University, Princeton, New Jersey 08544, USA}
\author{Xiangyu Luo}
\affiliation{Laboratory for Topological Quantum Matter and Advanced Spectroscopy, Department of Physics, Princeton University, Princeton, New Jersey 08544, USA}
\author{Zachary Ducorsky}
\affiliation{Laboratory for Topological Quantum Matter and Advanced Spectroscopy, Department of Physics, Princeton University, Princeton, New Jersey 08544, USA}
\author{Yu-Peng Zhu}
\affiliation{Laboratory for Topological Quantum Matter and Advanced Spectroscopy, Department of Physics, Princeton University, Princeton, New Jersey 08544, USA}
\author{Md. Shafayat Hossain}
\affiliation{Quantum Materials Intelligence \& Nano Devices (QMIND) Lab, Department of Materials Science and Engineering, University of California, Los Angeles, California 90095, USA}
\author{M. Zahid Hasan}
\email{mzhasan@princeton.edu}
\affiliation{Laboratory for Topological Quantum Matter and Advanced Spectroscopy, Department of Physics, Princeton University, Princeton, New Jersey 08544, USA}

\date{December 30, 2026}

\begin{abstract}
This Supplemental Material complements the main text in four parts. It gives the architecture of the library \uq{}
(Sec.~\ref{sec:arch}), and worked examples executed with release \libVersion{} and printed with their output
(Sec.~\ref{sec:examples}). It adds one further result of each area of physics with its figure (Sec.~\ref{sec:results}).
It then describes the validation of the library, with its checks by the class of their reference, its comparisons with
independent codes, its limits of validity and the claims of the main text with their evidence
(Sec.~\ref{sec:validation}). The library produces every number, table and figure from its stored results. Its visual
layer draws every figure, and a physical result is drawn with the setup of its computation.
\end{abstract}

\maketitle

\section{Architecture of the library}
\label{sec:arch} Section~\ref{MAIN-sec:arch} of the main text outlines the conventions, the state cores, the drivers
and media, and the platform. This section gives the structure beneath them. It covers the layers of the package, the
model hierarchy, the routes and their verdicts, and the certificates. It then describes the evidence graph with the
claims and the registry of predictions, the visual layer, the plugin interface, and the build and reproduction of
the papers. The abbreviations are those of the main text. BSV stands for bright squeezed vacuum, HHG for high-harmonic
generation, SFA for the strong-field approximation, TDSE for the time-dependent Schr\"odinger equation and POVM for a
positive operator-valued measure. ADK and PPT name the ionization rates of Ammosov, Delone and
Krainov~\cite{ammosov1986} and of Perelomov, Popov and Terent'ev~\cite{ppt1966}.

\subsection{Layers and packages}
\label{sm:layers} The package has \igNamespaces{} namespaces, \igSubpackages{} subpackages and \igModules{} top-level
modules. They are ordered by role in five layers (\texttt{api\_\allowbreak{}stability.\allowbreak{}LAYERS}).
\begin{itemize} \item \emph{Foundations} hold the conventions and units, the state representations, the numerics,
provenance, the few-mode quantum electrodynamics, the three-dimensional TDSE and the many-body and tensor-network
solvers. \item The \emph{core machinery} holds the multimode Gaussian core, the non-Gaussian core, modes, channels,
measurements and POVMs, observables, phase space and symmetry. \item The \emph{sources and engines} are the drivers and
the BSV source, the media, the ensembles, quantum HHG and its sidebands, solids, open systems, the hybrid matter--field
states and structured light. \item The \emph{analysis and protocols} are strong-field physics, propagation, attosecond
interferometry, X-ray quantum optics, experimental design and the visual layer. \item Finally, \emph{the laboratory
interface} holds measured data, optimization, the validation suite and its evidence, the model hierarchy, scenarios and
questions. \end{itemize} The module-level import graph has \igModuleEdges{} edges between namespaces. Its layering is
written as \qualContracts{} import contracts, generated from the registry of layers. No namespace imports a higher
layer except through one of the \qualRegisteredImports{} registered upward imports, and the lower three layers never
import the evidence and data layers. A test holds the import graph to the registry. Every namespace lies in a layer,
every upward edge is registered, and the module-level graph has no cycle.

\subsection{The model hierarchy}
\label{sm:hierarchy} 
\begin{figure*}[t]
\includegraphics[width=\textwidth]{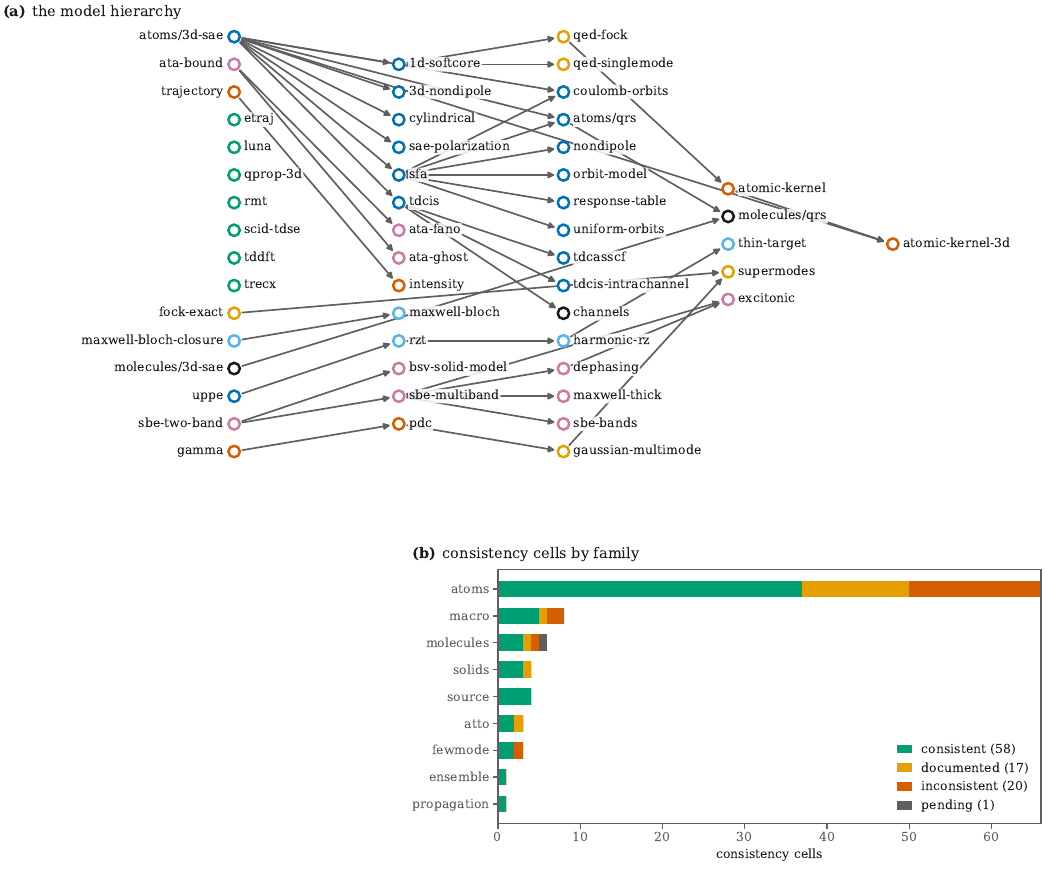}
\caption{The model hierarchy and its consistency cells. (a)~The \hierLevels{} levels of the library's model hierarchy and its
links. An arrow runs from a level to each level that is calibrated or validated against it. Most arrows run from a
more complete model to its approximation, from the 3D TDSE to the 1D TDSE and to the strong-field approximation, and
from the strong-field approximation to the orbit model. The levels are colored by their family (seven colors,
repeated). The view \texttt{hierarchy\_\allowbreak{}graph} draws the hierarchy as registered, and no check bounds a
drawing, so its validity is unknown. (b)~The \hierCells{} consistency cells, each comparing two levels, by the family
of the approximate level and by their stored status, which is consistent within the cell's tolerance, a documented
difference, inconsistent, or pending (\texttt{hierarchy.\allowbreak{}consistency\_\allowbreak{}matrix(compute=True)}
recomputes them).}
\label{fig:hierarchy}
\end{figure*}

Every model is registered as a level of the model hierarchy (\texttt{hierarchy}). A level states
its assumptions, a predicate for the systems it applies to, its outputs, the level it approximates and the records of
the validation suite that test it. Each of the \hierLevels{} levels names at least one record
[Fig.~\ref{fig:hierarchy}(a)]. A consistency matrix compares two levels on a shared observable at stated parameters.
It labels the pair consistent within the cell's tolerance, a documented difference (recorded without a tolerance),
inconsistent, or pending (a comparison that has not converged). Of its \hierCells{} cells
[Fig.~\ref{fig:hierarchy}(b)], \hierConsistent{} are consistent, \hierDocumented{} documented, \hierInconsistent{}
inconsistent and \hierPending{} pending. Each cell is built from shipped data and computations, never from typed
numbers. Each is also carried by a check of the validation suite, an inconsistent cell by a limit of validity
(Sec.~\ref{sm:limits}) and the pending cell by its unavailable route. The inconsistent cells mark where an
approximation fails. Among them are the SFA's $g^{(2)}$ at H3 and its photoelectron plateau against the 3D TDSE, the
$(r,z,t)$ propagation against the peak-intensity model, and quantitative rescattering against three-dimensional
harmonics. In a thin jet the thin-target model and the $(r,z,t)$ propagation agree by construction, here to
\hierThinRzt{}.

\subsection{Routes and their verdicts}
\label{sm:routes} A question is answered through a route, a registered way to compute it. The route states the driver
kinds it takes and how it averages over the driver (in phase space, as a mixture, through moments or in the mean
field). It also states its observable and photon order, its conditions and its assumptions. A route refuses a driver
it does not take before anything runs (Sec.~\ref{sm:ex-route}). A question with several routes has a chooser that
picks one from the scenario. The photon statistics of a harmonic take the positive-$P$ route for a coherent or thermal
driver, whose $P$ function is a probability, and the Wigner route for BSV. The $g^{(2)}$ of a jet takes the
thin-target route for a jet shorter than a tenth of the Rayleigh length at the focus, and the focused-jet route
otherwise. Each driver enters with its own intensity law. For degenerate BSV of $M$ modes it is a gamma law of shape
$M/2$, and for one arm of an $M$-mode twin beam a gamma law of shape $M$. Thermal light has an exponential law, and
coherent light has none. Every answer carries the route's validity for its scenario beside the question's own, and its
verdict is the worse of the two. It is valid, marginal (a condition of the route not met, or a certificate that has
not converged) or invalid. For an average in phase space the operator ordering is judged from the error
$k^2g^{(k-1)}/(g^{(k)}\bar n)$ of the observable's photon order $k$, and is marginal above 1\%. A condition that the
scenario cannot test leaves the verdict valid.

\subsection{Questions and certificates}
\label{sm:certificates} With \texttt{certify=True} a question recomputes its answer on a fixed schedule of one
convergence parameter and returns a certificate. The certificate holds the parameter, its schedule, the observable at
each step, the tolerance and whether the last change is within it (Sec.~\ref{sm:ex-certified}). Convergence is a rule
(\texttt{benchmarks.\allowbreak{}certificate\_\allowbreak{}policy}). For each solver or method the policy states the
parameters a certificate varies, the tolerance on its observable and the schedule. For a driver ensemble the node
number goes from $n$ to $1.5n$ until the $-25$~dB end moves by less than one order. For the strong-field approximation
the samples per cycle rise until the end moves by 0.1 order. For the Fock engines the cutoff steps by one and the grid
spacing halves until the observable moves by 1\%. A Monte Carlo runs four seeds at $n$ and $2n$. The policy judges the
change a certificate reached, not the tolerance it was run with. A quantity without a tolerance (a photon statistic, a
share, a minimum) is held to a precision rule. A printed number carries no decimal finer than half the last change of
its certificates. Of the \nCertQuestions{} certifiable questions, \nCertQuestionsMeet{} meet the policy. The exception
is the ensemble cutoff, whose time sampling is certified but whose Monte Carlo over shots is not. At its default of 128
shots the end of the BSV ensemble rests on its rarest strong shots and is uncertain by a few orders, so the answer is
marked marginal. A validation check that reports an expensive result carries its certificate. A missing certificate, or
one below the policy, makes the check unconverged, apart from passed and failed (\nChecksUnconverged{} in this
release).

\subsection{The evidence graph, the claims and the registry of predictions}
\label{sm:evidence} 
\begin{figure*}[t]
\includegraphics[width=\textwidth]{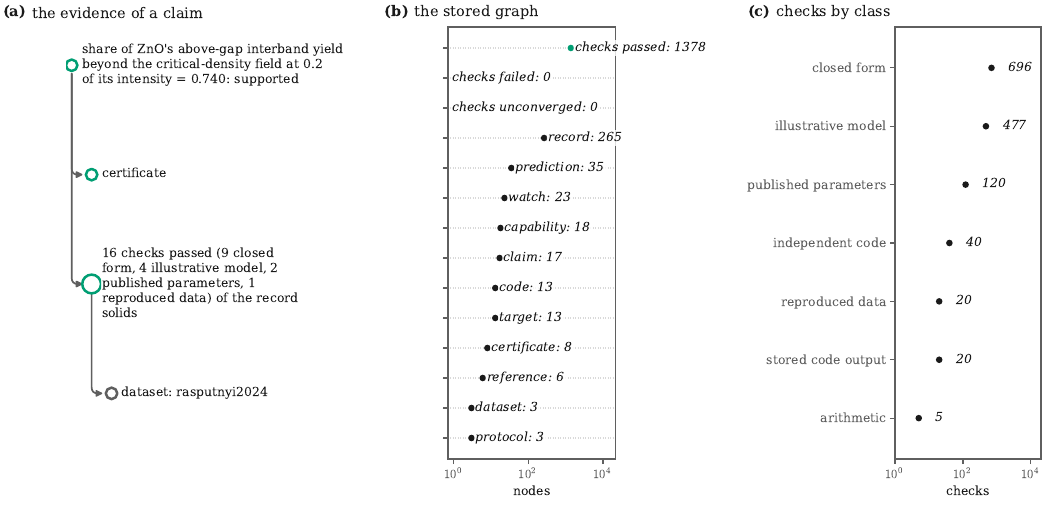}
\caption{The evidence graph and the claims. (a)~The evidence behind one claim of the main text, the share of ZnO's above-gap
interband yield beyond the critical-density field at 0.2 of its intensity. The view shows the claim, its certificate
and the checks of the records behind it, grouped by record and outcome, counted by the class of their reference and
layered from the claim down (the mechanism view \texttt{evidence\_\allowbreak{}graph}). It calls the claim supported
because the library counts the 16 passing checks of its record as support, whatever they test (closed-form checks of
other models among them). It leaves out the record's one failed check, the harmonic cutoff of ZnO against the
measurement of Ghimire et al.\ (2011). A failed check of a record that is not one of the claim's own does not enter its
verdict. (b)~The stored evidence graph, with its \nEvidenceNodes{} nodes and the checks by status (\fEvPassed{} passed,
\nKnownFailures{} failed, \nChecksUnconverged{} unconverged). The other nodes are counted by kind, as records,
registered predictions, watches (published results the library tracks without reproducing), capabilities, claims,
codes, targets (what a record checks), certificates, references, datasets and protocols (how a dataset is reproduced).
(c)~The \nChecks{} checks by the class of their reference, the classes of (a). The reference is a closed form, a model
of illustrative parameters, the parameters of a publication, an independent code, the stored output of a code,
reproduced measured data, or arithmetic. Of the checks, \fEvExternal{} (\fEvExternalPct~\%) compare with an independent
code, a code's output or measured data.}
\label{fig:evidence}
\end{figure*}

The evidence graph (\texttt{benchmarks.evidence}) connects the checks with their evidence
classes, the records, the independent codes that the checks name, the questions (capabilities), the stored
certificates, the registered predictions and the claims of the papers. A check tests a record or a code, and a
capability is backed by the checks of its records. A certificate certifies a capability, and a prediction predicts a
capability and may supersede another. A claim is supported by checks, certificates and predictions. At release
\libVersion{} the graph has \nEvidenceNodes{} nodes and \nEvidenceEdges{} edges (Fig.~\ref{fig:evidence}). Its
queries give the evidence behind any node, what lies below a gate, and what changed between two releases.

\emph{Claims.} A claim is a number of the papers (\texttt{benchmarks.claims}). Its value is read from its source and
never typed. The source is a stored certificate, the computed value of a check, a registered prediction, or a count of
the suite. Its verdict is mechanical. A claim is supported when every bound check exists and passes, the passing
evidence carries the required classes and every required certificate converged. It is not converged when only a
certificate is missing or unconverged, and unsupported otherwise. The generator of the papers writes a claim's macro
only when the claim is supported (with a dagger when it is not converged), and stops the build on an unsupported claim.
More generally, every computed number of the papers is a macro bound to its sources. Of the \nPrintedMacros{} printed
macros all \nBoundMacros{} are bound, \nBoundData{} to stored outputs, \nBoundSuite{} to the validation suite,
\nBoundLibrary{} to library functions, \nBoundRepository{} to counts of the repository and \nBoundClaims{} to claims.
Table~\ref{tab:claims} lists the claims with their evidence.

\emph{Registered predictions.} A prediction is registered before the result that tests it, with its question, scenario,
value, uncertainty budget, library version, target experiment and scoring rule. Its identifier is the SHA-256 of the
registration, so a later change is detected. With $d=m-p$ the pull $z=d/s$ combines the facing sides of the two
uncertainties, the prediction's upper and the measurement's lower error when $d\ge0$ and conversely. The result is
consistent if $|z|\le2$. It is consistent within the systematic ranges if $|d|$ does not exceed the prediction's model
and definition ranges plus the measurement's range plus $2s$, and inconsistent otherwise. A score is stored beside the
unchanged registration, and a correction is a new entry that names the entry it supersedes and why. The registry holds
\nPredictions{} predictions. Of these, \nPredictionsScored{} are scored, all against the library's own simulations, and
\nPredictionsInconsistent{} of them are inconsistent and reported among the limits of validity. None of the scored
registrations carries a statistical width. The consistent scores hold within systematic ranges, those of the
registration or, where it states none, those of the scored computation. Another \nPredictionsOpen{} are open and
\nPredictionsSuperseded{} superseded. The registered jitter of attosecond bursts (Table~\ref{tab:claims}) is
computed with \fAttoRegShots{} shots.

\subsection{The visual layer}
\label{sm:visual} A figure of the library states where each of its numbers comes from. The visual layer
(\texttt{ultrafastq.\allowbreak{}viz}) reads every value it prints from the object it draws, or computes it with a named
call of the library. It marks the provenance of the value as set, default, computed, stated, assumed, derived or
unstated. A view states its validity as a badge read from the statement it names (a capability, a function or a model
statement), and never ``valid'' without a check. Seven calls draw what a user holds. \texttt{viz.draw} draws an element
as a card (\vizCards{} classes) or a result (\vizResultViews{} result views), and \texttt{viz.setup} composes elements
into a setup, a drawing that runs nothing. \texttt{viz.mechanism} draws the physics of an object with the function the
physics uses (\vizViews{} views in \vizAreas{} areas). \texttt{viz.explain} puts setup, mechanism and observable side by
side for any scenario, with the observable computed by the scenario's own model (Sec.~\ref{sm:ex-explain}).
\texttt{viz.small\_\allowbreak{}multiple} and \texttt{viz.interact} vary a value, and \texttt{viz.animate} animates the
\vizAnimations{} views where motion is the point. The figures use \vizGlyphs{} glyphs in a visual language whose colors
carry roles, each with a second cue. \texttt{viz.paper\_\allowbreak{}figure} refuses a figure whose labels overlap
or have a nominal type size below 6~pt (their subscripts and superscripts are smaller). It also refuses a setup that
prints a value other than the one a mechanism view of the same figure computes with, and a caption that leaves a view's
state other than valid unstated. The visual layer draws every figure of this Supplemental Material from public
calls, a physical result with its setup beside it, and \vizBaselines{} baselines hold the views to their images.

\subsection{The plugin interface}
\label{sm:plugins} Version \pluginApi{} of the plugin API has \nPluginKinds{} kinds. Eight are for the models and
their measurement (driver, medium, detector, objective, validator, emission source, state representation,
observable). The other \nPluginKindsNew{} are for the theory core and the evidence layers (response model, route,
scaling law, question, measured dataset, reproduction protocol, independent code). The API is versioned apart from
the library and, within a major version, only grows. A plugin declares a manifest with its kind, its place in the
model hierarchy, its approximations and capabilities, and its evidence (validation records, identities, tests). The
contract harness validates the manifest, checks the members of the kind's protocol and the behavior the kind
promises, and runs the evidence. A refusal that the plugin declares is not a failure, but a wrong value is. One
command writes a plugin from the template (Sec.~\ref{sm:ex-plugin}). The reference examples, which are the template's
plugin and the two extension packages of the repository, pass their contracts (\nPluginExamplesPassed{} of
\nPluginExamples{}).

\subsection{The build and the reproduction of the papers}
\label{sm:build} The main text and this Supplemental Material are built from the code they describe by one command,
\texttt{ultrafastq paper build}. Their sources hold the generators of their numbers and tables and the producers of
their figures. The \nPaperGenerated{} generated files are stored with them, so that a changed number shows in review,
and a build regenerates them and lists every file that differs. The build stops on a number whose files changed after
it was computed or whose records have an undocumented failure.
The documents are then compiled and checked. They must have no LaTeX error, no undefined reference or citation and no
overfull box, and the main text must stay within \paperMainPages{} pages and \paperMainFigures{} figures. A manifest
records the hash of each included figure and the script that draws it. A build with \texttt{--figures} redraws the
figures and compares each with the stored one after rasterization (Sec.~\ref{sm:ex-figure}).

\begin{figure*}[t]
\includegraphics[width=\textwidth]{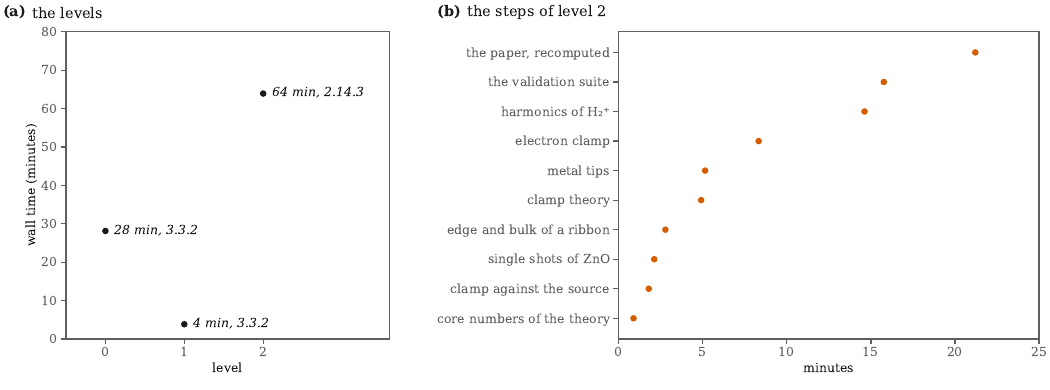}
\caption{The reproduction of the papers from the library, measured on two CPUs. (a)~The wall time of each level, with the
library version that ran it. Level~0 runs the tests, the stored validation suite and the determinism scan, and
level~1 builds the papers from the stored results. The point of level~2 times thirteen of its rules and the papers
built on their results (two jobs in parallel), and on a cluster node \rElevLTwoOk{} of \rElevLTwoAll{} rules
reproduce. (b)~The steps of that run that took more than 30~s. The sum of all its steps, 77.7 minutes, exceeds its
wall time because they run in parallel
(\texttt{docs/\allowbreak{}data/\allowbreak{}reproduce\_\allowbreak{}runs.json}).}
\label{fig:reproduction}
\end{figure*}

The reproduction is one command with four levels, \texttt{ultrafastq reproduce paper --level N} (Table~\ref{tab:repro}
and Fig.~\ref{fig:reproduction}). Level~1, and the rebuilt documents of level~2, need the sources of the two documents
beside the repository of the library. A manifest, \texttt{reproduce.toml}, names for every stored result the rule that
recomputes it or, when no rule does, its kind and origin. In it, \nReproRulesTwo{} rules of level~2 rerun the producers
of the repository, and \nReproRulesThree{} rules of level~3 stand for the cluster computations whose returned data the
repository stores. Another \nReproStored{} stored entries name measured and digitized data, the runs of other codes,
registered predictions and hand-written data. At level~1 each of the \nReproTracedSteps{} generator functions and
figure producers runs under an audit hook of Python that records the files it opens, and so do the
\nReproTracedValidators{} validators of the suite. Of the \nReproTracedFiles{} files read, \nReproCovRule{} are written
by a rule and \nReproCovStored{} are named by a stored entry. The rest are sources of the papers or files of the
checkout, and none is uncovered. At level~2 each rule reruns in a copy of the checkout with its outputs removed. Its
outputs are compared value by value within the rule's tolerance ($10^{-6}$ relative by default), and the papers are
rebuilt on the recomputed results, whose printed numbers must not change.

\begin{table}[h]
\caption{\label{tab:repro}The reproduction levels, measured on \nReproCPUs{} cores (L0 and L1 with release \libVersion,
L2 with release \reproLTwoVersion{}).}
\footnotesize
\begin{ruledtabular}
\begin{tabular}{lp{0.55\linewidth}p{0.27\linewidth}}
level & what it reproduces & measured \\
\hline
L0 & installation, metadata, determinism rules, default tests on the stored suite & 28 min (2 processes) \\
L1 & every number, table and figure from the stored results; trace of every file read & 4 min (1 process) \\
L2 & workstation-scale results recomputed, compared within tolerances; documents rebuilt & 13 of 106 rules and the documents in 64 min (2 processes); \rElevLTwoOk{} of \rElevLTwoAll{} rules on a cluster node \\
L3 & cluster-scale results (3D TDSE, long pulses, trajectory scans) & 15 stored campaigns \\

\end{tabular}
\end{ruledtabular}
\end{table}

\section{Worked examples}
\label{sec:examples} The listings of this section run in one Python session, in order, with release
\libVersion{}. Each is followed by what it prints. A test of the repository runs them and compares what they
print with the text below.

\subsection{From a down-converter to the statistics of a harmonic}
\label{sm:ex-statistics} A parametric down-converter of gain 3 whose joint spectral amplitude is a double Gaussian has
a Schmidt number of 2.12 at low gain. At gain 3 the photons gather in its first modes, and the effective mode number,
which sets the intensity law of its light, falls to 1.22 (Fig.~\ref{fig:schmidt}). The listing then asks for the
$g^{(2)}$ of the 19th harmonic of argon under three drivers of the same mean intensity.
\begin{lstlisting}
from ultrafastq.bsv_source import schmidt_spectrum
from ultrafastq.questions import ask
from ultrafastq.scenario import DriverSpec, Scenario

src = schmidt_spectrum(gain=3.0)               # a down-converter: double-Gaussian joint amplitude
print(f"Schmidt number {src['schmidt_K']:.2f} at low gain, {src['m_eff']:.2f} at gain 3")
sc = Scenario.preset("argon-bsv")              # single-mode BSV on argon, 800 nm, 8 cycles
w = sc.driver.omega_au
answers = {}
for kind in ("bsv", "thermal", "coherent"):
    s = sc.with_(driver=DriverSpec(kind, 1.5e14, omega_au=w, n_cycles=8.0))
    a = ask("harmonic_statistics", s, order=19, coupling=1e-6, n_samples=16, pts_per_cycle=120)
    answers[kind] = a
    print(f"{kind:8s} g2(H19) = {a.value:.3f}, route {a.route}")
\end{lstlisting}
\begin{lstlisting}[style=output]
Schmidt number 2.12 at low gain, 1.22 at gain 3
bsv      g2(H19) = 5.315, route harmonic-state-W
thermal  g2(H19) = 6.064, route harmonic-state-P
coherent g2(H19) = 1.000, route harmonic-state-P
\end{lstlisting}
Each answer names its route. BSV, whose $P$ function is singular, takes the Wigner route. Thermal and coherent light
take the positive-$P$ route, whose components are the coherent harmonic states of classical fields, so that a
coherent driver gives $g^{(2)}=1$ exactly. The harmonic amplifies the bunching of a fluctuating driver because its
yield grows faster than linearly with the intensity of a shot. These answers rest on 16 samples of the driver.

\subsection{A budget and a certificate}
\label{sm:ex-certified} Every answer carries an uncertainty budget and the evidence of its capability. The budget of
the BSV answer is statistical, a bootstrap over the components of its mixture. Its numerical contribution, the change
under a doubled finite-difference step, is below 0.005. With \texttt{certify=True} an answer is recomputed on the
schedule of one parameter. For the $g^{(2)}$ of H19 from an argon jet (the thin-target route, 0.1~bar and 1~mm by
default), the node number of the focal integral doubles twice.
\begin{lstlisting}
a = answers["bsv"]
print(a.summary())
for c in a.uncertainty.contributions:
    print(f"  {c.kind}: {c.name}, -{c.low:.2f} +{c.high:.2f}")
m = ask("macroscopic_harmonic_g2", sc, certify=True)
c = m.certificates[0]
print(m.summary())
steps = [round(x, 3) for x in c.observable]
print(f"  {c.parameter} {c.schedule}: {steps}, converged {c.converged}")
print("  evidence:", {k: n for k, n in m.evidence["by_class"].items() if n})
\end{lstlisting}
\begin{lstlisting}[style=output]
harmonic_statistics: 5.315 (−2/+1.4) ; validity valid; route harmonic-state-W (route validity valid); model atom/sfa
  statistical: mixture sampling, -2.00 +1.43
  numerical: finite-difference step of the local Jacobians, -0.00 +0.00
macroscopic_harmonic_g2: 4.007 (−0/+0) ; validity valid; route quantum-phase-matching (route validity valid); model atom/sfa
  n_nodes (160, 320, 640): [4.011, 4.007, 4.008], converged True
  evidence: {'CF': 6, 'IC': 1, 'MP': 2, 'MI': 5, 'AR': 1}
\end{lstlisting}
The macroscopic value moves by 0.003 and then by less than 0.001, within the certificate's tolerance of 0.02, and the
certificate converges. The evidence counts the passing checks of the capability's record by class. One of them is a
comparison with QuTiP's permutation-invariant solver (\textsf{IC}). The single-atom answer needs more samples. With
128 samples its certified value is \fHhgCertLast{} (Sec.~\ref{MAIN-sec:hhg} of the main text), within the budget
printed here.

\subsection{A route and a verdict}
\label{sm:ex-route} The question takes the route its chooser picks from the scenario. A gas jet at the focus of a
30-\textmu m waist (Rayleigh length 3.5~mm) is a thin target at 0.1~mm and not at 1~mm. The thin-target route refuses
a coherent driver before anything runs. A BSV driver of four photons per pulse is too dim for the linearized state of
the harmonic and gets an invalid verdict with its reason.
\begin{lstlisting}
from ultrafastq.scenario import MediumSpec, TargetSpec

for mm in (0.1, 1.0):                          # a jet at the focus of a 30-um waist, 100 mbar
    gas = {"pressure_mbar": 100.0, "length_mm": mm, "waist_um": 30.0}
    jet = sc.with_(medium=MediumSpec("gas_jet", gas))
    g = ask("macroscopic_harmonic_g2", jet)
    print(f"{mm} mm: g2 = {g.value:.3f}, {g.route}: {g.provenance['route_reason']}")
coh = sc.with_(driver=DriverSpec("coherent", 1.5e14, omega_au=w, n_cycles=8.0))
try:
    ask("macroscopic_harmonic_g2", coh)
except Exception as e:
    print(type(e).__name__ + ":", e)
dim = Scenario(DriverSpec("bsv", 1.5e14, omega_au=0.057, n_cycles=4.0), TargetSpec("atom", "H"),
               conditions={"photons_per_pulse": 4.0})
b = ask("harmonic_statistics", dim, order=15, coupling=1e-3, n_samples=16, pts_per_cycle=120)
print(b.validity.verdict + ":", b.validity.note)
\end{lstlisting}
\begin{lstlisting}[style=output]
0.1 mm: g2 = 4.749, quantum-phase-matching: a thin target at focus
1.0 mm: g2 = 3.518, focused-jet: the jet is not a thin target at focus (L/z_R = 0.28, z0/z_R = 0.00)
QuestionNotApplicable: route 'quantum-phase-matching' of 'macroscopic_harmonic_g2' runs on the drivers ['bsv', 'thermal'], not 'coherent'
invalid: the linearized state is not a physical state (non-positive photon numbers or a covariance violating the uncertainty relation): the response is not smooth over a vacuum cell of the driver at this photon number (raise photons_per_pulse or use orders with a smoother response)
\end{lstlisting}
The focused-jet route integrates the 1-mm jet slice by slice in the paraxial driver, with the plasma, the absorption and
the Gouy and dipole phases of every slice. The stored scan behind Fig.~\ref{MAIN-fig:hhg} of the main text gives 3.50
for the same jet at $\omega=0.057$~a.u.\ (799.4~nm), where the preset is at 800~nm. The invalid verdict names its
remedy.

\subsection{A result drawn with its setup}
\label{sm:ex-explain} 
\begin{figure*}[t]
\centering
\includegraphics[width=\textwidth]{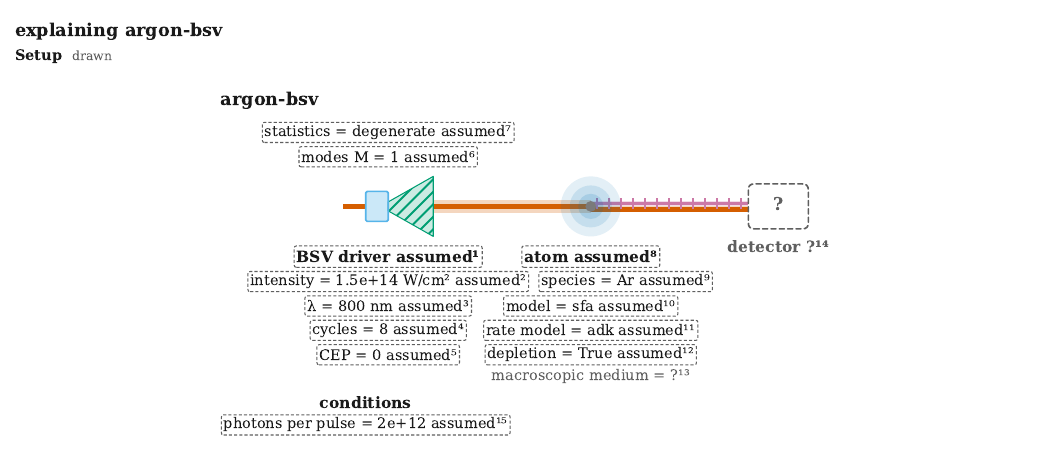}
\caption{The setup panel of \texttt{viz.explain(Scenario.preset("argon-bsv"))} in the paper theme, printed at its own size. It
shows the preset's bright-squeezed-vacuum driver, its argon atom and the detector it leaves unstated, each value marked
as the preset gives it. All are assumed, because the preset is a model and not a record, and their notes are the
footnotes under Fig.~\ref{fig:sm_visual}.}
\label{fig:sm_visual_setup}
\end{figure*}

\begin{figure*}[p]
\centering
\includegraphics[width=\textwidth,height=0.9\textheight,keepaspectratio]{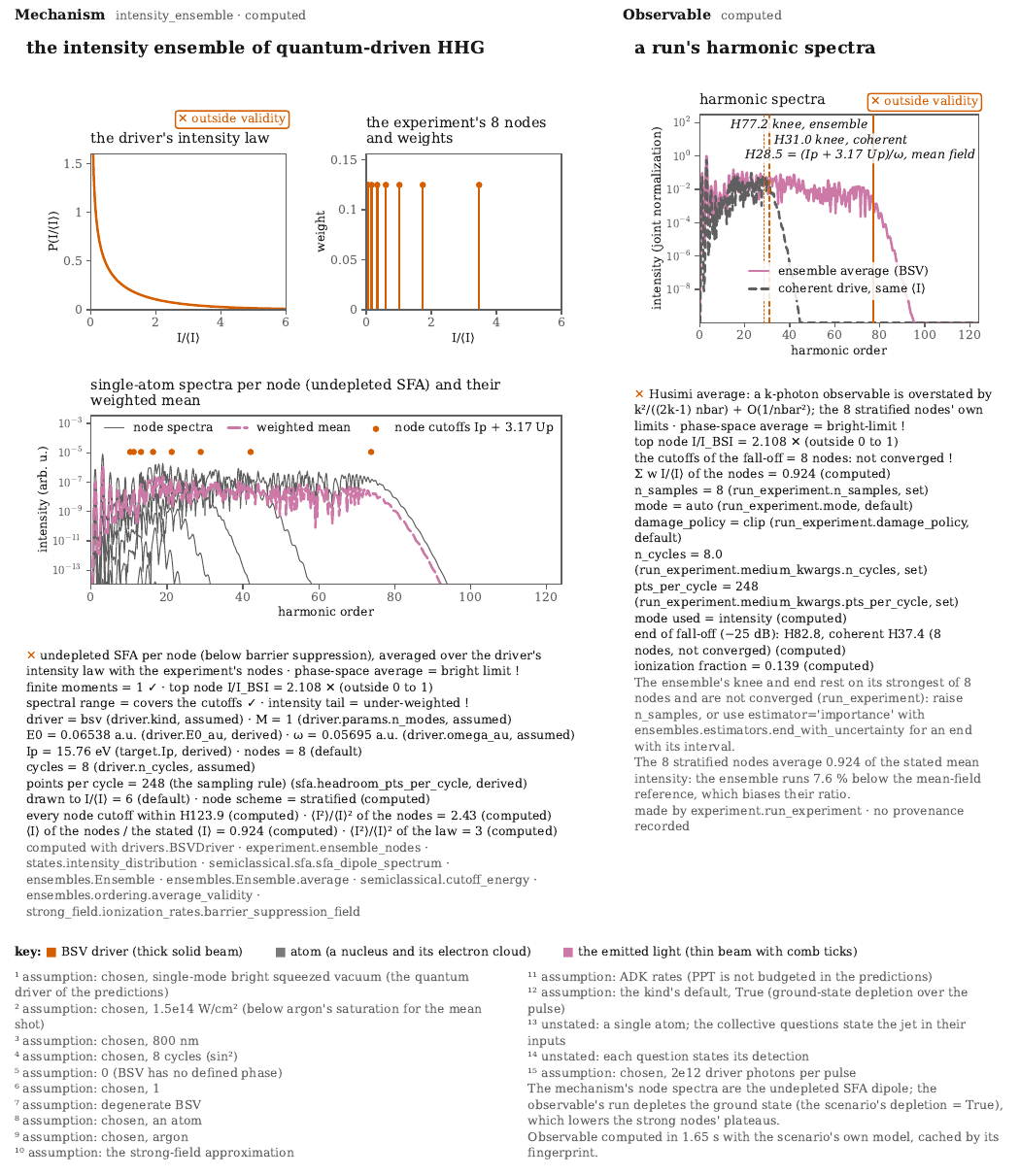}
\caption{The mechanism and the observable of the figure of Fig.~\ref{fig:sm_visual_setup}. They are the intensity ensemble of
the bright-squeezed-vacuum driver with the cutoffs of its nodes, and the ensemble spectrum computed with the scenario's
own model, with the key and the setup's footnotes. Each element keeps one color in the three panels. The badges read
the statements of the views. The strongest nodes lie above the barrier-suppression intensity, outside the validity of
the strong-field approximation.}
\label{fig:sm_visual}
\end{figure*}

\texttt{viz.explain} draws any scenario as its setup, the mechanism behind it and an observable
computed with the scenario's own model. It returns the figure with a record of what it drew. For the argon preset the
figure is printed as Figs.~\ref{fig:sm_visual_setup} and~\ref{fig:sm_visual}, cut in two to print at a legible
size.
\begin{lstlisting}
import textwrap

from ultrafastq import viz

fig = viz.explain(Scenario.preset("argon-bsv"), theme="paper")
r = fig.viz_record
print(r["modes"], "| badge:", r["badge"])
print(textwrap.fill(r["description"], 96))
\end{lstlisting}
\begin{lstlisting}[style=output]
{'setup': 'drawn', 'mechanism': 'computed', 'observable': 'computed'} | badge: outside
Explaining argon-bsv: the setup (BSV driver on an atom (strong-field approximation)); the
mechanism, the intensity ensemble of quantum-driven HHG (computed, ✕ outside validity: top node
I/I_BSI = 2.11); and the observable, a run's harmonic spectra (computed, ✕ outside validity: top
node I/I_BSI = 2.11).
\end{lstlisting}
The figure's badge is the worst of the badges of its views. The strongest nodes of the ensemble lie at 2.11 times the
barrier-suppression intensity, outside the validity of the strong-field approximation that draws the mechanism. The
setup marks each value as the preset gives it. All are assumptions, since the preset is a model and not the record of
an experiment.

\subsection{A figure and its numbers}
\label{sm:ex-figure} Every figure is drawn by a script that the manifest of the paper names with the figure's hash. A
value that a caption or the text quotes from a figure is written by that script into the figure's record and bound to
the files it read. The listing below prints this binding for Fig.~\ref{MAIN-fig:hhg} of the main text. It runs, like
the build after it, where the sources of the main text lie beside the library (\texttt{paper/}).
\begin{lstlisting}
from ultrafastq.benchmarks.bindings import collect_bindings
from ultrafastq.paper import figure_manifest

entry = figure_manifest("paper")["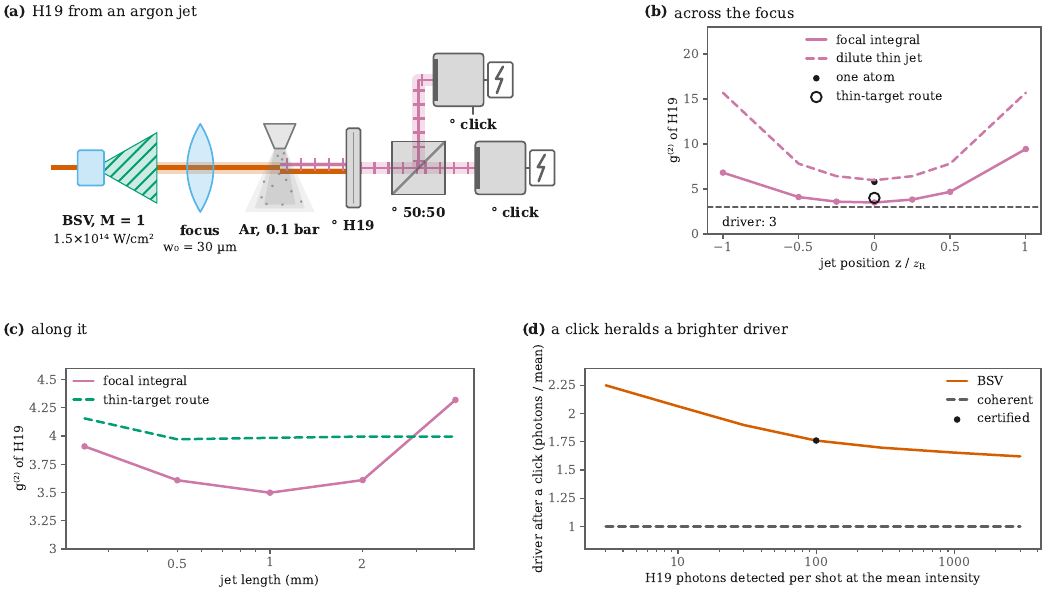"]
print(entry["producer"], entry["sha256"][:16])
b = collect_bindings("paper", ".")["fHhgCertLast"]
print(b["value"], "from", b["figure"], "drawn with")
for f in b["drawn_with"]:
    print("  " + f)
\end{lstlisting}
\begin{lstlisting}[style=output]
figures/fig_04_harmonic_statistics.py ad354ebaedb9680e
5.794 from fig_04_harmonic_statistics drawn with
  src/ultrafastq/benchmarks/data/certificates/conditional_driver.json
  src/ultrafastq/benchmarks/data/certificates/harmonic_statistics.json
  src/ultrafastq/benchmarks/data/certificates/macroscopic_harmonic_g2.json
  src/ultrafastq/benchmarks/data/jet_geometry_g2.json
  src/ultrafastq/benchmarks/data/predictions/6dc02cba6a68e9cd.json
\end{lstlisting}
The main text prints the certified $g^{(2)}$ of H19, \fHhgCertLast{}, through this binding. A change to any of these
files makes the value stale and stops the build. A build with \texttt{--figures} runs every script of the manifest and
compares each redrawn figure with the committed one after rasterization. A figure whose file differs only in bytes
that draw nothing passes as the same image, as the build below shows.
\begin{lstlisting}[style=output]
$ ultrafastq paper build --figures --outdir build/paper --json build/paper.json
  ...
paper: passed
$ python -c "import json; f = json.load(open('build/paper.json'))['figures'].values(); \
    print(len(f), 'figures,', sum(c['status'].startswith('differs') for c in f), 'differ')"
26 figures, 0 differ
\end{lstlisting}

\subsection{A plugin}
\label{sm:ex-plugin} One call writes a plugin from the template. The plugin holds a medium (a plateau model with the
cutoff of the three-step model), its validation record, its tests, its manifest, a CI workflow and its packaging. The
contract harness checks the medium's protocol and behavior and runs its evidence. The registered medium then runs in
the library's ensembles like a built-in one.
\begin{lstlisting}
import importlib
import sys
import tempfile
from pathlib import Path

from ultrafastq.drivers import BSVDriver
from ultrafastq.experiment import run_experiment
from ultrafastq.plugins import contract_check, new_plugin
from ultrafastq.utils import intensity_wcm2_to_E0_au, wavelength_nm_to_omega_au

root = Path(tempfile.mkdtemp())
new_plugin("toy-medium", root)                 # medium, record, tests, manifest, CI, packaging
sys.path.insert(0, str(root / "toy-medium" / "src"))
toy = importlib.import_module("toy_medium")
toy.register()
r = contract_check(toy.PlateauMedium(), manifest=root / "toy-medium" / "pyproject.toml")
for t in r["contract"] + r["evidence"]:
    detail = f" ({t['detail']})" if t["detail"] else ""
    print("passed" if t["passed"] else "FAILED", t["test"] + detail)
E0, w800 = intensity_wcm2_to_E0_au(1e14), wavelength_nm_to_omega_au(800.0)
out = run_experiment(BSVDriver(n_modes=1), toy.PlateauMedium(), E0, w800, n_samples=12)
print(f"cutoff H{out['classical_cutoff']:.1f} (coherent) -> H{out['cutoff']:.1f} (single-mode BSV)")
\end{lstlisting}
\begin{lstlisting}[style=output]
passed response keys
passed harmonics and spectrum on one axis ((18,) (18,))
passed spectrum finite and non-negative
passed ionization fraction in [0, 1] (0.0)
passed deterministic (two calls equal)
passed its batch equals its single responses
passed records/toy_medium_cutoff (a record of the plugin: 1 of 1 checks)
passed tests/test_plugin.py (run with pytest: 4 passed)
cutoff H31.0 (coherent) -> H69.0 (single-mode BSV)
\end{lstlisting}
Single-mode BSV of the same mean intensity, $10^{14}$~W/cm$^2$, extends the plateau of the template's medium from H31
to H69, because its strongest shots set the end.

\section{Further results by area}
\label{sec:results} This section gives one result of each area of the capability map that the main text does not
show, in the order of Sec.~\ref{MAIN-sec:results} of the main text. The visual layer draws each figure with the
setup of its computation in its first panel. Each value a figure states is computed by the call it names.

\subsection{Bright squeezed vacuum: Schmidt modes and gain narrowing}
\label{sm:bsv} 
\begin{figure*}[t]
\includegraphics[width=\textwidth]{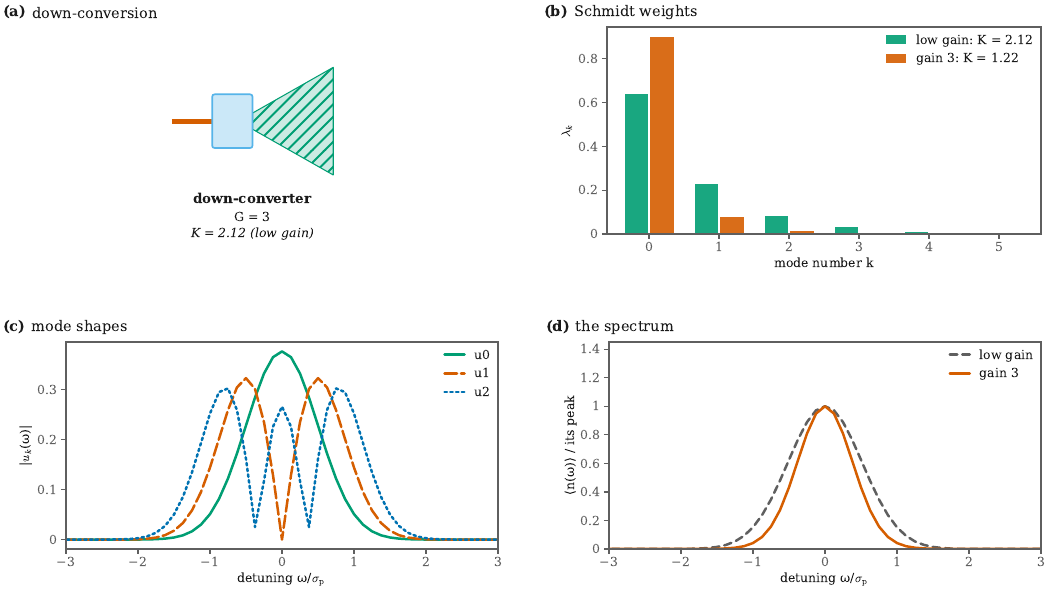}
\caption{Schmidt modes and gain narrowing of a parametric down-converter. (a)~Parametric down-conversion at gain $G=3$, the
squeeze parameter of its leading Schmidt mode (each mode $k$ is squeezed by $r_k=G\sqrt{\lambda_k/\lambda_0}$), from a
double-Gaussian joint spectral amplitude whose Schmidt number at low gain, $1/\sum_k\lambda_k^2$, is $K=2.12$. (b)~The
Schmidt weights at low gain and the photon numbers of the modes at $G=3$. The photons gather in the first modes,
$K=(\sum_kn_k)^2/\sum_kn_k^2=1.22$. (c)~The first three mode shapes. They are the same at every gain because the joint
amplitude does not depend on the position in the crystal, an assumption of the model. (d)~The photon spectrum, which
narrows to 0.76 of its low-gain width (the mechanism view \texttt{schmidt\_\allowbreak{}modes}).}
\label{fig:schmidt}
\end{figure*}

A parametric down-converter whose joint spectral amplitude is $\exp[-(\omega_s+\omega_i)^2/4\sigma_p^2]\,
\exp[-(\omega_s-\omega_i)^2/4\sigma_{\rm pm}^2]$ has the geometric Schmidt spectrum $\lambda_n=(1-\mu)\mu^n$, with
$\mu=[(\sqrt a-\sqrt b)/(\sqrt a+\sqrt b)]^2$, $a=1/4\sigma_p^2$ and $b=1/4\sigma_{\rm pm}^2$. Its Schmidt number at low
gain is $K=(1+\mu)/(1-\mu)$ (\texttt{bsv\_\allowbreak{}source.\allowbreak{}schmidt\_\allowbreak{}spectrum}). At gain $G$
each mode is squeezed by $r_k=G\sqrt{\lambda_k/\lambda_0}$ and holds $\sinh^2r_k$ photons, so the photons gather in the
first modes. The effective mode number $(\sum_kn_k)^2/\sum_kn_k^2$, which sets the intensity law of the light, then
falls below $K$ (Fig.~\ref{fig:schmidt}). The main text fits such a source to the measured $g^{(2)}$ of Spasibko et al.\
(Fig.~\ref{MAIN-fig:bsv}). Here the same model shows what gain does to the modes. Their shapes stay those of low gain,
because the joint amplitude does not depend on the position in the crystal, while the spectrum narrows.

\subsection{Quantum HHG: click statistics of a harmonic}
\label{sm:clicks} 
\begin{figure*}[t]
\centering
\includegraphics[width=0.72\textwidth]{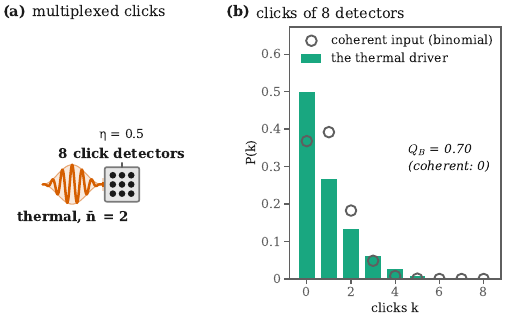}
\caption{Click statistics of a harmonic. (a)~Thermal light of two mean photons on eight click detectors of efficiency 0.5
behind an equal splitting. This multiplexed detection stands in for photon-number resolution where none exists.
(b)~The distribution of the number of clicks, against that of coherent light of the same mean (open circles). The
binomial parameter tells the two apart, $Q_B=0.70$ for the thermal light against 0 for coherent light (the mechanism
view \texttt{click\_\allowbreak{}statistics}).}
\label{fig:clicks}
\end{figure*}

Where no detector resolves photon numbers, $N$ click detectors behind an equal splitting stand in for
one. The distribution of the number of clicks $c$ is then a binomial mixture. The binomial parameter
$Q_B=N\langle(\Delta c)^2\rangle/[\langle c\rangle(N-\langle c\rangle)]-1$ vanishes for coherent light and is negative
only for nonclassical light~\cite{sperling2012}. The library computes the click distribution of any photon-number law
through the click POVM with its efficiency and dark counts (\texttt{povm}), and $Q_B$ from it. With eight detectors of
efficiency 0.5, Fig.~\ref{fig:clicks} separates thermal light of two mean photons from coherent light. The statistics
of a harmonic can thus be read without photon-number resolution.

\subsection{Propagation: phase matching and the build-up of a harmonic}
\label{sm:propagation} 
\begin{figure*}[t]
\includegraphics[width=\textwidth]{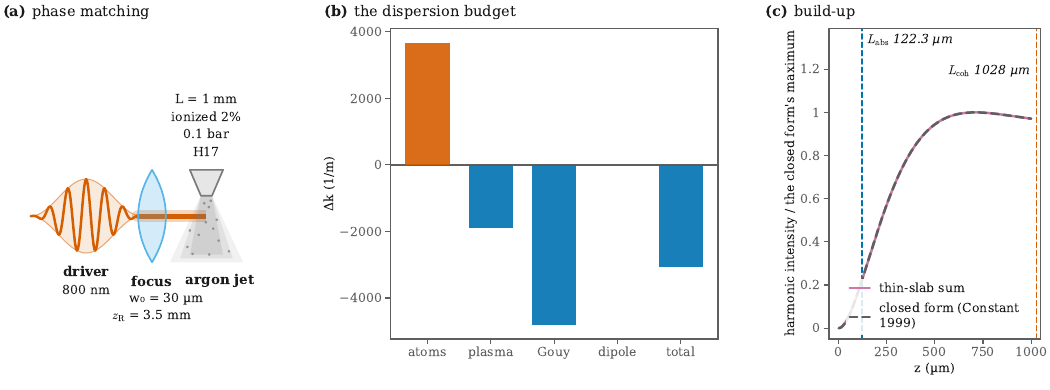}
\caption{Phase matching and the build-up of a harmonic. (a)~An 800-nm driver focused to a waist of 30~$\mu$m (Rayleigh length
3.5~mm) into a 1-mm argon jet at 0.1~bar at the focus, with H17 selected. Its ionized fraction is set to 2~\% as an
input, so the intensity enters the budget only through it. (b)~The dispersion budget of H17 there, the wave-vector
mismatch of the neutral atoms, the free electrons and the focus (the Gouy phase). The dipole phase adds none, because
the jet sits at the focus, where the intensity has no gradient along the beam (the mechanism view
\texttt{phase\_\allowbreak{}matching}). The budget gives a coherence length of 1028~$\mu$m, set by the waist through
the Gouy term, and an absorption length of 122~$\mu$m. (c)~H17 along the medium at those two lengths, as the coherent
sum of thin slabs. It saturates after a few absorption lengths, the medium being shorter than the coherence length
(the mechanism view \texttt{buildup}).}
\label{fig:phasematching}
\end{figure*}

The jet of Sec.~\ref{MAIN-sec:hhg} of the main text radiates what phase matching lets through.
The library's budget (\texttt{propagation.\allowbreak{}phasematching}) adds four wave-vector mismatches. They come
from the neutral gas and from the free electrons at the stated ionized fraction. They also come from the focus (the
Gouy phase of the driver times the order, less the harmonic's own) and from the dipole phase in the gradient of the
intensity. The budget gives the coherence length and the absorption length of the harmonic in the gas. The harmonic
then builds up along the medium as the coherent sum of thin slabs. For H17 in a 1-mm argon jet at the focus
(Fig.~\ref{fig:phasematching}), the focus sets the coherence length, about a millimeter. Absorption limits the
emission, and the harmonic saturates after a few absorption lengths, well inside the jet. The registered prediction for
the $g^{(2)}$ of H19 from the preset's jet, \claimCSixGtwoPred{} (Table~\ref{tab:claims}), carries a budget of
$-\fHhgRegPlasma$ for the plasma and $-\fHhgRegGeometry$ for the jet's geometry. The latter is set by the focal
integral of Fig.~\ref{MAIN-fig:hhg} of the main text.

\subsection{Strong-field quantum optics: metal tips and the PPT channel sum}
\label{sm:strongfield} 
\begin{figure*}[t]
\includegraphics[width=\textwidth]{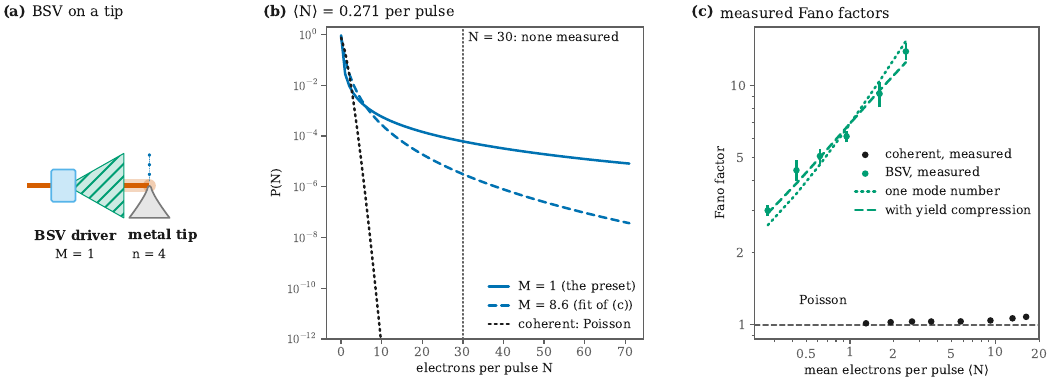}
\caption{Photoemission from metal tips. (a)~BSV on a metal tip, the heimerl2024 preset, with a four-photon emission law,
$J\propto I^4$. (b)~The distribution of the electrons it emits per pulse at the lowest measured mean, 0.27 electrons. It
is shown for single-mode BSV, the preset's idealization (Fano factor 50), and for the mode number the measured Fano
factors give, $M=8.6$ (Fano factor 3.0, against $3.0\pm0.2$ measured at that mean). The power law of every shot is
assumed. The measured counts at that mean hold no pulse of 30 electrons or more, $P(N\ge30)=0\pm10^{-4}$ (dotted line).
The single-mode idealization misses this with $1.3\times10^{-3}$, and $M=8.6$ meets it with $2.6\times10^{-5}$
(\texttt{strong\_\allowbreak{}field.\allowbreak{}tip\_\allowbreak{}statistics.\allowbreak{}electron\_\allowbreak{}statistics}).
(c)~The Fano factor of the measured counts against their mean (Heimerl et al.\ 2024), for BSV and for coherent driving.
Two fits to the six BSV points are shown, one mode number alone, $M=10.4$ ($\chi^2=15.9$ for five degrees of freedom,
rejected at $p=0.007$), and a mode number with a compression of the yield, $M=8.6$ ($\chi^2=5.8$ for four, $p=0.21$).}
\label{fig:tips}
\end{figure*}

\emph{Metal tips.} A needle tip emits electrons in a multiphoton process, $J\propto I^K$, so a
fluctuating driver spreads the number of electrons per pulse. Under $M$-mode BSV the intensity follows a gamma law of
shape $M/2$, and the emitted number is a Poisson mixture over it
(\texttt{strong\_\allowbreak{}field.\allowbreak{}tip\_\allowbreak{}statistics}). Heimerl et al.~\cite{heimerl2024}
measured the counts down to a mean of 0.27 electrons per pulse. At that mean, single-mode BSV, the preset's
idealization, predicts a Fano factor of 50 and a tail of pulses with 30 electrons or more that the measured counts do
not show. The mode number that the measured Fano factors give, $M=8.6$, reproduces both (Fig.~\ref{fig:tips}). Fitted to
the six Fano factors under BSV, one mode number alone is rejected. A mode number with a compression of the yield fits,
and so does one with a multi-hit loss of the detector. Only a change of the collection efficiency would tell the two
apart.

\emph{The PPT channel sum.} The cycle-averaged rate of Perelomov, Popov and Terent'ev~\cite{ppt1966} carries the sum
over photon channels
\begin{equation}
A_0=\frac{4}{\sqrt{3\pi}}\frac{\gamma^2}{1+\gamma^2}\sum_{n\ge\nu}e^{-\alpha(n-\nu)}\,w_0\!\left(\sqrt{\beta(n-\nu)}\right),
\qquad \nu=\frac{I_p+U_p}{\omega},
\label{eq:pptsum}
\end{equation}
over the integers $n$ above the threshold $\nu$, with $\alpha=2[\sinh^{-1}\gamma-\gamma/\sqrt{1+\gamma^2}]$ and
$\beta=2\gamma/\sqrt{1+\gamma^2}$, where $\gamma$ is the Keldysh parameter and $w_0$ the Dawson function. The library
takes the sum from the next integer threshold. It replaces $n-\nu$ by $n-\lceil\nu\rceil$, so that the sum is
$\sum_{j\ge0}e^{-\alpha j}w_0(\sqrt{\beta j})$
(\texttt{strong\_\allowbreak{}field.\allowbreak{}ionization\_\allowbreak{}rates.\allowbreak{}ppt\_\allowbreak{}rate},
and the published sum with \texttt{channel\_\allowbreak{}sum="ppt"}). This is the value of the published sum at a
channel closing ($\nu$ an integer) and its minimum over a closing period. It is thus a lower envelope of the published
rate that is smooth in the field. The rate tables, the shell rates and the nonadiabatic factors of the instantaneous
rate hold this form, and ``PPT rates'' in the main text and here mean it. Between two closings the published rate
rises above it by a factor that grows with $\gamma$, as the listing shows.
\begin{lstlisting}
import numpy as np

from ultrafastq.strong_field.ionization_rates import ppt_rate

w, ip = 0.057, 0.5                             # hydrogen at 800 nm
for gamma in (0.6, 1.1, 2.0, 2.9):
    E = w * np.sqrt(2 * ip) / gamma            # the field of this Keldysh parameter
    one_closing = np.sqrt(E**2 + 4 * w**3 * np.linspace(0.0, 1.0, 401))   # (Ip + Up)/w rises by 1
    ratio = [ppt_rate(e, w, ip, channel_sum="ppt") / ppt_rate(e, w, ip) for e in one_closing]
    print(f"gamma {gamma}: published sum / library's sum from {min(ratio):.3f} to {max(ratio):.3f}")
\end{lstlisting}
\begin{lstlisting}[style=output]
gamma 0.6: published sum / library's sum from 1.000 to 1.122
gamma 1.1: published sum / library's sum from 1.001 to 1.439
gamma 2.0: published sum / library's sum from 1.001 to 2.565
gamma 2.9: published sum / library's sum from 1.001 to 2.703
\end{lstlisting}
As $\gamma\to0$ both sums reduce to the cycle-averaged rate of Ammosov, Delone and Krainov~\cite{ammosov1986}.

\emph{The clamp across conditions.} Section~\ref{MAIN-sec:clamp} of the main text classifies the plateau end of an
ensemble by its rise $\Gamma$ from 0.35 to $0.7\,\Isat$ over a coherent driver's, clamped for $\Gamma<0.3$ and not
clamped for $\Gamma>0.7$. For hydrogen with ADK rates the clamp is partial or at the threshold for pulses of 32 cycles
and more, at 1600~nm and at two modes. It is absent at four and ten modes of the intensity law, and partial at four
modes with stochastic waveforms ($\Gamma=\fClampRFourTraj$). Argon and xenon at 800~nm clamp with ADK rates and with
PPT-type rates (xenon over 0.5--$0.7\,\Isat$). Argon at 1600~nm and 13 cycles with PPT-type rates lies at the threshold
($\Gamma=\fClampRExpOne$ for one mode and \fClampRExpK{} for 1.52 modes).

\subsection{Attosecond quantum optics: quantum streaking and a certified squeezing}
\label{sm:streaking} 
\begin{figure*}[t]
\includegraphics[width=\textwidth]{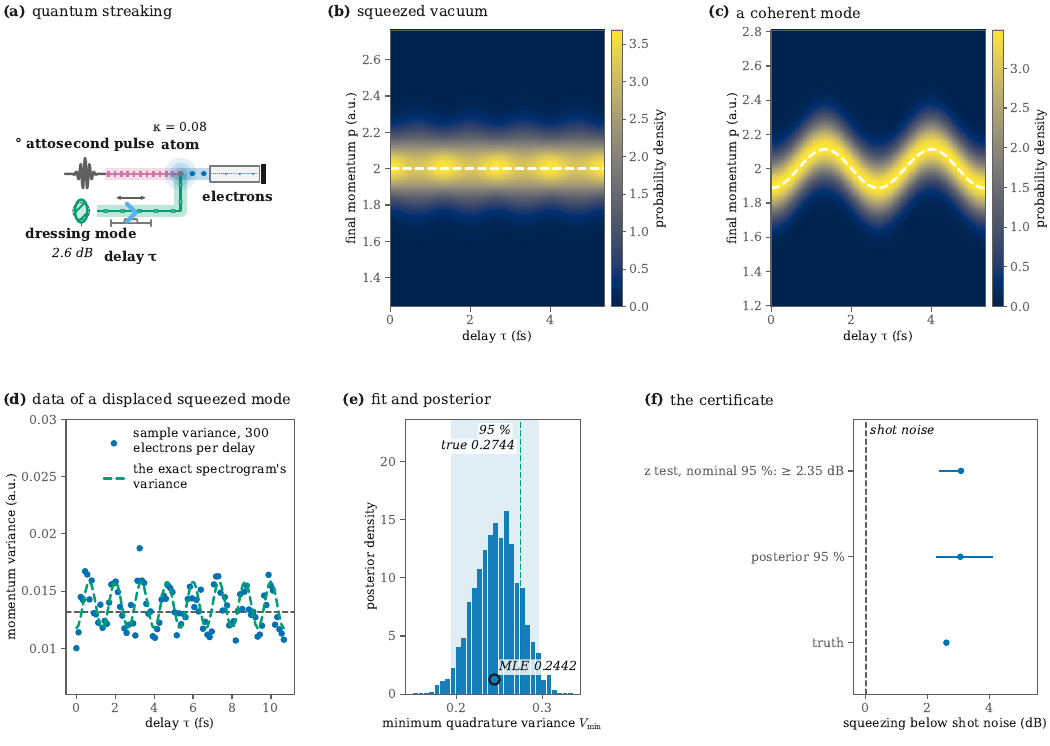}
\caption{Quantum streaking and the inference behind a certified squeezing. (a)~Quantum streaking. An attosecond pulse (\bDrawn{}
drawn, not modeled, since the model ionizes at an instant) ionizes an atom in a dressing mode delayed by $\tau$. The
mode shifts each photoelectron's momentum by $\kappa=0.08$ times its field quadrature at the release, and an electron
spectrometer reads the momenta (intrinsic momentum variance $\sigma_0^2=0.01$, so $\kappa^2/2\sigma_0^2=0.32$). The
dressing mode is squeezed vacuum, $r=0.3$ (2.6~dB), in (b), a coherent mode, $\alpha=1$, in (c), and a displaced
squeezed mode, $r=0.3$ and $\alpha=0.5$, in (d--f). (b)~The photoelectron spectrogram for the squeezed mode. The mean
momentum stays at $p_0$ while the width breathes with the quadrature's variance, below the vacuum's twice a period.
(c)~The classical streaking trace of the coherent mode, the momentum following the field at a constant width (the
mechanism view \texttt{streaking\_\allowbreak{}map}). (d)~For the displaced squeezed mode (a minimum quadrature variance
of 0.274), the sample variance of 300 electrons drawn at each of 96 delays, with the model's curve. Below the shot-noise
level, $\sigma_0^2+\kappa^2/2=0.0132$ (dashed), the mode is squeezed. (e)~The maximum-likelihood fit of the minimum
variance $V_{\rm min}$ and its posterior from 6000 draws of the exact likelihood. (f)~The squeezing the data certify at
95~\% confidence (the mechanism view \texttt{inference\_\allowbreak{}chain}). Panels (d--f) carry a caution. The
delta-method $z$ test of this certificate is anticonservative at small electron counts. Referred to its bootstrap null,
the library's default, it holds its size.}
\label{fig:streaking}
\end{figure*}

In quantum streaking an attosecond pulse ionizes an atom inside a dressing mode. The mode shifts
each photoelectron's momentum by $\kappa$ times its field quadrature at the moment of release, and the spectrogram over
the delay reads the distribution of the quadrature~\cite{stammer2026streak}. A squeezed dressing leaves the mean
momentum in place and makes the width breathe, below the vacuum's twice a period. A coherent dressing gives the
classical streaking trace (Fig.~\ref{fig:streaking}, \texttt{quantum\_\allowbreak{}streaking}). From a finite number of
electrons the library infers the quadrature variance by maximum likelihood with its posterior, and certifies squeezing
at a stated confidence (\texttt{expdata.\allowbreak{}inference}). The path from a spectrogram to the claim that the
dressing is squeezed is thus a chain of calls, together with the test that the claim rests on.

\subsection{Solids: a topological chain}
\label{sm:topology} 
\begin{figure*}[t]
\includegraphics[width=\textwidth]{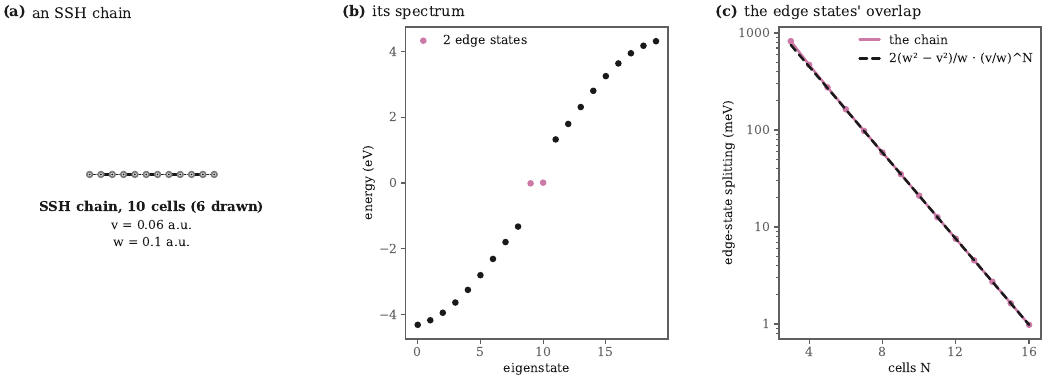}
\caption{A topological chain. (a)~An open SSH chain of ten cells (six drawn), with the intracell hopping $v=0.06$~a.u.\
(1.63~eV) weaker than the intercell $w=0.10$~a.u.\ (2.72~eV) and its weak bonds dashed. Its bulk winds once (winding
number 1), so the open chain holds two states at its ends. (b)~The spectrum of the open chain, with the two edge
states in the bulk gap of 2.18~eV (the mechanism view \texttt{lattice}). (c)~Their splitting against the number of
cells $N$. States bound to the two ends overlap through the bulk, and the splitting falls by $v/w=0.6$ per cell. It
follows the closed form of long chains, $2(w^2-v^2)/w\cdot(v/w)^N$ (dashed), to 0.02~\% from ten cells. The
localization length is $1/\ln(w/v)=1.96$ cells, 9.8~bohr at the cell length of 5~bohr
(\texttt{SSHChain.\allowbreak{}edge\_\allowbreak{}states}).}
\label{fig:ssh}
\end{figure*}

The solid-state modules build tight-binding bands with their Berry phases and topological
invariants (\texttt{solids.\allowbreak{}topology}). An open Su--Schrieffer--Heeger chain whose intercell hopping $w$
exceeds the intracell $v$ winds once. It holds two states at its ends, in the gap of the bulk. The two end states
overlap through the bulk and split by an energy that falls by $v/w$ per cell. The library's open chain meets the
closed form of long chains from ten cells (Fig.~\ref{fig:ssh}). The record of the solids checks the same module
against closed forms, namely the phases of the Haldane and Kane--Mele models, the bulk--boundary correspondence and
the TKNN Hall response. The shares of the yield of ZnO in Fig.~\ref{MAIN-fig:solids} of the main text leave out the
intraband part, because the stored runs keep an end-point term that puts a floor under it.

\subsection{Atoms and molecules: the three-dimensional TDSE against Qprop}
\label{sm:tdse3d} 
\begin{figure*}[t]
\includegraphics[width=\textwidth]{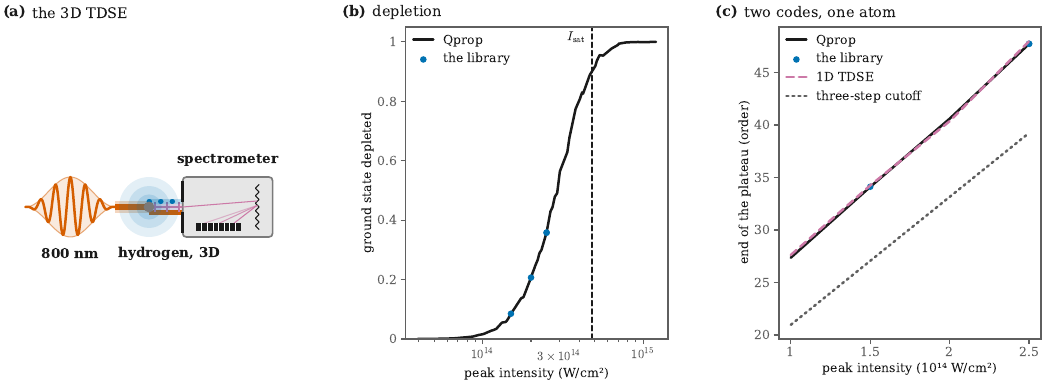}
\caption{The 3D TDSE of hydrogen against an independent code. (a)~An eight-cycle 800-nm pulse on hydrogen in three dimensions,
solved by the library's own 3D TDSE and by Qprop, an independent code. (b)~The depletion of the ground state against
the peak intensity (Qprop, line, and the library, points). It reaches 90~\% at the saturation intensity $I_{\rm
sat}=4.79\times10^{14}$~W/cm$^2$, which both codes give to 0.03~\%. (c)~The end of the plateau of one atom, the highest
order within 25~dB of the plateau. The two 3D codes give the same bin of the order grid, which is spaced by 1/8 order
(34.12 against 34.11 at $1.5\times10^{14}$~W/cm$^2$, 47.75 against 47.74 at $2.5\times10^{14}$, with Qprop's grid
scaled by 3200/3201). The 1D TDSE lies close, and all lie above the three-step cutoff, $I_p+3.17U_p$. The library's
velocity-gauge end at $2\times10^{14}$~W/cm$^2$ is not drawn. That spectrum does not fall 25~dB below its plateau
within the stored orders, which end at H110 (in the length gauge the end is H40.62)
(\texttt{benchmarks/\allowbreak{}data/\allowbreak{}tdse3d\_\allowbreak{}hydrogen.json} and the stored native runs).}
\label{fig:tdse3d}
\end{figure*}

The library's own three-dimensional TDSE of one active electron (\texttt{tdse3d}) has a radial core
and propagators in the length and the velocity gauge, whose gauge invariance is verified. We compare it with
Qprop~\cite{bauer2006}, an independent code, for an eight-cycle 800-nm pulse on hydrogen. The two give the same
depletion of the ground state, with the saturation intensity to 0.03~\%. They also give the same end of the plateau of
one atom to the bin of the order grid, both above the three-step cutoff (Fig.~\ref{fig:tdse3d}). The three-dimensional
ensembles of Fig.~\ref{MAIN-fig:clamp} of the main text are computed with Qprop shot by shot, and this comparison ties
the library's own solver to them.

\emph{The gated minimum of H$_2^+$.} The certified minimum of Fig.~\ref{MAIN-fig:molecules} of the main text is read
from the burst of one half-cycle. The spectrum of the burst is sampled every \fMolGridStep~a.u., its ratio to the atom's
is smoothed over \fMolSmoothWidth~a.u., and the half-cycle gate resolves \fMolGateWidth~a.u., or \fMolGateOrders{}
orders. The minimum lies at \fMolGated~a.u.\ with a shorter gate, against \claimCFiveMinimum~a.u.\ certified. Smoothed
over its fringes it lies at \fMolSmoothLow--\fMolSmoothHigh~a.u.\ from 0 to \fMolSmoothAngle$^\circ$ of tilt, where the
two-center factor would move it, so the gate may set it. In the full pulses the ratio of the odd-harmonic intensities is
smoothed over three odd orders.

\subsection{Free electrons: PINEM and attosecond electron bunching}
\label{sm:pinem} 
\begin{figure*}[t]
\includegraphics[width=\textwidth]{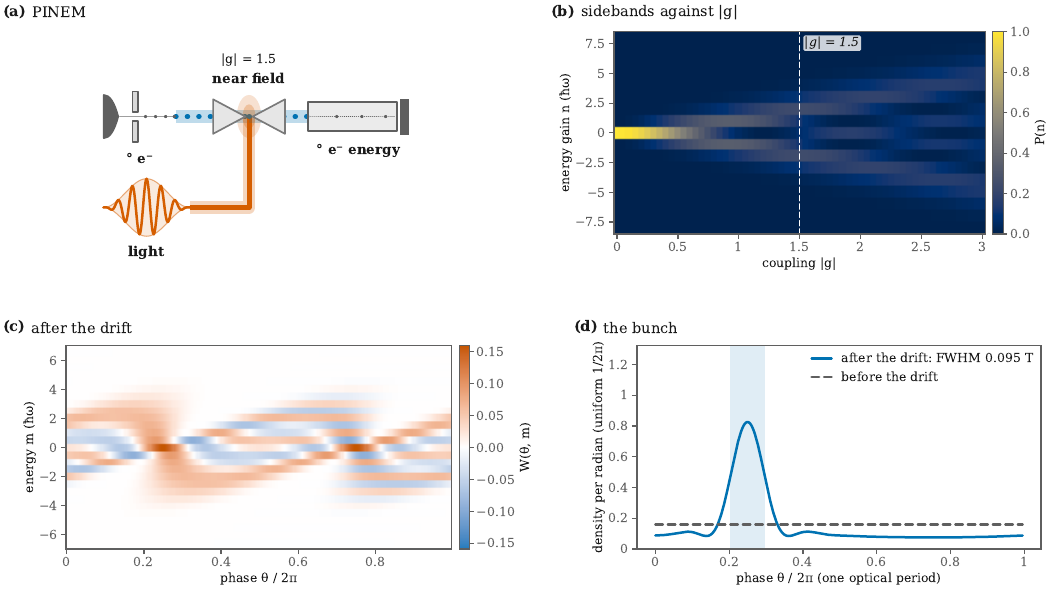}
\caption{PINEM and attosecond electron bunching. (a)~PINEM in the classical limit, with a free electron and a light field in the
near field of a structure, coupled with $|g|=1.5$, and its sidebands $c_n=J_n(2|g|)$ (the electron source and the
spectrometer drawn, not modeled, \bDrawn). (b)~The probabilities of the energy sidebands against $|g|$ (the mechanism
view \texttt{pinem\_\allowbreak{}ladder}). (c)~The electron's Wigner function over the optical phase $\theta$ and the
sideband index $m$ after the optimal drift, $\beta_d=0.37$ (in the energy index's quadratic phase). It has two maxima
per period, of which the copy at $\theta+\pi$ changes sign on the half-integer rows and cancels in the density. (d)~The
attosecond bunch that density forms, its width (shaded) $0.095\pm0.004$ of the optical period measured above the
profile's minimum (the mechanism view \texttt{electron\_\allowbreak{}bunching}). The bunch forms in the drift after the
interaction and is computed. A spectrometer, which reads the energies, does not see it.}
\label{fig:pinem}
\end{figure*}

In photon-induced near-field electron microscopy (PINEM)~\cite{barwick2009} a free electron exchanges
photons with a near field. It leaves on a ladder of energy sidebands, $c_n=J_n(2|g|)$ in the classical limit. The main
text asks which measurements of the ladder are well posed (Fig.~\ref{MAIN-fig:electrons}). Here the electron is
followed after the interaction. In a drift the sidebands acquire a phase quadratic in their index. At the optimal
drift the density of the electron forms a train of attosecond bunches, one per optical period (Fig.~\ref{fig:pinem}).
The bunch forms in the drift and is computed from the electron's Wigner function. A spectrometer, which reads the
energies, does not see it.

\emph{The rank of a tomography.} Four spectrograms read on the $d$ energies of a $d$-level state give $4d$ numbers for
its $d^2$ parameters (rank \fElxRankFive{} for the 25 at $d=5$). Read over the whole output spectrum, couplings of
phases 0 and $\pi/2$ ($0.2$, $0.4i$, $0.6$, $0.8i$) miss the imaginary parts of the coherences of even order (rank
\fElxRankWhole), since a coherence $\rho_{n,n+\Delta}$ enters only through $e^{i\Delta\phi}$. The $2d-1$ equally spaced
phases of Fig.~\ref{MAIN-fig:electrons}(c) of the main text fix all parameters.

\subsection{Structured fields: selection rules from the photon-number lattice}
\label{sm:selection} 
\begin{figure*}[t]
\includegraphics[width=\textwidth]{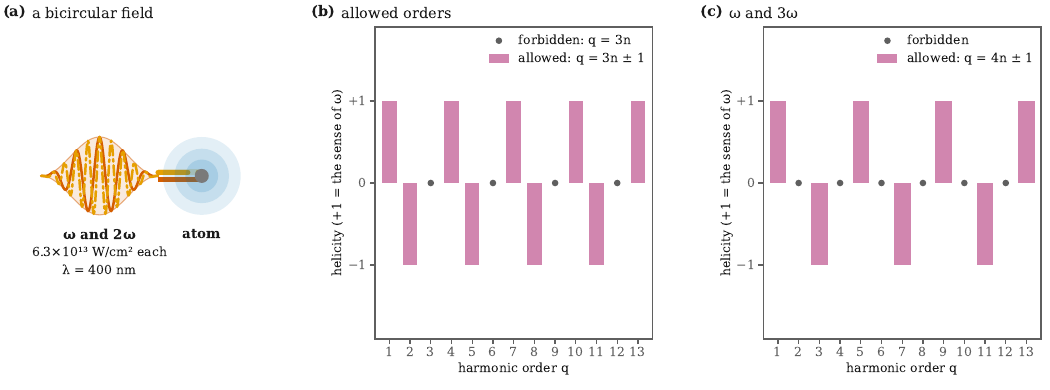}
\caption{Bicircular selection rules. (a)~A classical bicircular field, $\omega$ and $2\omega$ counter-rotating with
$E_1=E_2=0.03$~a.u.\ ($6.3\times10^{13}$~W/cm$^2$ each, $\omega=0.114$~a.u., 400~nm), on an atom. (b)~The orders its
threefold dynamical symmetry allows, $3n\pm1$ with the helicity of $\omega$ for $3n+1$ and of $2\omega$ for $3n-1$,
with the $3n$ orders forbidden (the mechanism view \texttt{bicircular\_\allowbreak{}rosette}). (c)~The rule for
counter-rotating $\omega$ and $3\omega$, a fourfold symmetry, from the photon-number lattice of the field alone
(\texttt{symmetry.\allowbreak{}symmetry\_\allowbreak{}from\_\allowbreak{}field}), drawn as in (b). The orders $4n\pm1$
are allowed, with the helicity of $\omega$ for $4n+1$ and of $3\omega$ for $4n-1$, and every other order is forbidden.}
\label{fig:selection}
\end{figure*}

A field with a dynamical symmetry forbids harmonics. A bicircular field of counter-rotating
$\omega$ and $2\omega$ is invariant under a rotation by $2\pi/3$ combined with a time shift of a third of a period. It
allows the orders $3n\pm1$ with the helicity of the color that supplies the extra photon. The library derives the
rule of any field from its photon-number lattice alone
(\texttt{symmetry.\allowbreak{}symmetry\_\allowbreak{}from\_\allowbreak{}field}), as the orders that photon-number and
angular-momentum conservation allow for the field's colors and helicities. For counter-rotating $\omega$ and
$3\omega$ it gives a fourfold rule, $4n\pm1$ (Fig.~\ref{fig:selection}). Section \ref{MAIN-sec:symmetry} of the main
text shows how the fluctuations of a quantum driver open the forbidden orders.

\subsection{Detection: a lossy photon-number-resolving detector}
\label{sm:detectors} 
\begin{figure*}[t]
\includegraphics[width=\textwidth]{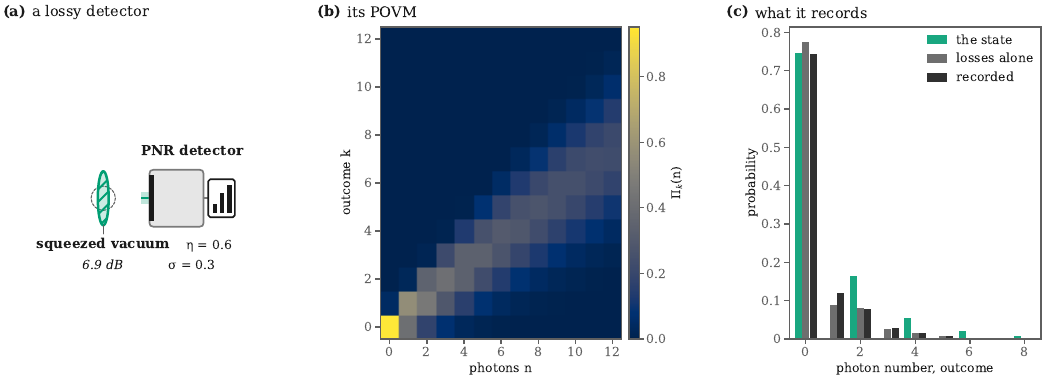}
\caption{A lossy photon-number-resolving detector. (a)~Squeezed vacuum, $r=0.8$ (6.9~dB, $\bar n=0.79$), on a
photon-number-resolving detector of efficiency 0.6 whose readout blurs the photon number by $\sigma=0.3$. (b)~The
detector's POVM, the probability $\Pi_k(n)$ of the outcome $k$ for $n$ photons. The losses spread each column below
the diagonal (the mechanism view \texttt{povm\_\allowbreak{}elements}). (c)~The photon-number distribution of the
squeezed vacuum, even numbers only, with the distribution the detector records and the record of its losses alone. The
losses put 12~\% of the record into odd outcomes and the blur another 4~\%, 16~\% in all. The blur also moves outcomes
out of zero, so that the record's $P(0)$, 0.743, falls below the state's 0.748, where the losses alone raise it to
0.776 (\texttt{PNRDetector.\allowbreak{}measured\_\allowbreak{}distribution}).}
\label{fig:pnr}
\end{figure*}

Every detector of the library is a measurement, a POVM, applied to the state it receives
(\texttt{measure.\allowbreak{}detectors}, \texttt{povm}). A photon-number-resolving detector of efficiency $\eta$ thins
the photon number binomially, and its readout blurs the thinned number. Its POVM element $\Pi_k(n)$ is the probability
of the outcome $k$ for $n$ photons. For squeezed vacuum, whose photon numbers are even, the record of a lossy detector
holds odd outcomes, and the blur moves outcomes out of zero (Fig.~\ref{fig:pnr}). A reconstruction that ignores the
detector reads the losses and the blur as properties of the light.

\section{Validation, limits and claims}
\label{sec:validation} Section~\ref{MAIN-sec:evidence} of the main text counts the checks of the validation suite
by the class of their reference. This section describes how the suite runs, the program of comparisons with
independent codes and the long computations. It then lists the limits of validity and the claims with their
evidence.

\subsection{The validation suite}
\label{sm:suite} The suite has \nRecords{} records, \nChecks{} checks in all. Each record is a validator that computes
with the library and compares the result with its reference. A check is labeled by the class of its reference. The
reference is a closed form (\textsf{CF}), a model of illustrative parameters (\textsf{MI}), or the parameters or values
of a publication (\textsf{MP}). It may also be an independent code on the same problem (\textsf{IC}), reproduced
measured data (\textsf{RD}), the stored output of a code read without a computation of the library (\textsf{XR}), or
arithmetic (\textsf{AR}). A comparison outside the documented domain of what it tests is not a check but a limit of
validity (Sec.~\ref{sm:limits}).

The suite runs record by record (\texttt{ultrafastq.\allowbreak{}benchmarks.\allowbreak{}runner}). Each record runs in
a new process that has imported only the library. While it runs, the interpreter's monitoring events name the code it
executes, and an audit hook names the files it opens. The record then depends on the definitions of the library whose
code it ran, followed through imports, on the data it read and on the versions of Python and of its packages. A record
has a median of \nSuiteDepsMedian{} dependencies (at most \nSuiteDepsMax{}), with \nSuiteDepsDistinct{} distinct ones
in \nSuiteDepModules{} modules in all. Definitions are hashed by their syntax trees without docstrings, and data by
content. A record is therefore reused while every dependency hashes as it did, and recomputed otherwise. The test tier
of a release recomputes every record in a new process, with one thread each for BLAS, OpenMP and numba. It requires
every check to equal the stored suite bit for bit, which checks the reuse, and a release passes it.

\subsection{Independent codes}
\label{sm:independent} A check is \textsf{IC} only when the library computes, in the check, the value it compares, and
the other side comes from a code that does not share the library's implementation. A comparison of two routes of the
library is a closed form (\texttt{benchmarks.\allowbreak{}independent\_\allowbreak{}codes}). The registry names
\nICCodes{} codes. QuTiP \icVersionQutip{} with its permutation-invariant module, The Walrus \icVersionWalrus{} and
PySCF \icVersionPyscf{} are installed and run live. Qprop~3.2 and CUED enter through \nICReferences{} references. Each
reference has its code and version, its input deck, the procedure that produced it and the SHA-256 of its files
(\nICFiles{} in all), which \texttt{verify\_\allowbreak{}reference} recomputes. SCID-TDSE, RMT, Luna.jl, eTraj.jl,
Octopus and SALMON ran on a cluster from the library's runners, and their comparisons are stored with the long
computations. The short-pulse comparisons of the library's propagation with Luna.jl~\cite{brahms2026} hold with
Luna.jl's integration tolerance at $10^{-11}$ and $10^{-12}$. A comparison with tRecX~\cite{scrinzi2022} needs data that
are not public. Each of the \nICProtocols{} \textsf{IC} and \textsf{XR} checks has a comparison protocol. It states the
code, the observables, the criterion as coded and its justification, the parameters, and the convergence evidence of
each side.

The library record \texttt{independent\_\allowbreak{}codes} makes \nICLive{} comparisons with QuTiP and The Walrus in
every validation (Table~\ref{tab:icLive}). Each tolerance follows from the error estimates of both sides, such as a
solver's spread between tolerances, a truncation, a quadrature bound, or a time-step bias computed exactly. These
comparisons test what a closed form cannot. The resonant Mollow triplet is symmetric and cannot reveal a spectrum
mirrored in frequency. For the detuned, dephased triplet, however, the emission spectrum of the open-system engine
differs from QuTiP's by $\icSpectrumDev$, where a mirrored one would differ by \icMirror{} of its peak. In a network
of three lower sidebands the other two amplify a heralded seed further. Heralding \icHeraldH{} photons leaves
\icHeraldTrue{} photons in the seed on average (The Walrus, and a closed form), not the \icHeraldLadder{} of a
two-mode squeezed vacuum. The route therefore refuses a network whose seed and sideband are not a two-mode squeezed
vacuum.

\begin{table*}[t]
\caption{The comparisons with independent codes run live in every validation (library record
\texttt{independent\_\allowbreak{}codes}, module \texttt{benchmarks.\allowbreak{}independent}). The value is the
largest deviation, the largest deviation in units of its tolerance, or the largest $|z|$ of a Monte Carlo mean.}
\label{tab:icLive}
\footnotesize
\begin{ruledtabular}
\begin{tabular}{p{0.50\textwidth}p{0.12\textwidth}p{0.12\textwidth}p{0.16\textwidth}}
comparison & code & value & criterion \\
\hline
Lindblad steady state (open\_\allowbreak{}systems), four parameter sets & QuTiP 5 & $<10^{-14}$ & $<10^{-10}$ \\
resonance-fluorescence $g^{(2)}(\tau)$, regression theorem & QuTiP 5 & $6\times10^{-10}$ & $<10^{-8}$ \\
Mollow spectrum, resonant and detuned with dephasing (normalized) & QuTiP 5 & $6\times10^{-5}$ & $<10^{-3}$ of the peak \\
quantum-jump trajectories against the master equation ($|z|$) & QuTiP 5 & 0.78 & $|z|\le4$ \\
photon-subtracted and -added squeezed vacuum & QuTiP 5 & 0.06 & deviation/tolerance $<1$ \\
state heralded by an on/off click of efficiency $\eta$ & QuTiP 5 & 0.29 & deviation/tolerance $<1$ \\
Jaynes--Cummings atom: Floquet quasi-energy gap & QuTiP 5 & 0.03 & deviation/tolerance $<1$ \\
Jaynes--Cummings atom with two harmonic modes: driven propagation & QuTiP 5 & 0.12 & deviation/tolerance $<1$ \\
hybrid matter--field states (PINEM, ionization back-action) & QuTiP 5 & 0.01 & deviation/tolerance $<1$ \\
twin-beam and QSHHG heralding (hafnians) & The Walrus & $<10^{-14}$ & $<10^{-12}$ \\
click patterns of harmonic combs (loop Torontonian) & The Walrus & $<10^{-14}$ & $<10^{-12}$ \\
photon-number covariances and $g^{(2)}$ of Gaussian states & The Walrus & $<10^{-14}$ & $<10^{-12}$ \\
Fock- and click-conditioned statistics (loop hafnians) & The Walrus & $<10^{-14}$ & $<10^{-12}$ \\
photon-number-resolving POVM with loss (24 modes and efficiencies) & The Walrus & $<10^{-14}$ & $<10^{-12}$ \\
homodyne POVM, also on a click-heralded twin beam & QuTiP 5 & 0.07 & deviation/tolerance $<1$ \\
open few-mode QED: ionization sink, photon loss, photon master equation & QuTiP 5 & 0.27 & deviation/tolerance $<1$ \\
velocity-gauge semiconductor Bloch equations, two-band Dirac model (current, CUED's tests 01 and 02) & CUED & $2\times10^{-5}$ & $<2\times10^{-4}$ of the largest $|j|$ \\

\end{tabular}
\end{ruledtabular}
\end{table*}

\subsection{Long computations}
\label{sm:longruns} Some results do not fit a workstation. They are the three-dimensional TDSE ensembles of hydrogen,
argon and xenon, the long pulses, the trajectory-level scans of multimode BSV and the runs of the independent codes.
They are computed on a cluster by the workflows of the repository, whose rules call workers of the library, so the
code of a cluster job has tests like any other code. A job stores its single-shot response under the hash of its
content (the medium, the field, the options and the library version). It stores it with the library version, the
container image, the hashes of its inputs, its command, its resources and its run time. The job that assembles an
ensemble averages the stored responses through the same code as a computation in one process, so the two agree bit
for bit. A command brings a finished run into the repository, compares each result with the stored one and writes a
report that is reviewed like code. The returned data of \nReproRulesThree{} campaigns are stored (level~3 of
Table~\ref{tab:repro}). Their large run stores are deposits outside the repository, fetched and verified by size and
SHA-256.

\subsection{Limits of validity}
\label{sm:limits} The records compute \nLimits{} comparisons outside the documented domain of what they test, and
the suite reports them beside its checks (\texttt{benchmarks.\allowbreak{}limits}, Table~\ref{tab:limits}). Of
these, \nLimitsModel{} test an approximate model beyond its documented accuracy, and \nLimitsMeasurement{} test a
model against a measurement or a published result that it does not reproduce. Another \nLimitsPrediction{} are
predictions stated before their result that did not hold, \nLimitsHypothesis{} are hypotheses that the data reject,
and \nLimitsUncertified{} are values without a convergence certificate. The last \nLimitsAgreement{} compare
independent codes, or the release on another machine, beyond their stated agreement. A limit is not a check. The
capability is documented with it, and the model is not used beyond it.

\begin{table*}[t]
\caption{The limits of validity that the validation suite reports beside its checks (\texttt{benchmarks.\allowbreak{}limits}): comparisons outside the documented domain of what they test, by kind (part 1 of 5). The stored suite holds each with its value and its criterion.}
\label{tab:limits}
\footnotesize
\begin{ruledtabular}
\begin{tabular}{p{0.1\textwidth}p{0.37\textwidth}p{0.45\textwidth}}
kind & record and comparison & what it finds \\
\hline
model & \texttt{clamp\_\allowbreak{}factor\_\allowbreak{}estimators} \newline \texttt{node\_\allowbreak{}quadrature\_\allowbreak{}bias\_\allowbreak{}of\_\allowbreak{}c\_\allowbreak{}within\_\allowbreak{}the\_\allowbreak{}uncertainty} & the midpoint-node quadrature of c is biased by 0.13 against the unbiased estimate (0.1 stated) \\
model & \texttt{clamp\_\allowbreak{}factor\_\allowbreak{}estimators} \newline \texttt{stored\_\allowbreak{}c\_\allowbreak{}within\_\allowbreak{}their\_\allowbreak{}uncertainty} & the unbiased estimators move midpoint-node values of c by up to 0.21 \\
model & \texttt{clamp\_\allowbreak{}factor\_\allowbreak{}estimators} \newline \texttt{stratified\_\allowbreak{}and\_\allowbreak{}qmc\_\allowbreak{}importance\_\allowbreak{}reach\_\allowbreak{}half\_\allowbreak{}an\_\allowbreak{}order\_\allowbreak{}at\_\allowbreak{}128} & the stratified and quasi-Monte Carlo importance estimators spread by 3.7 and 4.9 orders at 128 waveforms and by 2.7 and 1.9 at 512 (0.5 stated) \\
model & \texttt{consistency\_\allowbreak{}matrix} \newline \texttt{orbit\_\allowbreak{}sfa\_\allowbreak{}c\_\allowbreak{}dense\_\allowbreak{}8} & the orbit model from the dense spectrum: 6.4 \% rms at 8 cycles \\
model & \texttt{consistency\_\allowbreak{}matrix} \newline \texttt{orbit\_\allowbreak{}sfa\_\allowbreak{}c\_\allowbreak{}peak\_\allowbreak{}envelope\_\allowbreak{}8} & the orbit model of c misses 5 \% at 8 cycles (15 \% low) \\
model & \texttt{coulomb\_\allowbreak{}orbits\_\allowbreak{}against\_\allowbreak{}3d} \newline \texttt{quantum\_\allowbreak{}orbits\_\allowbreak{}against\_\allowbreak{}the\_\allowbreak{}full\_\allowbreak{}tail\_\allowbreak{}3d} & quantum orbits miss hydrogen's full-tail 3D map (Hellinger 0.23) \\
model & \texttt{coulomb\_\allowbreak{}orbits\_\allowbreak{}against\_\allowbreak{}3d} \newline \texttt{scts\_\allowbreak{}against\_\allowbreak{}the\_\allowbreak{}full\_\allowbreak{}tail\_\allowbreak{}3d} & coherent SCTS far from the full-tail map (Hellinger 0.485) \\
model & \texttt{coulomb\_\allowbreak{}orbits\_\allowbreak{}caustics} \newline \texttt{quantum\_\allowbreak{}orbits\_\allowbreak{}against\_\allowbreak{}the\_\allowbreak{}full\_\allowbreak{}tail\_\allowbreak{}3d\_\allowbreak{}uniform} & the uniform sum at folds leaves hydrogen's map unchanged (0.230 against 0.2) \\
model & \texttt{emulators} \newline \texttt{cokriging\_\allowbreak{}average\_\allowbreak{}within\_\allowbreak{}two\_\allowbreak{}sigma} & co-kriging on 24 ADK and 6 TDSE points lies 3.3 standard deviations from the 1D TDSE's average: its error is too small \\
model & \texttt{engines\_\allowbreak{}continuum} \newline \texttt{qrs\_\allowbreak{}photoelectron\_\allowbreak{}plateau\_\allowbreak{}within\_\allowbreak{}a\_\allowbreak{}factor\_\allowbreak{}3\_\allowbreak{}of\_\allowbreak{}3d} & QRS with the exact elastic cross-section leaves 3D 5.8-15x above \\
model & \texttt{engines\_\allowbreak{}orbits} \newline \texttt{quantum\_\allowbreak{}orbits\_\allowbreak{}against\_\allowbreak{}the\_\allowbreak{}3d\_\allowbreak{}tdse\_\allowbreak{}for\_\allowbreak{}hydrogen} & Coulomb quantum orbits meet two of three measures of hydrogen's 3D map \\
model & \texttt{macroscopic\_\allowbreak{}rzt} \newline \texttt{rzt\_\allowbreak{}bsv\_\allowbreak{}end\_\allowbreak{}with\_\allowbreak{}the\_\allowbreak{}exact\_\allowbreak{}reading} & (r, z, t) BSV end 12 orders above the peak model with the exact reading \\
model & \texttt{macroscopic\_\allowbreak{}rzt} \newline \texttt{rzt\_\allowbreak{}bsv\_\allowbreak{}end\_\allowbreak{}with\_\allowbreak{}the\_\allowbreak{}output\_\allowbreak{}at\_\allowbreak{}220\_\allowbreak{}samples} & (r, z, t) ends 14 orders above the peak-intensity model for BSV \\
model & \texttt{macroscopic\_\allowbreak{}rzt} \newline \texttt{rzt\_\allowbreak{}bsv\_\allowbreak{}end\_\allowbreak{}with\_\allowbreak{}the\_\allowbreak{}output\_\allowbreak{}by\_\allowbreak{}the\_\allowbreak{}headroom} & (r, z, t) BSV end 8 orders above the peak model \\
model & \texttt{macroscopic\_\allowbreak{}rzt} \newline \texttt{rzt\_\allowbreak{}coherent\_\allowbreak{}ends\_\allowbreak{}with\_\allowbreak{}the\_\allowbreak{}exact\_\allowbreak{}reading} & two coherent configurations at 2 I\_sat in the focus 12 orders below the model \\
model & \texttt{maxwell\_\allowbreak{}bloch\_\allowbreak{}gain} \newline \texttt{hermitian\_\allowbreak{}within\_\allowbreak{}4sigma} & the Hermitian noise overestimates the exact cascade of 4-7 emitters by 5-8 \% \\
\end{tabular}
\end{ruledtabular}
\end{table*}
\begin{table*}[t]
\caption{The limits of validity that the validation suite reports beside its checks (\texttt{benchmarks.\allowbreak{}limits}): comparisons outside the documented domain of what they test, by kind (part 2 of 5). The stored suite holds each with its value and its criterion.}
\label{tab:limits2}
\footnotesize
\begin{ruledtabular}
\begin{tabular}{p{0.1\textwidth}p{0.37\textwidth}p{0.45\textwidth}}
kind & record and comparison & what it finds \\
\hline
model & \texttt{molecular\_\allowbreak{}channels} \newline \texttt{n2\_\allowbreak{}single\_\allowbreak{}centre\_\allowbreak{}hartree\_\allowbreak{}fock\_\allowbreak{}documented} & N2's single-center Hartree-Fock energy lies 0.54 hartree above PySCF's at l\_max 12 (0.90 at l\_max 8) \\
model & \texttt{photoelectron\_\allowbreak{}plateau\_\allowbreak{}3d} \newline \texttt{coulomb\_\allowbreak{}tail\_\allowbreak{}plateau\_\allowbreak{}within\_\allowbreak{}a\_\allowbreak{}factor\_\allowbreak{}3} & argon's plateau 5.5-8.6x above SFA with the tail cut \\
model & \texttt{photoelectron\_\allowbreak{}plateau\_\allowbreak{}3d} \newline \texttt{plateau\_\allowbreak{}end\_\allowbreak{}within\_\allowbreak{}6pct\_\allowbreak{}of\_\allowbreak{}the\_\allowbreak{}law\_\allowbreak{}on\_\allowbreak{}converged\_\allowbreak{}grids} & converged: 3.4-7.9 \% below the law above 0.5 x 4.25e14 \\
model & \texttt{photoelectron\_\allowbreak{}plateau\_\allowbreak{}3d} \newline \texttt{plateau\_\allowbreak{}end\_\allowbreak{}within\_\allowbreak{}6pct\_\allowbreak{}of\_\allowbreak{}the\_\allowbreak{}sfa\_\allowbreak{}on\_\allowbreak{}converged\_\allowbreak{}grids} & converged 3D end -6.9 to -7.2 \% from the SFA at 0.6-0.8 \\
model & \texttt{photoelectron\_\allowbreak{}plateau\_\allowbreak{}3d} \newline \texttt{plateau\_\allowbreak{}height\_\allowbreak{}against\_\allowbreak{}qrs\_\allowbreak{}on\_\allowbreak{}converged\_\allowbreak{}grids} & QRS 5.2-10.2x below the converged 3D plateau \\
model & \texttt{photoelectron\_\allowbreak{}plateau\_\allowbreak{}3d} \newline \texttt{plateau\_\allowbreak{}height\_\allowbreak{}against\_\allowbreak{}the\_\allowbreak{}first\_\allowbreak{}born\_\allowbreak{}sfa\_\allowbreak{}on\_\allowbreak{}converged\_\allowbreak{}grids} & converged plateau 104-179x the first-Born SFA \\
model & \texttt{photoelectrons} \newline \texttt{sfa\_\allowbreak{}electron\_\allowbreak{}clamp\_\allowbreak{}against\_\allowbreak{}the\_\allowbreak{}orbit\_\allowbreak{}model} & the SFA's electron clamp factor lies 34 \% (Ar) and 7 \% (H) below the orbit model's (6 \% stated); the single-shot growth of the 3D TDSE, 33 \% below both, does not decide between them \\
model & \texttt{qed\_\allowbreak{}expansion\_\allowbreak{}routes} \newline \texttt{a\_\allowbreak{}route\_\allowbreak{}at\_\allowbreak{}h7\_\allowbreak{}h9\_\allowbreak{}in\_\allowbreak{}the\_\allowbreak{}480\_\allowbreak{}box} & in the 480 a.u. box the best route misses the exact H7 and H9 by 17 \% at 196 photons and by more at 400 and 784 (10 \% stated) \\
model & \texttt{qed\_\allowbreak{}expansion\_\allowbreak{}routes} \newline \texttt{expansion\_\allowbreak{}not\_\allowbreak{}worse\_\allowbreak{}with\_\allowbreak{}784\_\allowbreak{}photons} & the order-2 Wigner route at H9 worsens with more photons \\
model & \texttt{qed\_\allowbreak{}expansion\_\allowbreak{}routes} \newline \texttt{routes\_\allowbreak{}at\_\allowbreak{}h3\_\allowbreak{}h5\_\allowbreak{}in\_\allowbreak{}the\_\allowbreak{}480\_\allowbreak{}box} & in the 480 a.u. box the routes miss the exact H3 and H5 by up to 24 \% (5 \% stated) \\
model & \texttt{qrs\_\allowbreak{}against\_\allowbreak{}3d} \newline \texttt{qrs\_\allowbreak{}within\_\allowbreak{}3db\_\allowbreak{}of\_\allowbreak{}3d\_\allowbreak{}harmonics} & QRS-corrected SFA 3.42-4.57 dB from 3D \\
model & \texttt{quantum\_\allowbreak{}driver\_\allowbreak{}bunching} \newline \texttt{sfa\_\allowbreak{}g2\_\allowbreak{}within\_\allowbreak{}0p62\_\allowbreak{}of\_\allowbreak{}3d\_\allowbreak{}at\_\allowbreak{}400\_\allowbreak{}samples} & the SFA's g2 at H3 0.73 decades below 3D with the headroom \\
model & \texttt{quantum\_\allowbreak{}driver\_\allowbreak{}bunching} \newline \texttt{sfa\_\allowbreak{}g2\_\allowbreak{}within\_\allowbreak{}the\_\allowbreak{}model\_\allowbreak{}spread\_\allowbreak{}at\_\allowbreak{}120\_\allowbreak{}samples} & the SFA's g2 at H3 0.73 decades below 3D \\
model & \texttt{quantum\_\allowbreak{}orbits} \newline \texttt{coulomb\_\allowbreak{}corrected\_\allowbreak{}sfa\_\allowbreak{}within\_\allowbreak{}3\_\allowbreak{}db\_\allowbreak{}of\_\allowbreak{}3d} & the Coulomb-corrected SFA lies 3.03-3.30 dB rms from 3D against 3 dB \\
model & \texttt{tdse3d\_\allowbreak{}clamp\_\allowbreak{}factor} \newline \texttt{every\_\allowbreak{}point\_\allowbreak{}node\_\allowbreak{}certified} & the SFA clamp scans are node-certified at 1-2.5e14 W/cm$^2$ only \\
model & \texttt{two\_\allowbreak{}centre\_\allowbreak{}minimum\_\allowbreak{}3d} \newline \texttt{minimum\_\allowbreak{}follows\_\allowbreak{}the\_\allowbreak{}two\_\allowbreak{}centre\_\allowbreak{}bracket} & at 20 degrees the two-center minimum lies 3.1 orders off \\
\end{tabular}
\end{ruledtabular}
\end{table*}
\begin{table*}[t]
\caption{The limits of validity that the validation suite reports beside its checks (\texttt{benchmarks.\allowbreak{}limits}): comparisons outside the documented domain of what they test, by kind (part 3 of 5). The stored suite holds each with its value and its criterion.}
\label{tab:limits3}
\footnotesize
\begin{ruledtabular}
\begin{tabular}{p{0.1\textwidth}p{0.37\textwidth}p{0.45\textwidth}}
kind & record and comparison & what it finds \\
\hline
model & \texttt{two\_\allowbreak{}centre\_\allowbreak{}minimum\_\allowbreak{}3d} \newline \texttt{qrs\_\allowbreak{}minimum\_\allowbreak{}shift\_\allowbreak{}with\_\allowbreak{}the\_\allowbreak{}angle} & the QRS minimum drifts with the angle \\
measurement & \texttt{delapena2026entanglement} \newline \texttt{cauchy\_\allowbreak{}schwarz\_\allowbreak{}violation\_\allowbreak{}between\_\allowbreak{}harmonics} & the Cauchy-Schwarz violation between harmonics is not reproduced once the propagator starts from its stationary ground state \\
measurement & \texttt{nuclear\_\allowbreak{}motion\_\allowbreak{}sih4} \newline \texttt{one\_\allowbreak{}mode\_\allowbreak{}model\_\allowbreak{}against\_\allowbreak{}the\_\allowbreak{}measurement} & SiH4's totally symmetric stretch alone decoheres the pair of states in 64 fs at the earliest, where 15 fs is measured \\
measurement & \texttt{solids} \newline \texttt{cutoff\_\allowbreak{}against\_\allowbreak{}ghimire\_\allowbreak{}2011} & ZnO's single-line spectrum ends at H29.1 at 0.6 V/A, 0.1 order beyond the criterion H21-H29, where Ghimire 2011 sees H25 \\
measurement & \texttt{tdcis\_\allowbreak{}xenon\_\allowbreak{}hhg} \newline \texttt{enhancement\_\allowbreak{}within\_\allowbreak{}half\_\allowbreak{}a\_\allowbreak{}decade\_\allowbreak{}at\_\allowbreak{}the\_\allowbreak{}cutoff\_\allowbreak{}30} & xenon's interchannel enhancement at the converged energy cutoff: 2.2 in its largest 5 eV bin and 1.4 over 60-125 eV (2.9 and 2.2 below saturation at 2.2 um), against the order of magnitude that Pabst and Santra report \\
measurement & \texttt{tip\_\allowbreak{}emission} \newline \texttt{heimerl2024\_\allowbreak{}tail\_\allowbreak{}at\_\allowbreak{}every\_\allowbreak{}operating\_\allowbreak{}point} & the first-principles tip overpredicts the $\geq$30-electron tail of Heimerl 2024 by 1.5-2.6x \\
measurement & \texttt{vibronic\_\allowbreak{}sih4} \newline \texttt{vibronic\_\allowbreak{}model\_\allowbreak{}against\_\allowbreak{}the\_\allowbreak{}measurement} & the B-C vibronic model of SiH4 decoheres at 40 fs, where 15 fs is measured (its revival at 51 fs lies in the measured 40-55 fs) \\
prediction & \texttt{maxwell\_\allowbreak{}bloch\_\allowbreak{}gain} \newline \texttt{gain\_\allowbreak{}narrowing\_\allowbreak{}hermitian} & no gain narrowing below the natural line \\
prediction & \texttt{maxwell\_\allowbreak{}bloch\_\allowbreak{}gain} \newline \texttt{gain\_\allowbreak{}narrowing\_\allowbreak{}phenomenological} & no gain narrowing (phenomenological noise) \\
prediction & \texttt{predictions} \newline \texttt{noise\_\allowbreak{}induced\_\allowbreak{}even\_\allowbreak{}harmonics\_\allowbreak{}\_\allowbreak{}877f0f4a9c41bc0a} & the noise-induced even harmonic 4.55x the prediction \\
prediction & \texttt{predictions} \newline \texttt{saturation\_\allowbreak{}intensity\_\allowbreak{}\_\allowbreak{}04a7e7b229f7553f} & I\_sat +1.69 \% against the 1 \% budget \\
prediction & \texttt{predictions} \newline \texttt{saturation\_\allowbreak{}intensity\_\allowbreak{}\_\allowbreak{}d4c8ab45bf762955} & I\_sat +1.60 \% against the 1 \% budget \\
prediction & \texttt{silane\_\allowbreak{}vibronic\_\allowbreak{}coherence} \newline \texttt{decoherence\_\allowbreak{}within\_\allowbreak{}15fs} & the harmonic model decoheres in 21.3 fs \\
prediction & \texttt{silane\_\allowbreak{}vibronic\_\allowbreak{}coherence} \newline \texttt{revival\_\allowbreak{}in\_\allowbreak{}40\_\allowbreak{}55fs} & no revival within 80 fs in the harmonic model \\
prediction & \texttt{two\_\allowbreak{}colour\_\allowbreak{}even\_\allowbreak{}harmonics} \newline \texttt{prediction\_\allowbreak{}877f0f4a\_\allowbreak{}within\_\allowbreak{}its\_\allowbreak{}budget} & the noise-induced even harmonic is 4.55x the registered prediction \\
hypothesis & \texttt{heimerl2024} \newline \texttt{bsv\_\allowbreak{}fano\_\allowbreak{}chi2\_\allowbreak{}one\_\allowbreak{}mode\_\allowbreak{}number} & the gamma-mixed Poisson law with one mode number is rejected by the six BSV Fano factors of Heimerl 2024 (p = 0.007) \\
\end{tabular}
\end{ruledtabular}
\end{table*}
\begin{table*}[t]
\caption{The limits of validity that the validation suite reports beside its checks (\texttt{benchmarks.\allowbreak{}limits}): comparisons outside the documented domain of what they test, by kind (part 4 of 5). The stored suite holds each with its value and its criterion.}
\label{tab:limits4}
\footnotesize
\begin{ruledtabular}
\begin{tabular}{p{0.1\textwidth}p{0.37\textwidth}p{0.45\textwidth}}
kind & record and comparison & what it finds \\
\hline
hypothesis & \texttt{photoelectron\_\allowbreak{}plateau\_\allowbreak{}3d} \newline \texttt{absorber\_\allowbreak{}tested\_\allowbreak{}as\_\allowbreak{}the\_\allowbreak{}cause} & the absorber is not the cause of the end's surface dependence \\
hypothesis & \texttt{two\_\allowbreak{}centre\_\allowbreak{}minimum\_\allowbreak{}3d} \newline \texttt{gated\_\allowbreak{}minimum\_\allowbreak{}follows\_\allowbreak{}the\_\allowbreak{}two\_\allowbreak{}centre\_\allowbreak{}bracket} & the minimum of a gated half-cycle does not follow k R cos(theta) = pi: the gate holds it in place \\
uncertified & \texttt{photoelectron\_\allowbreak{}plateau\_\allowbreak{}3d} \newline \texttt{end\_\allowbreak{}at\_\allowbreak{}1p4\_\allowbreak{}isat\_\allowbreak{}converged\_\allowbreak{}in\_\allowbreak{}the\_\allowbreak{}surface} & hydrogen's photoelectron median at 1.4 I\_sat moves by 0.14 decade between the surfaces at 60 and 90 a.u. (0.1 stated), and the surface at 90 a.u. gives no end \\
uncertified & \texttt{photoelectron\_\allowbreak{}plateau\_\allowbreak{}3d} \newline \texttt{end\_\allowbreak{}at\_\allowbreak{}2p8\_\allowbreak{}isat\_\allowbreak{}on\_\allowbreak{}the\_\allowbreak{}grid\_\allowbreak{}of\_\allowbreak{}the\_\allowbreak{}largest\_\allowbreak{}surfaces} & at 2.8 I\_sat the surface at 60 a.u. gives no end and the one at 90 a.u. an end at 37 Up, beyond the grid (15.3 Up) \\
uncertified & \texttt{photoelectron\_\allowbreak{}plateau\_\allowbreak{}3d} \newline \texttt{median\_\allowbreak{}converged\_\allowbreak{}in\_\allowbreak{}the\_\allowbreak{}field\_\allowbreak{}free\_\allowbreak{}time} & the photoelectron median at 2.8 I\_sat moves by 0.105 decade between 400 and 800 a.u. of field-free propagation (0.1 stated) \\
uncertified & \texttt{photoelectron\_\allowbreak{}plateau\_\allowbreak{}3d} \newline \texttt{single\_\allowbreak{}shot\_\allowbreak{}growth\_\allowbreak{}within\_\allowbreak{}the\_\allowbreak{}model\_\allowbreak{}term\_\allowbreak{}at\_\allowbreak{}the\_\allowbreak{}partners} & the single-shot growth of the end to 2.8 I\_sat lies 33 \% below the orbit model's (6 \% stated), from an end the grid does not hold \\
uncertified & \texttt{qed\_\allowbreak{}expansion\_\allowbreak{}routes} \newline \texttt{box\_\allowbreak{}converged\_\allowbreak{}between\_\allowbreak{}240\_\allowbreak{}and\_\allowbreak{}480} & the exact amplitudes and the routes move by up to 17 \% at H3-H9 between the boxes of 240 and 480 a.u. (2 \% stated) \\
uncertified & \texttt{records\_\allowbreak{}at\_\allowbreak{}scale} \newline \texttt{argon\_\allowbreak{}bell\_\allowbreak{}value\_\allowbreak{}converged\_\allowbreak{}in\_\allowbreak{}l\_\allowbreak{}max} & argon's ionized fraction (5e-7) moves by 13 \% between l\_max 12 and 14 (10 \% stated); the CHSH value 2.734 is converged to 0.0015 \\
uncertified & \texttt{records\_\allowbreak{}at\_\allowbreak{}scale} \newline \texttt{krypton\_\allowbreak{}coherence\_\allowbreak{}converged\_\allowbreak{}in\_\allowbreak{}l\_\allowbreak{}max} & krypton's degree of coherence moves by 0.015 between l\_max 14 and 18 (0.01 stated): 0.652 at l\_max 18, 0.663 in the focal average, 0.63 measured \\
uncertified & \texttt{silane\_\allowbreak{}vibronic\_\allowbreak{}coherence} \newline \texttt{beat\_\allowbreak{}in\_\allowbreak{}the\_\allowbreak{}measured\_\allowbreak{}bracket\_\allowbreak{}at\_\allowbreak{}aug\_\allowbreak{}cc\_\allowbreak{}pvqz} & the vertical B-C beat of SiH4 from EOM-CCSD is 1.31, 1.46 and 1.63 fs in aug-cc-pVDZ, aug-cc-pVTZ and aug-cc-pVQZ (measured: 1.31-1.39 fs): it moves by as much from the triple to the quadruple basis as from the double to the triple, the Rydberg state C falling by 0.2-0.3 eV each time \\
uncertified & \texttt{silane\_\allowbreak{}vibronic\_\allowbreak{}coherence} \newline \texttt{degenerate\_\allowbreak{}modes\_\allowbreak{}converged\_\allowbreak{}at\_\allowbreak{}bond\_\allowbreak{}64} & SiH4's degenerate modes: the coherence moves by 0.024 between bond dimensions 48 and 64 (0.02 stated), the discarded weight 0.16 \\
uncertified & \texttt{tdcasscf\_\allowbreak{}ladder} \newline \texttt{cas\_\allowbreak{}2\_\allowbreak{}5\_\allowbreak{}against\_\allowbreak{}cas\_\allowbreak{}2\_\allowbreak{}9\_\allowbreak{}within\_\allowbreak{}1db} & helium's harmonics H3-H13 move by 2.0 dB rms from CAS(2,5) to CAS(2,9), each converged in the time step (1 dB stated): 4.7 dB at H9, the weakest of the six lines, and 0.66 dB over the other five \\
uncertified & \texttt{tdse3d\_\allowbreak{}clamp\_\allowbreak{}factor} \newline \texttt{argon\_\allowbreak{}and\_\allowbreak{}xenon\_\allowbreak{}c\_\allowbreak{}with\_\allowbreak{}one\_\allowbreak{}replica} & argon's 3D clamp factor rests on one replica, whose ensemble ends are floors; xenon's level is certified by four replicas \\
uncertified & \texttt{tdse3d\_\allowbreak{}clamp\_\allowbreak{}factor} \newline \texttt{importance\_\allowbreak{}stratified\_\allowbreak{}c\_\allowbreak{}lies\_\allowbreak{}in\_\allowbreak{}the\_\allowbreak{}node\_\allowbreak{}band} & the stratified clamp factor of the Qprop noble-gas runs has no node certificate (the level changes by 7.1 orders between node counts) \\
uncertified & \texttt{tdse3d\_\allowbreak{}clamp\_\allowbreak{}factor} \newline \texttt{strong\_\allowbreak{}node\_\allowbreak{}at\_\allowbreak{}2p5e15\_\allowbreak{}certified\_\allowbreak{}in\_\allowbreak{}l\_\allowbreak{}max\_\allowbreak{}and\_\allowbreak{}the\_\allowbreak{}step} & hydrogen's strong node at 2.5e15 W/cm$^2$: the end moves by 26 orders on one of three angular grids and by 0.5 order at half the step (0.1 stated); the atom is depleted before the peak (ground state 3e-4), its spectrum beyond H100 lies 110 dB and more below its largest line, and the measure reads the edge of the grid's energy range (H760) as the end \\
uncertified & \texttt{tdse3d\_\allowbreak{}clamp\_\allowbreak{}factor} \newline \texttt{the\_\allowbreak{}3d\_\allowbreak{}extension\_\allowbreak{}is\_\allowbreak{}largest\_\allowbreak{}at\_\allowbreak{}the\_\allowbreak{}lowest\_\allowbreak{}mean} & the ordering of the 3D extension across the means rests on levels without a node certificate (8.6 orders between node counts) \\
\end{tabular}
\end{ruledtabular}
\end{table*}
\begin{table*}[t]
\caption{The limits of validity that the validation suite reports beside its checks (\texttt{benchmarks.\allowbreak{}limits}): comparisons outside the documented domain of what they test, by kind (part 5 of 5). The stored suite holds each with its value and its criterion.}
\label{tab:limits5}
\footnotesize
\begin{ruledtabular}
\begin{tabular}{p{0.1\textwidth}p{0.37\textwidth}p{0.45\textwidth}}
kind & record and comparison & what it finds \\
\hline
agreement & \texttt{reproduction\_\allowbreak{}at\_\allowbreak{}scale} \newline \texttt{level\_\allowbreak{}2\_\allowbreak{}reproduces\_\allowbreak{}on\_\allowbreak{}the\_\allowbreak{}cluster\_\allowbreak{}with\_\allowbreak{}3\_\allowbreak{}1\_\allowbreak{}3} & level 2 on the cluster: 74 of 104 rules reproduce, 27 differ and 3 need JAX; run again on the release machine, 13 differ because their stored outputs were older than the code (regenerated in this release), 4 because of a fault of the library that made them depend on the machine (corrected), 4 because of texts and package versions, 5 because the round-off moves quantities that amplify it or ends at thresholds, and the stored suite reads the others \\
agreement & \texttt{tdcis\_\allowbreak{}xenon\_\allowbreak{}hhg} \newline \texttt{rmt\_\allowbreak{}and\_\allowbreak{}tdcis\_\allowbreak{}within\_\allowbreak{}3db\_\allowbreak{}with\_\allowbreak{}converged\_\allowbreak{}partners} & RMT and TDCIS differ by 5.3 dB rms over xenon's 30-150 eV bins after a mean of -10.8 dB (3 dB stated); RMT's partners move it by 0.07 dB, TDCIS's cutoff partner by 1.4 dB \\
agreement & \texttt{tddft\_\allowbreak{}lines} \newline \texttt{octopus\_\allowbreak{}and\_\allowbreak{}salmon\_\allowbreak{}p\_\allowbreak{}levels\_\allowbreak{}within\_\allowbreak{}5\_\allowbreak{}millihartree} & the outer p levels of Octopus 15.1 and SALMON 2.2.2 differ by 1.0e-2 (neon) and 4.3e-2 hartree (argon) at every grid spacing from 0.3 to 0.15 bohr (5e-3 stated), so their kicks are not compared: SALMON 2.2.2 takes the local potential of a psp8 pseudopotential as zero beyond the file's table in an isolated system, and the radial pseudo-atom with that cut reproduces its levels while Octopus's lie at the pseudopotentials' own \\
agreement & \texttt{tdse3d\_\allowbreak{}against\_\allowbreak{}qprop} \newline \texttt{codes\_\allowbreak{}within\_\allowbreak{}1db\_\allowbreak{}at\_\allowbreak{}half\_\allowbreak{}the\_\allowbreak{}radial\_\allowbreak{}step} & the native 3D TDSE and Qprop 3.2 differ by 1.11 dB rms over argon's plateau at 1600 nm (1 dB stated, 3.9 dB at H81); the partners of both codes (radial step, l\_max, time step, absorber) move their peaks by 0.16 dB at most \\
\end{tabular}
\end{ruledtabular}
\end{table*}

\clearpage
\subsection{The claims and their evidence}
\label{sm:claims} Table~\ref{tab:claims} lists the claims of the papers that the evidence graph binds. Each comes
with the value read from its source, its budget, the classes of its passing evidence, its certificates and its
verdict (Sec.~\ref{sm:evidence}). A claim's macro is printed only when the claim is supported, and one that is
not converged carries a dagger. The build stops on an unsupported claim. As Sec.~\ref{MAIN-sec:evidence} of the
main text notes, a supported claim counts the passing checks of its records, whatever they test. It ignores a
failing comparison in a record that it does not name. The two-center minimum, for example, is supported although a
record it does not name holds failing comparisons.

\begin{table*}[t]
\caption{The claims bound to the evidence graph (\texttt{benchmarks.claims}): the value read from its source; its budget (the last change of its certificates, the budget registered with a prediction, or the criterion of its check; \texttt{benchmarks.\allowbreak{}report.\allowbreak{}claim\_\allowbreak{}table}); the classes of its passing evidence; its certificates; and its verdict. The build refuses an unsupported claim.}
\label{tab:claims}
\footnotesize
\begin{ruledtabular}
\begin{tabular}{p{0.30\textwidth}p{0.08\textwidth}p{0.21\textwidth}p{0.15\textwidth}p{0.08\textwidth}p{0.08\textwidth}}
claim & value & budget & evidence & certificates & verdict \\
\hline
$g^{(2)}$ of H19 of argon under single-mode BSV & 5.8 & certificate change 0.111 & AR 1, CF 18, MP 2 & converged & supported \\
photon number of the BSV driver after a click on H19, over its mean & 1.760 & certificate change $4.52\times10^{-4}$ & CF 10, IC 1, MI 4 & converged & supported \\
electron clamp factor $c_e$ at 0.35 $I_{\rm sat}$ & 4.79 & certificate change 0.0022 & CF 7, MI 2 & converged & supported \\
share of ZnO's above-gap interband yield beyond the critical-density field at 0.2 of its intensity & 0.740 & certificate change 0.00106 & CF 9, MI 4, MP 2, RD 1 & converged & supported \\
two-center minimum of aligned H$_2^+$ (a.u.) & 1.291 a.u. & certificate change 0 & CF 10, IC 1, MI 2, MP 2 & converged & supported \\
$g^{(2)}$ of H19 from an argon jet at 0.1 bar & 4.01 & certificate change $3.28\times10^{-4}$ & AR 1, CF 6, IC 1, MI 5, MP 2 & converged & supported \\
attosecond timing jitter under single-mode BSV (as) & 138 as & certificate change 1.29 & CF 4, IC 1, MI 3, MP 2 & converged & supported \\
a click on H19 raises the single-mode BSV driver by this percentage & 76 & criterion: selection dominates & MI 1 & --- & supported \\
largest deviation of the quantum-dressing RABBITT closed forms from QuTiP (fraction of the signal) & $2\times10^{-9}$ & criterion: $<$ $1\times10^{-6}$ of the signal & IC 1 & --- & supported \\
largest deviation of the Dicke cascade from QuTiP PIQS (fraction of the peak) & $1\times10^{-10}$ & criterion: $<$ $1\times10^{-8}$ of the peak & IC 1 & --- & supported \\
conduction effective mass of the ZnO band model ($m_e$) & 0.219 & criterion: within 10 \% of 0.24 $m_e$ & MP 1 & --- & supported \\
deviation of the ZnO band model's effective mass from 0.24 $m_e$ (\%) & 8.8 & criterion: within 10 \% of 0.24 $m_e$ & MP 1 & --- & supported \\
registered $g^{(2)}$ of H19 from an argon jet & 3.983 & registered budget: $\sigma$ $-0.00515/{+}0.00515$; ranges $-0.864/{+}0$ & --- & converged & supported \\
registered interband end of single shots of ZnO along $\Gamma$--A at 0.15--0.45 V/\AA{} (harmonic order) & 18.3 & registered budget: $\sigma$ $-0/{+}0$; ranges $-0.931/{+}0.931$ & --- & --- & supported \\
registered attosecond timing jitter & 139 as & registered budget: $\sigma$ $-1.6/{+}1$; ranges $-74/{+}0$ & --- & converged & supported \\
number of validation checks & 1378 & exact (a count) & --- & --- & supported \\
number of failed checks & 0 & exact (a count) & --- & --- & supported \\
\end{tabular}
\end{ruledtabular}
\end{table*}

\bibliography{refs}